\documentclass[
aps,
prd,
reprint,
floatfix,
superscriptaddress,
nofootinbib,
]{revtex4-2}

\usepackage{graphicx}
\usepackage[dvipsnames,table,xcdraw]{xcolor}
\usepackage{xspace}
\usepackage[normalem]{ulem}
\usepackage{amsmath,amsfonts,amssymb,amsthm,bm}
\usepackage[varg]{txfonts}
\usepackage{mathtools}
\usepackage[utf8]{inputenc}
\usepackage{multirow}
\usepackage{float}
\usepackage{placeins}
\usepackage{dcolumn}
\usepackage{booktabs}
\usepackage[caption=false]{subfig}
\usepackage[mathlines]{lineno}

\usepackage{setspace}
\usepackage[hang]{footmisc} 
\renewcommand{\footnoterule}{%
  \kern -5pt  
  \hrule width 1.0 \columnwidth
  \kern 5pt  
}

\xdefinecolor{mylinkcolor}{rgb}{0,0,0.7}
\usepackage[
	bookmarksnumbered, bookmarksopen, bookmarksopenlevel=2,
	breaklinks=true,
	colorlinks=true, filecolor=mylinkcolor, citecolor=mylinkcolor,
	linkcolor=mylinkcolor, urlcolor=mylinkcolor, menucolor=mylinkcolor,
]{hyperref}
\usepackage{orcidlink}

\allowdisplaybreaks

\usepackage[capitalise]{cleveref}

\AtBeginDocument{%
  \setlength{\intextsep}{10pt plus 3pt minus 3pt}
  \setlength{\floatsep}{10pt plus 3pt minus 3pt}
  \setlength{\textfloatsep}{14pt plus 4pt minus 3pt}
  \setlength{\abovecaptionskip}{5pt}%
  \setlength{\belowcaptionskip}{0pt}%
}

\newcommand{\AEI}{\affiliation{Max Planck Institute for Gravitational Physics (Albert Einstein Institute), Am M\"uhlenberg 1, Potsdam 14476, Germany}}
\newcommand{\UMD}{\affiliation{Department of Physics, University of Maryland, College Park, MD 20742, USA}}
\newcommand{\NOTT}{\affiliation{Nottingham Centre of Gravity \& School of Mathematical Sciences, University of Nottingham, University Park, Nottingham NG7 2RD, United Kingdom}}

\newcommand{\nzsp}{\ensuremath{(n_0, s+)}}
\newcommand{\nzsm}{\ensuremath{(n_0, s-)}}
\newcommand{\nosp}{\ensuremath{(n_1, s+)}}
\newcommand{\nosm}{\ensuremath{(n_1, s-)}}
\newcommand{\ndsp}{\ensuremath{(n_2, s+)}}
\newcommand{\ndsm}{\ensuremath{(n_2, s-)}}
\newcommand{\ntsp}{\ensuremath{(n_3, s+)}}
\newcommand{\ntsm}{\ensuremath{(n_3, s-)}}

\providecommand{\mnras}{Mon.\ Not.\ R.\ Astron.\ Soc.}
\providecommand{\aap}{Astron.\ Astrophys.}

\makeatletter
\newcount\maxbibnames \maxbibnames=8   
\newcount\minbibnames \minbibnames=1   
\newcount\rvx@nameno
\newcount\rvx@nametot
\def\rvx@authorfield{author}
\newcommand{\rvx@countinfo}[2]{%
  \def\rvx@tmp{#1}%
  \ifx\rvx@tmp\rvx@authorfield \global\advance\rvx@nametot\@ne \fi
}%
\newcommand{\rvx@printinfo}[2]{%
  \def\rvx@tmp{#1}%
  \ifx\rvx@tmp\rvx@authorfield
    \global\advance\rvx@nameno\@ne
    #2%
    \ifnum\rvx@nameno=\minbibnames
      \ \emph{et~al.}\setbox\z@\hbox\bgroup
    \fi
  \else
    #2%
  \fi
}%
\def\bibinfo#1#2{#2}%
\def\bibfield#1#2{%
  \def\rvx@tmp{#1}%
  \ifx\rvx@tmp\rvx@authorfield
    \global\rvx@nametot\z@
    \begingroup\let\bibinfo\rvx@countinfo \setbox\z@\hbox{#2}\endgroup
    \ifnum\rvx@nametot>\maxbibnames
      \global\rvx@nameno\z@
      \begingroup\let\bibinfo\rvx@printinfo #2\egroup\endgroup,\ %
    \else
      #2%
    \fi
  \else
    #2%
  \fi
}%
\makeatother

\begin{document}

\title{Waveform inaccuracy and missing physics in LISA inference of \\ heavy, aligned-spin black hole binaries}

\author{Aurora Abbondanza \orcidlink{0009-0008-0849-7716}} \email{aurora.abbondanza@aei.mpg.de} \AEI
\author{Arnab Dhani \orcidlink{0000-0001-9930-9101}} \AEI
\author{Diganta Bandopadhyay \orcidlink{0000-0003-0975-5613}} \AEI
\author{Lorenzo Pompili \orcidlink{0000-0002-0710-6778}} \NOTT
\author{Alessandra Buonanno \orcidlink{0000-0002-5433-1409}}  \AEI \UMD
\author{Jonathan Gair \orcidlink{0000-0002-1671-3668}}  \AEI

\begin{abstract}

The Laser Interferometer Space Antenna (LISA) will observe gravitational waves from massive black hole binaries (MBHBs) with signal-to-noise ratios (SNRs) as large as ${\sim}10^{4}$. Many of LISA's science goals, from understanding the formation and growth of massive black holes to multimessenger astronomy and cosmology, rely on accurate estimates of the binary parameters.
Here, we study systematic biases in the Bayesian parameter estimation of high-mass ($M \sim 10^{7}\,M_\odot$), aligned-spin MBHBs, using noiseless injections, a time-domain LISA response, and the nested sampler \texttt{dynesty}.
We consider two sources of error: waveform-model inaccuracy, for which we use the difference between two state-of-the-art quasicircular models (\texttt{SEOBNRv5PHM} and \texttt{IMRPhenomTPHM}) as a proxy, and missing physics, for which we recover eccentric \texttt{SEOBNRv5EHM} signals with the same model at zero eccentricity.
We extend the analysis to a larger region of the parameter space with a semianalytic likelihood optimization, which provides the residual SNR ($\rho_{\mathrm{res}}$), and a Fisher-information-matrix analysis, both validated against the Bayesian results.
Both sources of error can significantly bias intrinsic and extrinsic parameters and make the posterior favor the sky position reflected about the detector plane, which would mislead electromagnetic follow-up.
Waveform-model differences leave a $\rho_{\mathrm{res}}$ of up to $15\%$ of the injected SNR (for mass ratio $q=4$, a large positive primary spin, and a negative secondary spin), and a wrong sky mode, most often the reflected one, is selected in up to $\simeq 40\%$ of the spin configurations.
Neglecting an eccentricity of $e = 0.1$ at a reference gravitational-wave frequency of $10^{-4}\,\mathrm{Hz}$ already significantly biases the intrinsic parameters and makes the posterior marginally favor the reflected sky position. At $e = 0.5$, the fractional residual SNR reaches $\gtrsim 16\%$, and for eccentricities between $0.01$ and $0.5$ the reflected sky mode is preferred in $\simeq 55\%$ to over $80\%$ of the eccentric configurations, depending on the component spins.
High-mass MBHBs therefore require more accurate waveform models, the inclusion of eccentricity, and inference strategies that explore all sky modes.
\end{abstract}

\maketitle

\section{Introduction}
\label{sec:introduction}

The Laser Interferometer Space Antenna (LISA) will be the first space-based gravitational-wave (GW) observatory, and it will explore a part of the GW spectrum inaccessible to ground-based detectors~\cite{LISA:2017pwj, LIGOScientific:2014pky, VIRGO:2014yos, LIGOScientific:2026wfs}. In particular, LISA will be
sensitive to the ${\approx}10^{-4}$--$1\,\mathrm{Hz}$ band, with sensitivity extending down to a few $\times10^{-5}\,\mathrm{Hz}$~\cite{LISA:2024hlh}, and, together with pulsar timing arrays~\cite{NANOGrav:2023gor, EPTA:2023fyk}, will cover a large fraction of the spectrum between the nanohertz and the hertz regimes.

A variety of new astrophysical sources will become observable with LISA, shedding light on the formation and evolution of structure in the Universe~\cite{LISA:2024hlh}. Of particular relevance to this work are massive black hole binaries (MBHBs), composed of the massive black holes (MBHs) residing at the centers of galaxies, which are expected to form binaries following the mergers of their host galaxies.
MBHBs are expected to span total masses $M \sim 10^{4}$--$10^{9}\,M_\odot$~\cite{LISAConsortiumWaveformWorkingGroup:2023arg} and mass ratios from comparable-mass systems up to $q \sim 10^{2}$, beyond which binaries enter the intermediate-mass-ratio inspiral regime~\cite{LISA:2022yao}. However, simulated LISA datasets and waveform-systematics studies typically restrict attention to $q \lesssim 10$~\cite{LISAConsortiumWaveformWorkingGroup:2023arg}.
MBHBs will be among the loudest LISA sources, with signal-to-noise ratios (SNRs) ranging from ${\sim} 10$ to ${\sim} 10^{4}$, and the lower-mass ones will remain in the LISA band for months to years; owing to their loudness, we expect to
detect some of them out to very high redshift, up to $z \sim 20$ for binaries with source-frame total masses $\sim 10^{4}$--$10^{6}\,M_\odot$~\cite{LISA:2024hlh, LISA:2017pwj}. This would give direct access to the assembly history of the first MBHs
in a redshift range inaccessible to current electromagnetic (EM) observations. Even the James Webb Space Telescope~\cite{Gardner:2006ky} has only begun to reveal accreting black holes at $z \gtrsim 10$, such as the X-ray--detected active galactic nucleus (AGN) in UHZ1 at $z\approx10.1$~\cite{Bogdan:2023} and the candidate AGN in GN-z11 at $z\approx10.6$~\cite{Maiolino:2023zdu}.

Since most MBHB mergers will take place in galactic nuclei, the gas surrounding the black holes (BHs) is expected to influence the dynamics of the binary and thus impact the emitted GWs~\cite{Barausse:2014tra, Cardoso:2019rou}. Moreover, the last stages of the merger
could be affected by the presence of an accretion disk around the BHs, giving insight into the physics of gas accretion onto compact objects~\cite{Kocsis:2011dr, Derdzinski:2020wlw}. If such a circumbinary disk survives until these late stages, we would expect both premerger and postmerger EM signatures, which could be searched for in coincidence with the GW signal, making MBHBs one of the most promising multimessenger targets for LISA.

Such joint detections would be valuable well beyond the identification of the source itself. Combining EM and GW observations of the same system would allow us to calibrate the scaling relations between BH mass and EM observables (e.g., the AGN luminosity) that are commonly used in astrophysics to estimate BH masses, since the GW signal provides a direct measurement of the BH masses, whereas EM observations probe the EM luminosity of the source and its environment~\cite{LISA:2022yao, Mangiagli:2022niy}; the relation between the mass of the host galaxy and that of its central BH~\cite{Kormendy:2013dxa} can also be constrained with
such combined measurements.

Multimessenger detections would also be crucial for cosmology~\cite{LISACosmologyWorkingGroup:2022jok,Mangiagli:2023ize}, since they could provide a set of bright sirens with which to constrain cosmological parameters such as the
Hubble--Lema\^itre constant $H_0$~\cite{Holz:2005df, Tamanini:2016zlh, Mangiagli:2022niy}. The precision achievable in this way depends critically on the sky-localization area of the source, which determines how large an area must be searched to find the counterpart. Even when no EM counterpart is identified, MBHBs can still be used as dark sirens, through a statistical association with a catalog of candidate host galaxies~\cite{DelPozzo:2011vcw}. In this case, the localization volume, and hence the accuracy (not only the precision) of the inferred sky position and luminosity distance, determines how informative the event is.

The number of observed MBHB mergers will also help constrain models of galaxy formation, when compared with the predictions of cosmological simulations and semianalytic models; in particular,
the predicted rate depends strongly on the efficiency of supernova feedback~\cite{Somerville:2014ika} and on the interplay between the host galaxy and its central MBH.
Furthermore, since the origin and formation history of such MBHs remain open questions, measuring the BH mass function as a function of redshift
would be essential to disentangle different BH formation scenarios~\cite{Volonteri:2010wz, Inayoshi:2019fun}.

Their exceptional SNRs also make MBHBs prime candidates for tests of general relativity (GR)~\cite{Barausse:2020rsu}, allowing for precise ringdown spectroscopy and stringent constraints on deviations from the Kerr metric.

All of these science cases share the same prerequisite: the parameters of the source must be recovered with high accuracy. In general, MBHBs may be highly spinning, reaching up to $|\chi_i| \simeq 0.998$~\cite{Thorne:1974ve, Berti:2008af}, and, depending on
the formation channel, they may still be eccentric when entering the LISA band: interactions with stars and gas can leave residual eccentricities from $\lesssim 10^{-5}$ up to $\sim 0.5$~\cite{Sesana:2010qb, Roedig:2011rn}, while triple-MBH interactions can produce binaries entering the band with $e \gtrsim 0.9$~\cite{Bonetti:2018tpf, LISAConsortiumWaveformWorkingGroup:2023arg}; see also Refs.~\cite{Gualandris:2022kxh, Zrake:2020zkw, DOrazio:2021kob, Siwek:2023rlk} for the eccentricity evolution driven by stellar interactions and by circumbinary disks. Since some of them are also likely to have spins misaligned with the orbital angular momentum, and the matter surrounding the binary may leave an imprint on the GW signal itself, modeling these signals places stringent demands on waveform development: accurate waveform models are required if these systems are to be correctly identified and characterized.

Standard parameter estimation (PE) methods also face a challenge in the LISA context: LISA signals are long-lived and broadband, which makes each waveform evaluation
computationally expensive.
To date, attempts to accelerate these analyses have relied on frequency-domain representations of the waveform and of the instrument response~\cite{Marsat:2018oam}, on time-frequency methods~\cite{Cornish_2020, cornish2026modelingnonstationarynoiseapplications}, and on likelihood-acceleration schemes
such as relative binning (heterodyning)~\cite{Cornish:2010kf, Zackay:2018qdy}, reduced-order quadratures~\cite{Canizares:2014fya, Smith:2016qas}, and multibanding~\cite{Vinciguerra:2017ngf, Morisaki:2021ngj}. More recent efforts have focused on GPU-accelerated and differentiable waveform implementations~\cite{Katz:2024oqg, Garcia-Quiros:2025usi, santini2026phentaxjaximplementationimrphenomthm}, as well as on simulation-based inference approaches~\cite{Spadaro_2026, Srinivasan_2025}.

At the same time, since LISA is expected to detect overlapping sources, data-analysis pipelines such as the global fit~\cite{Cornish:2005qw, Littenberg:2023xpl, Katz:2024oqg, Strub:2024kbe, Deng:2025wgk} are required in order
to subtract the resolved sources without compromising detection and characterization of the remaining sources. This is particularly demanding for very loud sources such as MBHBs, since any imperfectly subtracted residual remains in the data against which every other source is analyzed.

Single-source PE analyses of simulated LISA data have shown that using different waveform models for injection and recovery can induce biases, leading to a mislocalization of the source on the sky as well as to significant
differences in the recovery of the intrinsic parameters.
This is particularly true for short signals, for which the motion of the detector is not sufficient to fully break the degeneracies in the sky location. Some works, such as Refs.~\cite{Pitte:2023ltw, Yi:2025pxe, Yi:2026ucv}, have focused on the effect of neglecting higher-order harmonics in nonspinning and aligned-spin systems, while Ref.~\cite{Pratten:2022kug} studied the science performance for short-lived MBHB signals, and Refs.~\cite{Toubiana:2023cwr, Garg:2024qxq, Capuano:2025kkl} showed that waveform inaccuracies can mimic deviations from GR or bias ringdown analyses. For ground-based detectors, waveform systematics have been studied extensively~\cite{Yunes:2009ke, Littenberg:2012uj, Vallisneri:2013rc, Purrer:2019jcp, Gamba:2020wgg, Hu:2022rjq, Owen:2023mid, Dhani:2024jja, Kapil:2024zdn, Dhani:2025xgt, Volkel:2025jdx}, and it has been shown that they can exceed statistical errors already at the SNRs of current and next-generation detectors, not only for individual events, but also for population analyses~\cite{Dhani:2024jja,Dhani:2025xgt}.
For LISA MBHBs, with SNRs up to ${\sim}10^{4}$, the requirements are even more stringent~\cite{Toubiana:2024car}. Incorrect estimates of sky localization and luminosity distance would bias the identification of EM counterparts and the inference of $H_0$, wrongly recovered masses and spins would negatively influence the reconstruction of the MBH population and of its formation channels, and the residual left by an imperfect subtraction would affect the analysis of the other sources in the LISA global fit~\cite{Robson:2017ayy, Antonelli:2021vwg}.

This work aims to analyze the effects of inaccuracies in quasicircular waveform models and of neglecting orbital eccentricity when conducting PE on aligned-spin, high-mass systems (${M \sim 10^{7}\,M_\odot}$). Since the true signal is unknown, we use the difference between two state-of-the-art waveform models as a proxy for the modeling error of either of them. First, for the quasicircular study, we perform full Bayesian analyses with a time-domain LISA response, injecting with the \texttt{SEOBNRv5PHM} model~\cite{Ramos-Buades:2023ehm} and recovering with the \texttt{IMRPhenomTPHM} one~\cite{Estelles:2021gvs}.  This choice is motivated by their planned use in the production and analysis of the common datasets within the LISA Science Ground Segment. Then,
for eccentric systems, we inject \texttt{SEOBNRv5EHM}~\cite{Gamboa:2024hli, Gamboa:2024imd} signals with nonzero orbital eccentricity, and we recover them with the same model, fixing the eccentricity to zero.
Since these Bayesian runs are too expensive to repeat across broad regions of parameter space, we also use approximate methods to estimate the posterior distribution of the parameters.
First, we use a global likelihood-optimization method to find the maximum-likelihood point.
To make the algorithm more efficient, we semianalytically maximize the likelihood with respect to a set of extrinsic parameters, an approach inspired by the one originally developed for ground-based detector networks~\cite{Pai:2000zt}, then run a differential evolution search~\cite{Storn:1997} over the reduced parameter space.
Second, we compute the Fisher information matrix~\cite{Finn:1992wt,Cutler:1994ys} at the maximum-likelihood point to estimate statistical uncertainties.
This lets us compare systematic biases to statistical errors and quantify the
residual SNR left in the data by an inaccurate waveform model over a much broader region of parameter space than full PE alone would allow.

The paper is organized as follows. After introducing the waveform models we employ in Sec.~\ref{waveform_generation}, and the response we use for the detector in Sec.~\ref{subsec:lisa_response}, we summarize our Bayesian
framework and sampling strategy (Sec.~\ref{subsec:bayesian_and_sampling}), the sky degeneracies and the ``sky-octants'' approach (Sec.~\ref{subsec:sky_degeneracies}), the likelihood-optimization method (Sec.~\ref{subsec:likelihood_optimization}), and the Fisher-information-matrix analysis
(Sec.~\ref{subsec:fisher_matrix}) that we use to extend and validate the results; we then describe in more detail the properties of the injected signals (Sec.~\ref{subsec:injection_setup}).
In the first part of the paper (Sec.~\ref{sec:waveform_systematics_qc}), we focus on quasicircular systems, and we study the effects of waveform systematics by using the two different waveform models mentioned above for the injection and the recovery of the signal.
In Sec.~\ref{sec:missing_eccentricity}, we quantify the impact of neglecting eccentricity, injecting eccentric MBHBs and recovering them with quasicircular templates.
In Sec.~\ref{sec:impact_on_LISA_science} we assess the consequences of our findings for the LISA science cases outlined above, while Sec.~\ref{sec:discussion} is dedicated to our conclusions and to directions for future work.

The appendices collect technical details and supplementary results.
Appendices~\ref{app:LWA} and~\ref{app:LISA_orbits} concern the detector response: the long-wavelength approximation (and the sky-location degeneracies it induces for short signals) and the LISA orbits used in this work.
Appendices~\ref{app:nested_sampling}--\ref{sec:fisher_numerics} expand on the nested-sampling setup, the likelihood-optimization method, the systematic biases in the linear approximation, and the Fisher-information-matrix approach.
Appendices~\ref{app:QC_runs}--\ref{app:realistic_orbits} present additional quasicircular results, including tests of mode content, starting frequency, and ``realistic'' LISA orbits.
Finally, Appendix~\ref{app:v5EHM_vs_v5HM_e0} compares the eccentric waveform model we employ in our analysis with its quasicircular counterpart at zero eccentricity, and Appendix~\ref{app:nlive_behavior} shows how the sampler's behavior can depend on the number of live points.

\section{Signal modeling}
\label{sec:signal_modelling}

In this section, we summarize the methods used for generating the MBHB signals considered in this work, first describing the waveform models and then introducing the LISA response used to compute the detector output.

\subsection{Waveform generation}
\label{waveform_generation}

In this work, we analyze MBHB signals with total (detector-frame) mass $M = m_1 + m_2$, and we define the mass ratio $q = m_1 / m_2 \geq 1$, with the convention $m_1 \geq m_2$. Unless otherwise stated, we use geometric units $G = c = 1$.
We focus on \textit{aligned-spin} systems, where the dimensionless spin variables $\chi_i = S_i/ m_{i,s}^{2}$ range from $-1$ to $1$, with $S_i$ the component of the spin of each body along the orbital angular momentum, $m_{i,s} = m_{i}/(1+z)$ the source-frame masses of the two bodies, and $z$ the redshift of the source.
The luminosity distance $d_L(z)$ is related to $z$ through the assumed cosmology; we adopt the Planck 2018 cosmology~\cite{Planck:2018vyg}.
In our analysis, we will also use the chirp mass of the system, $\mathcal{M} = \nu^{3/5} M = (m_1 m_2)^{3/5} / M^{1/5}$, where $\nu = m_1 m_2 / M^{2}$ is the symmetric mass ratio.

The time-domain GW strain is conveniently decomposed as
\begin{equation}
  \label{eq:GW_strain}
\begin{split}
  h^{0}(t;\,\boldsymbol{\xi},\iota,\phi_0)
  &\;\equiv\; h_{+}^{0} - i\,h_{\times}^{0}\\
  &\;=\; \frac{1}{d_{L}}\sum_{\ell\geq 2}\sum_{m=-\ell}^{\ell}
        h_{\ell m}(t;\,\boldsymbol{\xi})\,
        {}_{-2}Y_{\ell m}(\iota,\phi_0),
\end{split}
\end{equation}
where $h_{+}^{0}$ and $h_{\times}^{0}$ are the waveform polarizations in the source frame, $\boldsymbol{\xi}$ denotes the intrinsic parameters $(\mathcal{M},q,\chi_{1},\chi_{2}$, supplemented by $e$ and $\zeta$ for eccentric systems), $d_{L}$ is the luminosity distance, and
$(\iota,\phi_0)$ are the polar and azimuthal angles of the line of sight in the source frame.\footnote{For aligned-spin systems, $\phi_0$ is degenerate with the reference phase, and that is how we will refer to it in the text.} The ${}_{-2}Y_{\ell m}$ are the spin-weighted spherical harmonics of
weight $-2$, which satisfy the relation
\begin{equation}
\label{eq:spherical_harm}
{}_{-2}Y_{\ell m}(\pi - \iota,\, \phi_0)
= (-1)^{\ell}\, {}_{-2}Y^{*}_{\ell,-m}(\iota,\, \phi_0) .
\end{equation}
For nonprecessing binaries the modes obey the reflection symmetry
\begin{equation}
  \label{eq:modes_symmetry}
  h_{\ell,-m} = (-1)^{\ell}\,h_{\ell m}^{*} .
\end{equation}

	The observer-frame polarizations are given by a rotation of the source-frame quantities by the polarization angle $\psi$,
	\begin{equation}
	\label{eq:psi_rotation}
		\begin{pmatrix}
			h_{+} \\
			h_{\times}
		\end{pmatrix}
			=
		\begin{pmatrix}
			\cos(2\psi) & -\sin(2\psi) \\
			\sin(2\psi) & \cos(2\psi)
		\end{pmatrix}
		\begin{pmatrix}
			h_{+}^{0} \\
			h_{\times}^{0}
		\end{pmatrix} .
	\end{equation}
With this, the GW strain of \cref{eq:GW_strain} can be written as $h = h_{+} - ih_{\times} =e^{-2i\psi}h^{0}$ in the observer frame.

All the models employed in this work are formulated natively in the time domain, and they belong to two different state-of-the-art waveform families.
For our quasicircular analysis we use the effective-one-body (EOB) model \texttt{SEOBNRv5PHM}~\cite{Ramos-Buades:2023ehm} and the phenomenological model \texttt{IMRPhenomTPHM}~\cite{Estelles:2021gvs}.
\texttt{SEOBNRv5PHM} models the $(\ell, |m|) = (2,2)$, $(2,1)$, $(3,3)$, $(3,2)$, $(4,4)$, $(4,3)$ and $(5,5)$ harmonics; however, the $(5,5)$ mode is not included in its default configuration, which we adopt here.
Henceforth, we use the model in the aligned-spin limit. \texttt{IMRPhenomTPHM} adds spin precession on top of the aligned-spin \texttt{IMRPhenomTHM} model~\cite{Estelles:2020twz}, to which it reduces in that limit.
\texttt{IMRPhenomTPHM} includes all the harmonics mentioned above, apart from the $(3,2)$ and $(4,3)$ modes, with the $(5,5)$ mode included by default.
This difference in the mode content is in itself a source of systematic errors: for the high-SNR, merger-dominated signals considered here, subdominant harmonics carry a nonnegligible fraction of the total SNR.
In our main study, we compare the two waveform models \textit{without} the $(5,5)$ mode in either model, so that the only difference in mode content is that the $(3,2)$ and $(4,3)$ modes are present in \texttt{SEOBNRv5PHM} but not in \texttt{IMRPhenomTPHM}. In Appendix~\ref{app:equal_mode_content_and_starting_frequency} we briefly discuss the effects of including the $(5,5)$ mode in the \texttt{IMRPhenomTPHM} recovery, and of
equating the mode content of the two waveform models, i.e., removing from the EOB model the harmonics absent in \texttt{IMRPhenomTPHM} (and the $(5,5)$ mode from both).

For eccentric systems, we adopt the parametrization of the \texttt{SEOBNRv5EHM} model~\cite{Gamboa:2024hli, Gamboa:2024imd}. In particular, two additional parameters are needed to describe an eccentric orbit:
the \textit{orbital eccentricity} $e$, and the \textit{relativistic anomaly} $\zeta$, such that the orbital separation $r$ between the two BHs is
\begin{equation}
  r = \frac{M}{u_{p}\left(1 + e\cos\zeta\right)},
\end{equation}
where $u_{p}$ is the inverse semilatus rectum (scaled by the total mass of the system $M$), and where $\zeta = 0$ corresponds to the periastron and $\zeta = \pi$ to the apastron of the orbit. Since the eccentricity is not uniquely defined in GR, its value depends on the model and on the definition adopted~\cite{Shaikh:2023ypz}. In the \texttt{SEOBNRv5EHM} model, $e$ and $\zeta$ are specified at a given dimensionless orbit-averaged orbital frequency $\langle M\Omega \rangle$, with $\Omega \equiv \dot{\phi}$ the
instantaneous orbital frequency and $\phi(t)$ the orbital phase. \texttt{SEOBNRv5EHM} provides the $(\ell, |m|) = (2,2)$, $(2,1)$, $(3,3)$, $(3,2)$, $(4,4)$ and $(4,3)$ modes.
Even though the \texttt{SEOBNRv5EHM} dynamics reduce to the quasicircular ones in the zero-eccentricity limit, and the model shares the same merger-ringdown ansatz as the quasicircular model \texttt{SEOBNRv5HM}~\cite{Pompili:2023tna}, the two do not produce identical waveforms at $e = 0$~\cite{Gamboa:2024hli}. The main reason is that the leading-order term in the waveform modes of \texttt{SEOBNRv5EHM} is written in terms of the orbit-averaged velocity $v_\Omega \equiv \langle M\Omega \rangle^{1/3}$, rather than the variable $v_\phi \equiv M\Omega\, r_\Omega$ used in \texttt{SEOBNRv5HM}~\cite{Gamboa:2024hli}, with additional small differences arising from the numerical integration of the equations of motion. We show the effect of this difference on PE in Appendix~\ref{app:v5EHM_vs_v5HM_e0}.

All these models set the origin of time, $t=0$, at the peak of the waveform amplitude: the \texttt{SEOBNR} models at the peak of the frame-invariant amplitude $\big(\sum_{\ell m}|h_{\ell m}|^2\big)^{1/2}$, and \texttt{IMRPhenomTPHM} at the peak of $|h_{22}|$.

We refer the reader to the original references for a more detailed description of these waveform models.

\subsection{LISA response}
\label{subsec:lisa_response}

The response of LISA to GWs is more complicated than that of ground-based detectors.
Since LISA consists of three spacecraft orbiting the Sun, the motion of the detector must be accurately taken into account to correctly project the GW strain onto the laser links between the spacecraft, and it also plays a fundamental role in
localizing GW signals, especially those that are long-lived.
In addition, to cancel laser frequency noise, the measurements from each individual spacecraft have to be recombined into time-delay interferometry (TDI) variables, which are the quantities
used for the analysis of LISA signals~\cite{Giampieri:1996}.

We employ a \textit{full time-domain} LISA response, which accounts for the complete motion of the detector. We use ``first-generation'' TDI variables, which are designed to cancel laser frequency noise under the assumption that the armlengths of the constellation are unequal but constant in time. We work with the
$A, E, T$ variables, which are related to the $X, Y, Z$ TDI variables by~\cite{Tinto:2020}
\begin{subequations}
\begin{align}
A &= \frac{Z - X}{\sqrt{2}}, \\[4pt]
E &= \frac{X - 2Y + Z}{\sqrt{6}}, \\[4pt]
T &= \frac{X + Y + Z}{\sqrt{3}}.
\end{align}
\label{eq:AET}
\end{subequations}
More details on the single-link responses and the construction of the TDI variables for the full time-domain LISA response can be found in Refs.~\cite{Babak:2021mhe, Baghi:2026fef}.

The full time-domain response is available in the LISA Data Challenge package \texttt{LDC}~\cite{LDC:software, LDCmanual:Radler}, which we use for our analysis.
In principle, second-generation TDI variables can also be used; they relax the constant-armlength assumption, and cancel laser frequency noise when the armlengths change with constant velocity;
this is achieved through more complex combinations of the individual phase measurements that depend on more time delays.
While at least second-generation TDI will be required for the analysis of real LISA data, the analyses performed in this study are noiseless, and we do not expect the use of first-generation variables to lead to any qualitative difference in the results.

We express quantities such as the time $t$, the source longitude $\lambda$, the source latitude $\beta$, and the polarization angle $\psi$ in the Solar System barycenter (SSB) frame.
In particular, we define the merger time $t_M$ as the SSB time to which the waveform time origin (Sec.~\ref{waveform_generation}) is shifted when the waveform is projected onto the LISA arms.

However, it is sometimes useful to express these quantities in the LISA frame; the transformations between these two reference frames encode the motion of the detector over time.
We denote quantities expressed in the LISA frame with the subscript ``L'' (not to be confused with the luminosity distance $d_L$ or the LISA armlength $L$). The parameters in the two frames are related by
\begin{equation}
  \label{eq:SSB_to_LISA}
  (t_L, \lambda_L, \beta_L, \psi_L) = \Psi (t, \lambda, \beta, \psi) ,
\end{equation}
where $t_L$ is the time measured at LISA, $(\lambda_L, \beta_L)$ the position of the source in the LISA frame, and $\psi_L$ the polarization angle associated with the GW propagation.\footnote{For further details about the functional form of $\Psi$, see the appendix of Ref.~\cite{Marsat:2020rtl}.}
To implement these frame transformations we use the \texttt{lisaanalysistools} package~\cite{LISAanalysistools:software, Katz:2024oqg}. As explained in more detail later, our ``whole-sky'' PE runs sample the parameters in the SSB frame,
while the ``sky-octants'' runs (Sec.~\ref{subsec:sky_degeneracies}) sample them in the LISA frame. Since the \texttt{LDC} time-domain LISA response is formulated in the SSB frame, when sampling in the LISA frame we map each posterior sample back to the SSB frame by applying $\Psi^{-1}$ once, with the LISA frame taken at the merger time.

For the majority of the analyses presented here, we employ the \texttt{Analytic Orbit} class available in the \texttt{LDC} package~\cite{LDC:software}; details about the ``analytic'' orbits can be found in Appendix~\ref{app:LISA_orbits}.
We test the effect of using ``realistic'' orbits to model the spacecraft motion in Appendix~\ref{app:realistic_orbits}.

Accounting for the time dependence of the LISA spacecraft positions is essential, especially for long-lived, low-mass MBHB systems, which can remain in the detection band for months or years.
Since the merger frequency is inversely related to the total mass, these are also the systems that merge at higher frequencies.
Higher-mass binaries, which for the same reason are also short-lived, instead coalesce at lower frequencies, where the typical GW wavelength is much larger than the LISA armlength $L = 2.5\times 10^{9}\,\mathrm{m}$, i.e., $2 \pi f L/c \ll 1$, which holds for sources reaching maximum frequencies of ${\sim} 10^{-3} \, \mathrm{Hz}$. In this regime LISA can be approximated as two colocated LIGO- or Virgo-like detectors rotated by $45^{\circ}$ with respect to each other;
this is known as the \textit{long-wavelength approximation} (LWA)~\cite{Cutler:1997ta}.

In this limit, the $A, E, T$ TDI channels can be expressed as linear combinations of the two GW polarizations $h_+$ and $h_{\times}$ and the corresponding antenna patterns.
Following the derivation in Appendix~\ref{app:LWA}, for a source in the LISA frame $(\lambda_L, \beta_L, \psi_L, \iota, \phi_0)$, we can then identify \textit{eight} sky positions (sky modes) for which the response
is exactly degenerate:
\begin{equation}
	\label{eq:sky_modes}
	\begin{aligned}
		\nzsp &\equiv (\lambda_L,\; \beta_L,\; \psi_L,\; \iota,\; \phi_0)\; \\
		\nzsm &\equiv (\lambda_L,\; -\beta_L,\; \pi - \psi_L,\; \pi - \iota,\; \phi_0)\; \\
		\nosp &\equiv (\lambda_L + \frac{\pi}{2},\; \beta_L,\; \psi_L + \frac{\pi}{2},\; \iota,\; \phi_0)\;\\
		\nosm &\equiv (\lambda_L + \frac{\pi}{2},\; -\beta_L,\; \frac{\pi}{2} - \psi_L,\; \pi - \iota,\; \phi_0)\;\\
		\ndsp &\equiv (\lambda_L + \pi,\; \beta_L,\; \psi_L + \pi,\; \iota,\; \phi_0)\;\\
		\ndsm &\equiv (\lambda_L + \pi,\; -\beta_L,\; -\psi_L,\; \pi - \iota,\; \phi_0)\;\\
		\ntsp &\equiv (\lambda_L + \frac{3\pi}{2},\; \beta_L,\; \psi_L + \frac{3\pi}{2},\; \iota,\; \phi_0)\;\\
		\ntsm &\equiv (\lambda_L + \frac{3\pi}{2},\; -\beta_L,\; -\psi_L - \frac{\pi}{2},\; \pi - \iota,\; \phi_0)\; ,
	\end{aligned}
\end{equation}
where each mode is labeled $(n_i, s\pm)$ following the parametrization of the sky degeneracies of Refs.~\mbox{\cite{Yi:2026ucv,Marsat:2020rtl}}:
\begin{equation}
\begin{array}{r@{\quad}l}
\lambda_L^{(n)} \to \lambda_L + n \times \frac{\pi}{2}, & n \in \{0,1,2,3\}, \\
\beta_L^{(s)} \to s \times \beta_L, & s = \pm 1 ,
\end{array}
\end{equation}
i.e., $n_i$ denotes a rotation of the longitude by $i \times \pi/2$, and $s\pm$ the sign of the latitude.

These degeneracies are \textit{exact} only in the LWA; with the full time-domain LISA response, the TDI channels at the eight sky positions are no longer identical, and the positions of the corresponding likelihood maxima are slightly shifted.
Although we are dealing with short-lived signals, employing the full response still helps to break the degeneracies. However, since the LWA is a good approximation for these signals, the degeneracies are only weakly broken, as we will
describe in more detail in Sec.~\ref{subsec:sky_degeneracies}.

\section{Inference framework}
\label{sec:inference_framework}

This section outlines the methods used to perform PE on the MBHB signals, including the likelihood-optimization procedure and the Fisher-information-matrix (FIM) analysis. We then briefly present the parameters adopted for our injections.

\subsection{Bayesian inference setting and sampling procedure}
\label{subsec:bayesian_and_sampling}
To assess the accuracy with which LISA will measure the parameters of the observed sources, part of this paper is devoted to Bayesian analyses of a synthetic dataset $d$, using a template signal $H$.\footnote{Here $H$ denotes the TDI response to the GW strain $h$ of Sec.~\ref{subsec:lisa_response}, with components $H^k$ in the three channels $k \in \{A, E, T\}$.}
If we denote by $\boldsymbol{\theta}$ the source parameters we are trying to infer, we can compute the posterior distribution given the data realization by applying Bayes' theorem:
\begin{equation}
p(\boldsymbol{\theta}|d) = \dfrac{\mathcal{L}(d|\boldsymbol{\theta})\pi(\boldsymbol{\theta})}{p(d)} ,
\end{equation}
where $\mathcal{L}(d|\boldsymbol{\theta})$ is the likelihood, $\pi(\boldsymbol{\theta})$ is the prior, and $p(d) = \int \mathcal{L}(d|\boldsymbol{\theta})\,\pi(\boldsymbol{\theta})\,\mathrm{d}\boldsymbol{\theta}$ is the evidence, which acts as a normalization factor for the posterior.

To compare different hypotheses, we use the \textit{Bayes factor}, given by
\begin{equation}
B = \dfrac{p_1(d)}{p_2(d)},
\end{equation}
where $p_i(d)$ ($i=1,2$) are the evidences associated with the different models. A Bayes factor $B \gg 1$ indicates that hypothesis 1 is preferred over hypothesis 2, while $B \ll 1$ implies the opposite.

Assuming Gaussian and stationary noise, the likelihood in the $k$th channel $\mathcal{L}_k(d|\boldsymbol{\theta})$ can be expressed in analytic form~\cite{Finn:1992wt}:
\begin{equation}
\mathcal{L}_k(d|\boldsymbol{\theta}) \propto \exp\left[- \frac{1}{2} \langle d^k - H^k(\boldsymbol{\theta}) \,|\, d^k - H^k(\boldsymbol{\theta}) \rangle\right] ,
\label{eq:likelihood}
\end{equation}
with the standard noise-weighted inner product defined as
\begin{equation}
\langle H_{1}^k \,|\, H_{2}^k \rangle
 = 4\,\Re \left[ \int_{f_{\rm min}}^{f_{\rm max}}
   \frac{ \tilde{H}_{1}^k(f)\,\tilde{H}_{2}^{k*}(f)}{S_{k}(f)}\,\mathrm{d}f\right] ,
\end{equation}
in which $\tilde{H}_1^k$ and $\tilde{H}_2^k$ are the Fourier transforms of the signals $H_1^k$ and $H_2^k$, the asterisk indicates complex conjugation, and $S_k(f)$ is the one-sided power spectral density (PSD)
in the $k$th channel of the detector.
The frequency bounds of the inner product evaluation are denoted by $f_{\rm min}$ and $f_{\rm max}$. The optimal SNR of a signal $H^k$ in a given channel is then
\begin{equation}
\rho^{2}_k = \langle H^k \,|\, H^k \rangle
 = 4 \int_{f_{\rm min}}^{f_{\rm max}} \frac{\left|\tilde{H}^k(f)\right|^{2}}{S_{k}(f)}\,\mathrm{d}f ,
\label{eq:SNR_definition}
\end{equation}
which throughout this work we refer to simply as the SNR.

If the noise in each TDI channel is stationary and the channels are mutually uncorrelated, the log-likelihood is the sum over the three channels,
\begin{equation}
\label{eq:likelihood_tdi}
\log \mathcal{L}(\boldsymbol{\theta}) = -\frac{1}{2} \sum_{k}
  \left\langle d^{k} - H^{k}(\boldsymbol{\theta}) \,\middle|\, d^{k} - H^{k}(\boldsymbol{\theta}) \right\rangle ,
\end{equation}
up to an additive normalization constant, which we drop. Under the same assumption, the SNRs of the three channels, Eq.~\eqref{eq:SNR_definition}, also add in quadrature, $\rho^{2} = \sum_{k} \rho_k^{2}$.
The channels are exactly uncorrelated only for a LISA constellation with equal and constant armlengths and identical noise spectral densities in all links. The ``analytic'' orbits used in this work have armlengths that vary only slightly in time (see Appendix~\ref{app:LISA_orbits}), so we expect the residual cross-channel correlations, and the resulting bias in the SNR, to be small; we therefore adopt the uncorrelated-channel approximation. We keep the same approximation for the ``realistic'' orbits (Appendix~\ref{app:realistic_orbits}), where it holds less well.

When determining the parameters $\boldsymbol{\theta}$ that best describe the data, it is common to look for the maximum of the log-likelihood, defining the
``maximum-likelihood'' (ML) parameters $\boldsymbol{\theta}_{\mathrm{ML}}$ as the ones for which
\begin{equation}
  \log \mathcal{L}(\boldsymbol{\theta}_{\mathrm{ML}}) = \max_{\boldsymbol{\theta}}(\log \mathcal{L}(\boldsymbol{\theta})) = \log \mathcal{L}_{\mathrm{max}} .
\end{equation}

The SNR of the residuals, obtained by subtracting the template computed at $\boldsymbol{\theta}_{\mathrm{ML}}$ from the data, is then given by $\rho_{\mathrm{res}} = \sqrt{-2\log\mathcal{L}_{\mathrm{max}}}$.
The difference between the estimated and the injected value of a parameter is $\delta\theta = \theta_{\mathrm{ML}} - \theta_{\mathrm{inj}}$.\footnote{In this work, we will often report the difference $\Delta \theta = \theta_{\mathrm{median}} - \theta_{\mathrm{inj}}$.}
In general, this offset combines a statistical component, due to the specific noise realization, and a systematic one, due to model differences. Throughout this work the data are \textit{noiseless}: shifts in the mode of the posterior can then be interpreted directly as systematic biases arising from mismodeling, while using the likelihood for Gaussian noise ensures that the width of the posterior reflects the statistical uncertainty expected in an analysis of real data.

We define the overlap between two signals $H_1$ and $H_2$ as
\begin{equation}
  \mathcal{O}\!\left(H_1, H_2\right) =
  \max_{t_M, \psi,\phi_0}
    \frac{\langle H_1 \,|\,
           H_2(t_M, \psi,\phi_0) \rangle}
         {\sqrt{\langle H_1 \,|\, H_1 \rangle
                \langle H_2 \,|\, H_2 \rangle}},
  \label{eq:overlap}
\end{equation}
where we maximize over the merger time $t_M$, the polarization angle $\psi$, and the reference phase $\phi_0$.
Once the time-dependent LISA response is included, a shift in time also changes the detector orientation, so these parameters no longer enter only as overall phase and time shifts of the signal, and the maximization cannot be carried out fully analytically; we therefore perform it numerically. We maximize over these parameters because differences that can be absorbed by them do not indicate a genuine disagreement between the waveform models.
The overlap is directly related to the log-likelihood maximized over the luminosity distance $d_L$ and the three aforementioned parameters through
\begin{equation}
	\max_{d_L,\, t_M,\, \psi,\, \phi_0} \log\mathcal{L} = -\frac{\rho^2}{2}\left[1 - \mathcal{O}^2\!\left(d, H\right)\right],
	\label{eq:lnL_overlap}
\end{equation}
where $\rho$ is the SNR of the data $d$.
In practice, we exploit this relation to numerically compute the overlap throughout this work.
We then define the mismatch between the two signals as
\begin{equation}
\mathrm{MM} = 1 - \mathcal{O} .
\label{eq:mismatch}
\end{equation}

In this work, we use the \texttt{SciRDv1} LISA PSD model~\cite{LISA:SciRD, LDC:software}, where the single-link noise is given by a combination of $S_{\mathrm{pm}}(f)$ and $S_{\mathrm{op}}(f)$,
the test-mass acceleration noise and the optical metrology system noise, respectively:
\begin{subequations}
\label{eq:single_link_noise}
\begin{align}
S_{\mathrm{pm}}(f) ={}& 2.537\times 10^{-48}
  \left(\frac{f}{1\,\mathrm{Hz}}\right)^{-2}
  \left[1+\left(\frac{0.4\,\mathrm{mHz}}{f}\right)^{2}\right]
\nonumber\\
&\times \left[1+\left(\frac{f}{8\,\mathrm{mHz}}\right)^{4}\right]\ \mathrm{Hz^{-1}} ,
\label{eq:single_link_noise_pm}
\\
S_{\mathrm{op}}(f) ={}& 9.883\times 10^{-38}
  \left(\frac{f}{1\,\mathrm{Hz}}\right)^{2}
  \left[1+\left(\frac{2\,\mathrm{mHz}}{f}\right)^{4}\right]\ \mathrm{Hz^{-1}} .
\label{eq:single_link_noise_op}
\end{align}
\end{subequations}

The resulting PSDs of the individual TDI channels entering Eq.~\eqref{eq:likelihood_tdi} are
\begin{subequations}
\label{eq:tdi_psd}
\begin{align}
S_{A,E} &= 8\sin^{2}\!x\,[2S_{\mathrm{pm}}(3+2\cos x+\cos 2x) + S_{\mathrm{op}}(2+\cos x)] ,
\label{eq:tdi_psd_AE}
\\
S_{T} &= 32\sin^{2}\!x\sin^{2}\!\tfrac{x}{2}\,[S_{\mathrm{op}} + 4S_{\mathrm{pm}}\sin^{2}\!\tfrac{x}{2}] ,
\label{eq:tdi_psd_T}
\end{align}
\end{subequations}
where $x \equiv 2\pi f L/c$.

We do not include the contribution to the PSD from the Galactic binary foreground. For the likelihood evaluation and the PSD implementation, we use the \texttt{lisaanalysistools} package~\cite{LISAanalysistools:software, Katz:2024oqg}. To perform the Bayesian analysis, we employ the \texttt{bilby} software~\cite{Ashton_2019}, together with the nested sampler \texttt{dynesty}~\cite{Speagle:2019ivv}, with a number of live points $N_{\mathrm{live}}$ that sets the resolution with which the sampler explores the iso-likelihood volume.

Nested sampling has the advantage of targeting the evidence directly, with the posterior samples obtained as a weighted by-product, whereas other algorithms such as Markov chain Monte Carlo (MCMC) sample the posterior itself and do not readily provide the evidence. Nested sampling can also
be more efficient at exploring multimodal distributions~\cite{Veitch:2009hd, Veitch:2014wba, Romero_Shaw_2020}, such as the ones we encounter when sampling MBHB extrinsic parameters, as mentioned in Sec.~\ref{subsec:lisa_response}.
For these two reasons, \texttt{dynesty} is our sampler of choice.
More details about the basics of nested sampling and the performance of the sampler for different values of $N_{\mathrm{live}}$ can be found in Appendices~\ref{app:nested_sampling} and~\ref{app:nlive_behavior}.

\subsection{Sky degeneracies and the ``sky-octants'' approach}
\label{subsec:sky_degeneracies}

The full time-domain LISA response, which accounts for the motion of the detector, can help break the multimodality of the likelihood surface. However, the analysis of the high-mass systems considered in this work remains challenging because of their short duration.
The differences between the likelihood values at the eight sky modes can be minimal (see, e.g., Table~\ref{tab:mtot_comparison}), approaching the LWA limit, in which the modes are exactly degenerate. Since the log-likelihood scales as $\rho^2$, the same fractional difference between the TDI responses at two sky modes translates into a larger $\Delta\log\mathcal{L}$ at higher SNR.
Inaccuracies in the template waveform can lead to a ``sky-mode jump'': the recovered $(\lambda, \beta)$ position is no longer the injected one, but
falls on one of the other modes given by Eq.~\eqref{eq:sky_modes}, once correctly mapped to the LISA frame using Eq.~\eqref{eq:SSB_to_LISA}.

This behavior, which is alleviated as more of the detector's motion is accumulated (as for lower-mass systems and longer signals), has already been examined in previous works, such as Refs.~\cite{Marsat:2020rtl, Yi:2026ucv},
where the different harmonic content of the template or the use of an approximate (not fully time-domain) LISA response led to the recovery of the ``\textit{reflected} sky mode'', $(n_0, s-)$ in our notation (see Eq.~\eqref{eq:sky_modes}), or the ``\textit{antipodal} sky mode'', $(n_2, s-)$.
Throughout, we refer to the sky mode containing the injection, $(n_0, s+)$, as the \textit{injected} sky mode. We find that the sky-mode jump affects both the quasicircular and the eccentric systems we are considering, albeit to different extents.

Moreover, since for these short signals from high-mass binaries the LWA degeneracies are nearly exact, the posterior can retain some support on secondary sky modes, or the sampler can miss the primary mode entirely and converge to a secondary one, even when the injection and recovery waveform models are identical.
To address this, and thereby disentangle sampler convergence issues from a genuine preference for a secondary mode due to differences between the injection and template waveforms, for every PE analysis we perform eight ``sky-octants'' runs (similarly to Ref.~\cite{Yi:2026ucv}), in which we sample in the LISA frame, constraining the longitude and latitude priors to eight
different portions of the sky, following Eq.~\eqref{eq:sky_modes}.
Since \texttt{dynesty} already provides the evidence, we can compare the values obtained for the different octants with that of the octant that includes the true sky location.
If a competing sky mode is genuinely favored, it will have a higher evidence than the \textit{injected} sky mode (i.e., a Bayes factor $B>1$ with respect to it); conversely, if the emergence of the secondary mode is merely due to
a sampler issue in the ``whole-sky'' run, the \textit{injected} sky mode will still have the higher evidence.

To ensure that the PE results take into account the sky degeneracies, we combine the posteriors from the different sky octants, weighting them by their relative evidences, and then convert the parameters to the SSB frame using the inverse of the frame transformation in Eq.~\eqref{eq:SSB_to_LISA}. For all the cases
presented in this work, we also run ``whole-sky'' PE, and we discuss the differences between this and the ``sky-octants'' runs.

Increasing the number of live points improves the handling of multimodal posteriors, so another option for telling a sampler issue from a genuine preference would be to repeat the ``whole-sky'' run with a
higher $N_{\mathrm{live}}$ (see Appendix~\ref{app:nlive_behavior}). However, since the computational cost of nested sampling grows with the number of live points, the ``sky-octants'' approach remains more practical for handling sky-position degeneracies.
Samplers allowing custom proposals (e.g., \texttt{eryn}~\cite{Karnesis_2023}) could exploit the known sky-mode positions (as suggested in Ref.~\cite{Marsat:2020rtl}), but since the degeneracies are not exact in the time-domain response, a local exploration around each mode would still be needed. A comparison of samplers (as done in Ref.~\cite{Garcia-Quiros:2025usi} for lower-mass systems) is left to future work.

\subsection{Likelihood optimization}
\label{subsec:likelihood_optimization}

Sampling the posterior distribution is computationally expensive, making it prohibitive to estimate measurement accuracies and systematic biases
for a large population of sources spanning the parameter space.
In this section, we describe an alternative method for locating the maximum of the likelihood,
which allows us to assess the impact of these biases throughout the parameter space.

As already mentioned, the posterior distributions of the systems we consider are expected to be multimodal~\cite{Marsat:2020rtl,Yi:2026ucv},
owing to approximate discrete degeneracies
arising from symmetries in the parameter space.
As a result, linear-signal methods for calculating systematic biases~\cite{Cutler:2007mi} are unreliable,
as they apply only to small model differences and
do not capture symmetry-breaking effects,
which can induce large, discontinuous changes in the posterior distribution
(see Appendix~\ref{sec:cv_bias} for a discussion).
Therefore, we adopt a global likelihood-optimization method to estimate systematic biases accurately,
as described below.

We find that generic global optimization algorithms (differential evolution, dual annealing, basin hopping),
as well as local methods (Nelder--Mead, Powell, L-BFGS-B), tend to converge to a local
optimum for the 11-dimensional quasicircular, aligned-spin parameter space
unless initialized sufficiently close to the maximum-likelihood point.
To overcome this limitation, we reduce and reparametrize the search space as follows.
First, we analytically (or semianalytically) maximize over the four extrinsic parameters,
namely, polarization angle, luminosity distance, inclination, and reference phase,
which enter the template only through the coefficients of a linear combination of TDI responses that can be precomputed.
Since the LISA response is linear in the GW polarizations, the projected template can be written as a linear combination of the TDI responses to the individual polarizations.
The luminosity distance and polarization angle can then be analytically maximized over, following an approach analogous to the $\mathcal{F}$-statistic~\cite{Buonanno:2009zt,Capano:2013raa,Deng:2025qhx}.
When subdominant harmonics are included, however, the inclination and reference phase cannot be absorbed into the luminosity distance and polarization angle.
To account for this, we decompose the template response into individual mode contributions that are independent of all four extrinsic parameters.
For each point in the reduced parameter space, these components, their pairwise inner products, and their projections onto the data are computed only once.
We then maximize over inclination and reference phase using a regular grid search followed by a Nelder--Mead refinement.
Crucially, this procedure requires no additional waveform generation or response evaluations, which dominate the computational cost.
Further details are provided in Appendix~\ref{sec:fstat}.

Second, we partition the remaining search into the eight sky octants defined in \cref{eq:sky_modes},
thereby eliminating the dominant source of multimodality by construction.
This approach also identifies the local maximum within each octant,
enabling us to investigate the secondary structure of the likelihood without performing full PE.
Finally, we reparametrize the intrinsic parameters,
adopting a spin parametrization inspired by Ref.~\cite{Yi:2026ucv}.
With these modifications, we find that the global maximum can be reliably identified.

We perform the search in the seven-dimensional parameter space spanned by
\begin{equation}
  \label{eq:search_vector}
  \boldsymbol{\vartheta} = \left\{\log\mathcal{M},\, \log q,\, \psi_{\chi},\, \chi_a,\, \lambda_L,\, \beta_L,\, t_{M, L}\right\} \, ,
\end{equation}
where the sky coordinates and merger time are expressed in the LISA frame.
We follow Ref.~\cite{Yi:2026ucv} and introduce
\begin{equation}
  \begin{aligned}
    \psi_{\chi} &= \frac{(92\, \chi_{+} - 48\pi)(1 + q) + 19\, \chi_{-}(q-1)}{128 \, q^{3/5}(1 + q)^{-1/5}} \, , \\
    \chi_a  &= \frac{\chi_1 - \chi_2}{2} \, ,
  \end{aligned}
\end{equation}
with $\chi_{\pm} = (q\chi_1 \pm \chi_2) / (1 + q)$, so that $\chi_{+} = (m_1\chi_1 + m_2\chi_2)/M$ is the effective aligned spin (denoted by $\chi_{\rm eff}$ in the rest of the paper).
Note that $\psi_\chi$ should not be confused with the polarization angle $\psi$.
The equation for $\psi_{\chi}$ in Ref.~\cite{Yi:2026ucv} contains a typographical error (S. Yi, private communication), which we became aware of only in the final stages of preparing this manuscript. The correct coefficient from 1.5 post-Newtonian (PN) calculations~\cite{Arun:2008kb} in front of  $\chi_+$ is 94, not 92. However, our code uses the value 92. At fixed mass ratio $q$, the map from $(\chi_1, \chi_2)$ to $(\psi_{\chi}, \chi_{a})$ is linear and invertible with either coefficient, and every point is mapped back to $(\chi_1, \chi_2)$ with the same coefficient. The location and value of the likelihood maximum are therefore unaffected. Only the alignment of the search coordinate with the best-measured spin combination changes slightly.

In the LISA frame, the octant partition of \cref{eq:sky_modes} reduces to a box constraint.
The template eccentricity and relativistic anomaly are held fixed at the values assumed by the recovery model.
In particular, we set $e_{\mathrm{template}} = 0$ for the quasicircular templates used in Sec.~\ref{sec:missing_eccentricity}.

Within each octant, we maximize the likelihood using the differential evolution algorithm implemented in \texttt{scipy}~\cite{Virtanen:2019joe}, a stochastic population-based global optimization method.
We adopt the PE prior ranges as bounds on the search space and impose an absolute convergence tolerance of $0.1$ in the log-likelihood.
As a robustness check, we repeat the optimization with different random seeds and find that the results agree across all cases we compared.

While these bounds are sufficient for quasicircular systems, signals from highly eccentric binaries can induce biases large enough to push the maximum-likelihood point to the boundaries of the chirp-mass and mass-ratio ranges.
To accommodate such cases without increasing the computational cost of all searches, we adopt an adaptive strategy.
Whenever the maximum-likelihood point lies within $10\%$ of the parameter range from a boundary, we extend only the corresponding bound outward by half the current parameter range and repeat the optimization.
This procedure is repeated at most four times, while enforcing the constraints $1/q \leq 1$ and $\mathcal{M} > 5 \times 10^{5} \, M_{\odot}$.

At the SNRs considered here, evidence ratios between octants are dominated by the differences between the octant maxima of the log-likelihood, the posterior widths (Occam factors) being comparable.
Therefore, we use the octant maxima to rank the octants and determine whether a secondary sky mode is genuinely favored or whether its presence in a Bayesian analysis is a sampling artifact.
Finally, we validate the optimization procedure against the results of the full Bayesian analysis wherever both are available.

\subsection{Fisher-information-matrix analysis}
\label{subsec:fisher_matrix}

The optimization procedure described in Sec.~\ref{subsec:likelihood_optimization} identifies the maximum-likelihood point but does not characterize the width of the posterior distribution.
To assess systematic biases relative to statistical uncertainties, we therefore complement the optimization with a Fisher-information-matrix analysis~\cite{Finn:1992wt,Cutler:1994ys}.

In the \textit{linear signal approximation} (LSA), the waveform is expanded to first order around
a fiducial stationary point $\boldsymbol{\theta}_0$ of the likelihood,
\begin{equation}
  \label{eq:lsa}
  H(\boldsymbol{\theta}) \simeq H(\boldsymbol{\theta}_0) + \partial_i H\, (\theta^{i} - \theta_0^{i}),
  \qquad
  \partial_i H \equiv \frac{\partial H}{\partial \theta^{i}}\bigg|_{\boldsymbol{\theta}_0} .
\end{equation}
Within this approximation, the log-likelihood is then quadratic in the parameter offsets,
\begin{equation}
  \label{eq:quadratic_loglike}
  \log \mathcal{L}(\boldsymbol{\theta}) \simeq -\frac{1}{2}\, \Gamma_{ij}\, (\theta^{i} - \theta_0^{i}) (\theta^{j} - \theta_0^{j}),
  \qquad
  \Gamma_{ij} = \left\langle \partial_i H \,\middle|\, \partial_j H \right\rangle ,
\end{equation}
where $\Gamma_{ij}$ denotes the Fisher information matrix.
For sufficiently flat priors and sufficiently high SNR,
the posterior is locally a multivariate Gaussian centered on $\boldsymbol{\theta}_0$,
with covariance matrix and marginal uncertainties
\begin{equation}
  \label{eq:fisher_cov}
  \Sigma = \Gamma^{-1},
  \qquad
  \sigma_i = \sqrt{\Sigma_{ii}} .
\end{equation}
We construct the Fisher information matrix in the parameter space
$\boldsymbol{\theta} = \{\mathcal{M}, q, \chi_{+}, \chi_{-}, d_L, \iota, \phi_0, \lambda, \beta, \psi, \Delta t_M\}$,
holding the eccentricity and the relativistic anomaly fixed (see Appendix~\ref{sec:fisher_numerics} for the numerical derivatives).

When the injection and recovery models are identical, we evaluate the Fisher information matrix at the injected parameters.
When the models differ, we instead evaluate it at the maximum-likelihood point identified by the optimization procedure.
To account for multimodality, we additionally construct Fisher approximations around secondary likelihood maxima whenever their likelihood exceeds $1\%$ of that of the primary mode, which we take as the threshold for \textit{visually multimodal} posteriors.
We combine these local approximations using weights determined by the corresponding maximum-likelihood values, allowing us to approximate the multimodal structure of the posterior without performing full PE.

We assess the accuracy of the Fisher approximation by comparing its predictions with the posterior samples obtained using \texttt{dynesty}.
Overall, we find that the Fisher-based estimates reproduce the full Bayesian posteriors closely in most cases. The only discrepancies arise when the injection and recovery models differ: in the run of Fig.~\ref{fig:1e7_q1_0.9_0.9_intrinsic}, the two differ in the recovery of the mass ratio, and in some of
the runs presented in Appendix~\ref{app:QC_runs}, the Fisher and PE posteriors of a few
parameters have slightly different widths. These discrepancies are minor, and the Fisher uncertainties always remain within
a factor of a few of the PE ones.

\subsection{Injection setup}
\label{subsec:injection_setup}

\begin{figure*}[t]
	\centering
	\begin{minipage}[b]{0.49\linewidth}
		\centering
		\includegraphics[width=\linewidth]{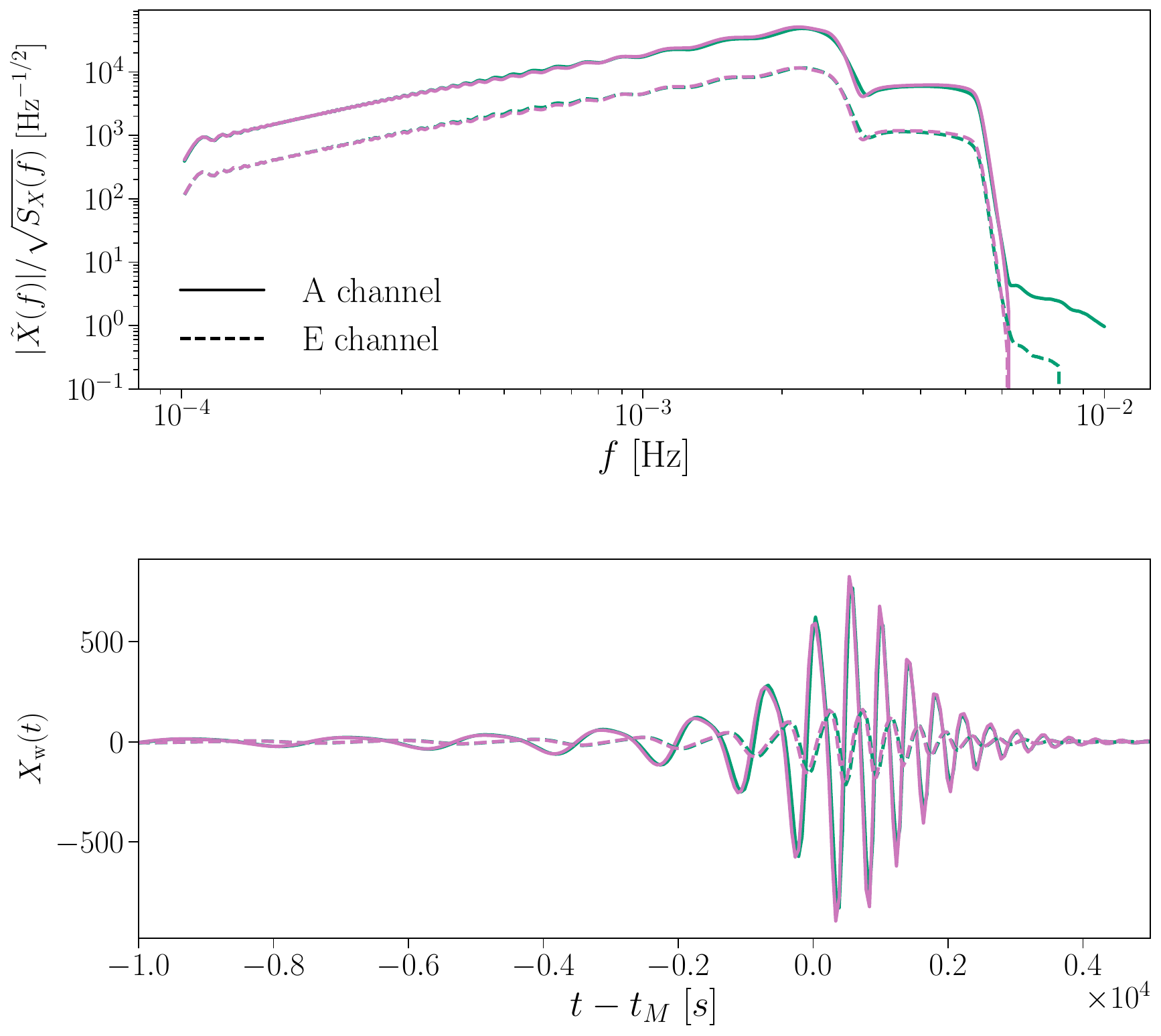}\\[1pt]
		{\footnotesize (a)}
	\end{minipage}\hfill
	\begin{minipage}[b]{0.49\linewidth}
		\centering
		\includegraphics[width=\linewidth]{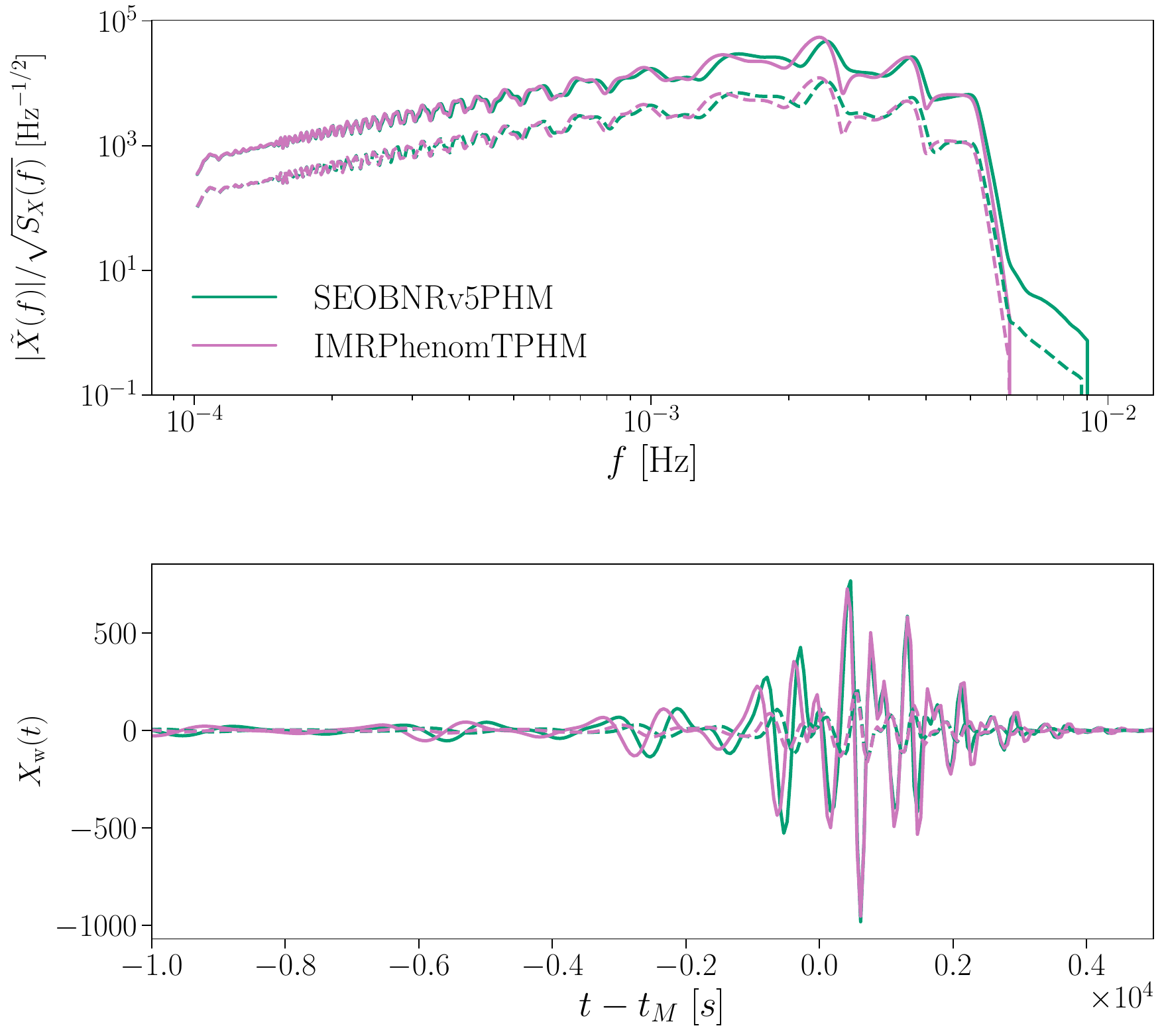}\\[1pt]
		{\footnotesize (b)}
	\end{minipage}
	\caption{Comparison between the \texttt{SEOBNRv5PHM} (green) and \texttt{IMRPhenomTPHM} (pink) waveform models, both without the $(5,5)$ mode, for two systems with $M = 10^{7}\,M_\odot$. In each of (a) and (b), \emph{top:} absolute value of the whitened frequency-domain TDI channels $|\tilde{A}(f)|/\sqrt{S_A(f)}$ and $|\tilde{E}(f)|/\sqrt{S_E(f)}$; \emph{bottom:} whitened time-domain TDI channels $A_{\rm w}(t)$ and $E_{\rm w}(t)$, zoomed in near merger. The $A$ channel is shown as a solid line and the $E$ channel as a dashed line.
   (a) Lowest-mismatch case: $q = 1$, $\chi_1 = 0.9$, $\chi_2 = 0.9$ ($\mathrm{MM} = 1.35 \times 10^{-3}$). (b) Highest-mismatch case: $q = 4$, $\chi_1 = 0.9$, $\chi_2 = 0.9$ ($\mathrm{MM} = 1.51 \times 10^{-2}$).
  The remaining parameters are listed in Table~\ref{tab:params}.}
	\label{fig:QC_waveforms_1e7}
\end{figure*}

\begin{table}[tbp]
\centering
\renewcommand{\arraystretch}{1.3}
\caption{\label{tab:params} Injected parameters (SSB frame and LISA frame) common to all the MBHB sources analyzed with PE. For $\iota$, $\psi$, $\phi_0$, $\lambda$, and $\beta$, we choose a value of $\pi/3$ in the SSB frame.}
\begin{ruledtabular}
\begin{tabular}{@{}rrr@{}}
\multicolumn{1}{@{}c}{Parameter} & \multicolumn{1}{c}{SSB frame} & \multicolumn{1}{c@{}}{LISA frame} \\
\hline
$d_L\,[\mathrm{Mpc}]$       & $18331$                & $18331$            \\
$\iota\,[\mathrm{rad}]$     & $1.047$                & $1.047$                \\
$\psi\,[\mathrm{rad}]$      & $1.047$                & $0.331$                \\
$\phi_0\,[\mathrm{rad}]$      & $1.047$                & $1.047$                \\
$\lambda\,[\mathrm{rad}]$   & $1.047$                & $0.588$                \\
$\beta\,[\mathrm{rad}]$     & $1.047$                & $0.147$                \\
$t_M\,[\mathrm{s}]$         & $10^{6}$               & $9.998\times 10^{5}$   \\
$\Delta t_M\,[\mathrm{s}]$  & $0.0$                  & $0.0$                \\
\end{tabular}
\end{ruledtabular}
\end{table}

For the purposes of this paper, we focus on aligned-spin binaries, examining different spin-magnitude and mass-ratio configurations, and considering systems with total (detector-frame) mass $M = 10^{7} \, M_{\odot}$.
The restriction to aligned spins is motivated mainly by computational cost, and by the wish to address a simpler case first; the precessing case is left to future work. The choice of $M = 10^7\,M_\odot$ corresponds to short, merger-dominated signals, for which the sky degeneracies are strongest and the computational cost of the full time-domain response is manageable.

In Table~\ref{tab:params}, we report the values of the injected parameters that are common to all our runs, such as the luminosity distance $d_L$ (which corresponds to a redshift $z \approx 2.2$\footnote{As already mentioned in Sec.~\ref{waveform_generation}, we employ the Planck 2018 cosmology.}),
the inclination angle $\iota$ and the reference phase $\phi_0$, as defined in Eq.~\eqref{eq:GW_strain}, the sky-position parameters $\lambda$ and $\beta$ as used in Sec.~\ref{subsec:lisa_response}, and the polarization angle $\psi$.
The merger time $t_M$ is measured from the time origin of the LISA orbits. The parameter that we actually sample is the offset $\Delta t_M = t_M - t_{M,\rm{inj}}$, with both times expressed in the frame in which we sample.

For our PE runs, we sample in $\mathcal{M} \in [0.9\,\mathcal{M}_{\mathrm{inj}}, 1.1\,\mathcal{M}_{\mathrm{inj}}]$ and in the inverse mass ratio $1/q = m_2/m_1 \in [0.1, 1]$, with priors corresponding to a uniform distribution in the component masses $m_1$, $m_2$~\cite{Ashton_2019}; for the aligned-spin components $\chi_i \in [-1, 1]$, we employ the prior obtained by projecting spins distributed uniformly in magnitude $[0,1]$ and with isotropic orientation onto the orbital angular momentum. For the luminosity distance we adopt a prior that is uniform in comoving volume and source-frame time, in the range
$[0.8\,d_{L,\mathrm{inj}}, 1.2\,d_{L,\mathrm{inj}}]$.\footnote{Although $d_L$ is an extrinsic parameter, when presenting our results we show it together with $\mathcal{M}$, $q$, $\chi_1$, and $\chi_2$, and for brevity we refer to this set as the ``intrinsic'' parameters in the corresponding figures, tables, and discussion.} The inclination $\iota \in [0, \pi]$ has a sine-uniform prior, while $\phi_0 \in [0, 2\pi]$, $\psi \in [0, \pi]$ and
$\lambda \in [0, 2\pi]$ have uniform priors. The latitude $\beta$ is cosine-uniformly sampled on $[-\pi/2, \pi/2]$, and $\Delta t_M$ is
drawn uniformly on $[-10^{3}, 10^{3}]\,\mathrm{s}$.

Unless otherwise stated, our waveforms start at $f_\mathrm{min} = f_\mathrm{ref} = 10^{-4}\,\mathrm{Hz}$ and extend up to $f_\mathrm{max} = 0.01\,\mathrm{Hz}$, which are also the bounds used for the likelihood
evaluation.
The value of $f_{\mathrm{max}}$ lies above the ringdown frequencies of all the harmonics we include, while $f_{\mathrm{min}}$ is chosen to limit the computational cost of the PE, since a lower value would increase the signal length. As $f_{\mathrm{min}}$ sets the starting frequency of the $(2,2)$ mode, the higher harmonics are not fully in band at $f_{\mathrm{min}}$; we further discuss the implications of the choice of $f_{\mathrm{min}}$ in Appendix~\ref{app:equal_mode_content_and_starting_frequency}.

The length of the signals on which we compute the fast Fourier transform (FFT) is fixed for every likelihood evaluation and is set by the longest signal across the prior range, namely $T_{\rm seg} = 423700 \, \mathrm{s}$ for the equal-mass systems and $T_{\rm seg} = 601600 \, \mathrm{s}$ for the systems with $q=4$.
Unless otherwise specified, we use \texttt{dynesty} with $N_{\mathrm{live}} = 500$.

In Fig.~\ref{fig:QC_waveforms_1e7} we show the whitened \texttt{SEOBNRv5PHM} (green) and \texttt{IMRPhenomTPHM} (pink) TDI channels in the frequency domain (top) and in the time domain (bottom) for two systems with $M = 10^{7} \, M_\odot$: the one with the lowest mismatch between the two waveform models
($q=1, \, \chi_1 = 0.9, \, \chi_2 = 0.9, \, \mathrm{MM} = 1.35 \times 10^{-3}$, panel (a)) and the one with the highest ($q=4, \, \chi_1 = 0.9, \, \chi_2 = 0.9, \, \mathrm{MM} = 1.51 \times 10^{-2}$, panel (b)). The whitened frequency-domain channels are obtained as $|\tilde{A}(f)|/\sqrt{S_{A}(f)}$ and $|\tilde{E}(f)|/\sqrt{S_{E}(f)}$, with $S_{A,E}$ given in Eq.~\eqref{eq:tdi_psd_AE}, while
the time-domain channels are obtained through an inverse FFT of $\tilde{A}(f)/\sqrt{S_{A}(f)}$ and $\tilde{E}(f)/\sqrt{S_{E}(f)}$.
In both systems, the differences between the two models are largest around merger, and, as expected, they are more pronounced for the system with the highest mismatch. In the frequency domain, the two models are very similar for the equal-mass system, whereas for the $q=4$ system they differ significantly for $f \gtrsim 3 \times 10^{-3} \, \mathrm{Hz}$ in both channels.

\begin{figure}[t]
	\centering
	\includegraphics[width=\columnwidth]{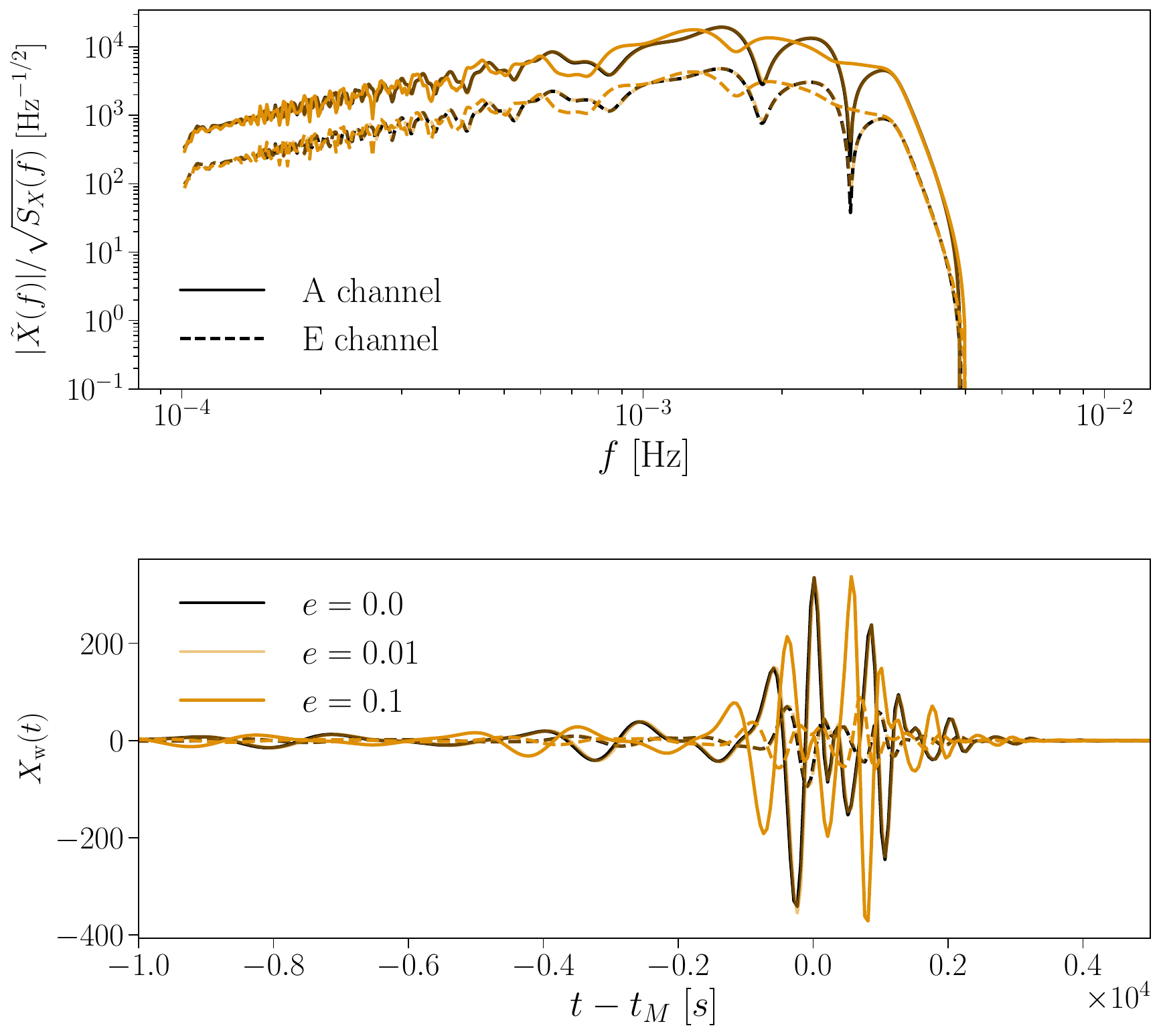}
	\caption{Whitened TDI channels for a system with $M = 10^{7}\,M_\odot$, $q = 4$, $\chi_1 = 0.2$, and $\chi_2 = 0.1$, in the zero-eccentricity case (black) and for $e = 0.01$ (light orange) and $e = 0.1$ (orange). All waveforms are generated with the \texttt{SEOBNRv5EHM} model, with $\zeta = \pi$. \emph{Top:} absolute value of the whitened TDI channels as a function of frequency. \emph{Bottom:} whitened time-domain TDI channels. The $A$ channel is shown as a solid line and the $E$ channel as a dashed line.
  The $e=0.01$ case is nearly indistinguishable from the quasicircular one. The remaining parameters are listed in Table~\ref{tab:params}.}
  \label{fig:TDI_FFT_and_TD_eccentric}
\end{figure}

For the eccentric systems of Sec.~\ref{sec:missing_eccentricity}, in Fig.~\ref{fig:TDI_FFT_and_TD_eccentric} we show the absolute value of the whitened TDI channels as a function of frequency (top), for three eccentricity cases ($e = 0.0, 0.01, 0.1$). The bottom panel shows the whitened time-domain TDI channels obtained as explained previously for the quasicircular case. The intermediate $e= 0.01$ case is very similar in morphology to the quasicircular one.
For $e = 0.1$, the TDI channels differ markedly from the zero-eccentricity case, in both the frequency and time domains.

\section{Biases in the quasicircular, aligned-spin case}
\label{sec:waveform_systematics_qc}

In this section, we assess the impact of waveform differences on the recovery of injected signals in PE for quasicircular, aligned-spin systems.
In particular, we analyze cases where we inject synthetic signals generated with the EOB model \texttt{SEOBNRv5PHM} and recover the parameters with the phenomenological \texttt{IMRPhenomTPHM} template (without the $(5,5)$ mode, see Sec.~\ref{waveform_generation}).
It is important to estimate the possible impact of employing different waveform models, and whether this could lead to significant misestimates of the parameters of the injected signals, with consequences for studies based on synthetic LISA data; the same issue will arise for real LISA observations, if the models used to analyze the data do not perfectly match the physical signals.
These points are addressed in more detail in Sec.~\ref{sec:impact_on_LISA_science}.

\begin{figure*}[t]
	\centering
	\includegraphics[height=0.455\linewidth]{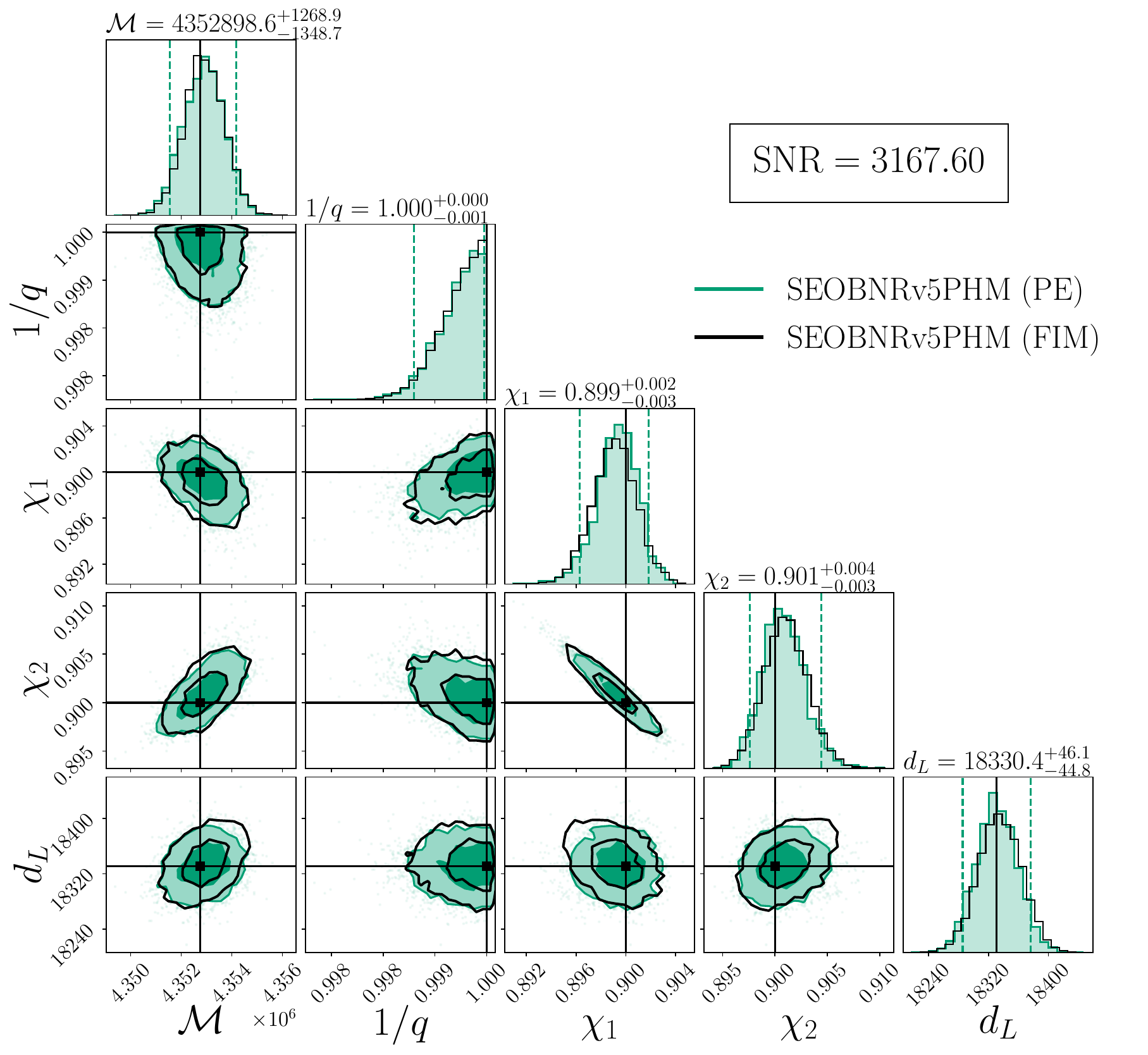}\hfill
	\includegraphics[height=0.455\linewidth]{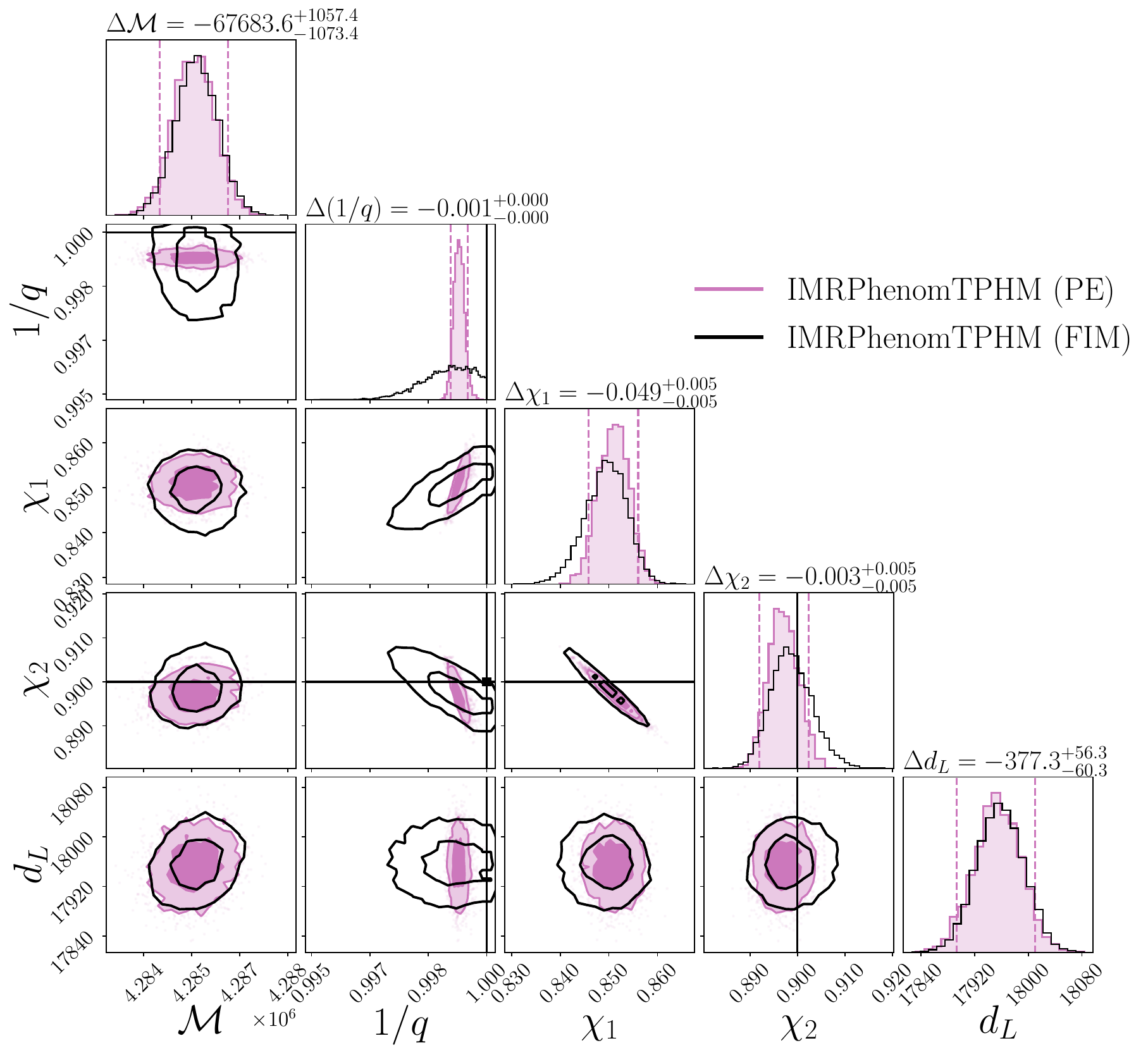}
	\caption{Posterior distributions of the intrinsic parameters from a Bayesian analysis of an injected \texttt{SEOBNRv5PHM} waveform with $M = 10^{7}\,M_\odot$, $q = 1$, $\chi_1 = 0.9$, and $\chi_2 = 0.9$, recovered using the \texttt{SEOBNRv5PHM} waveform model (green),
    and the \texttt{IMRPhenomTPHM} waveform model (pink), employing the \texttt{dynesty} sampler with $N_{\mathrm{live}} = 500$. In black we show the results from the FIM analysis.
The injected parameter values are indicated by solid black lines, while the dashed vertical lines denote the $90\%$ credible intervals of the posterior distributions.
The contours in the 2D panels represent the $50\%$ and $90\%$ credible regions.
The titles report the median (left panel) and the difference between the median and the injected value (right panel), together with the $90\%$ credible interval of the parameters recovered with the template waveform model.
The injected SNR is reported in the black box.
This is the configuration with the lowest mismatch $\mathrm{MM}$ between the two waveform models at the injected parameters (see Table~\ref{tab:QC_overlaps}).}
	\label{fig:1e7_q1_0.9_0.9_intrinsic}
\end{figure*}

As shown in Sec.~\ref{subsec:injection_setup}, the differences between the two models are most evident in the merger region. Since our sources can be considered ``merger-dominated'', we expect these discrepancies to be especially relevant when carrying out PE, leading to statistically significant biases in many of the recovered parameters.
We also show what happens when the same model (\texttt{SEOBNRv5PHM}) is used both to inject and to recover.
Since in this case there is no waveform mismatch and the data are noiseless, we expect the likelihood to peak at the injected parameters, and the posterior to be centered on them up to prior effects.
However, since these signals are very short and have extremely high SNRs, we find that, even when there is no difference between the models employed, the ``whole-sky'' runs sometimes fail to recover all the extrinsic parameters, and display the ``sky-mode jump'' described in Sec.~\ref{subsec:sky_degeneracies}. We emphasize that in this case the jump is not caused by a deformed likelihood surface, as it is in the case of different waveform models for injection and recovery. It is a practical problem in the sampling of multimodal and narrow posteriors.

We show the results from the ``sky-octants'' PE, combined as explained in Sec.~\ref{subsec:sky_degeneracies}. In some cases, the ``whole-sky'' PE results coincide with these once the number of live points is increased, while in others even the larger number of live points is insufficient to match the ``sky-octants'' result. We describe this in more detail in Appendix~\ref{app:nlive_behavior}.
Here we show only two cases, corresponding to the best and worst overlap at the injected parameters (Table~\ref{tab:QC_overlaps}), while all the others are presented in Appendix~\ref{app:QC_runs}. We then compare our results with the Fisher-information-matrix estimates of Sec.~\ref{subsec:fisher_matrix}, to assess their validity.

In Fig.~\ref{fig:1e7_q1_0.9_0.9_intrinsic}, we show the Bayesian posteriors of the intrinsic parameters for a PE run with $q = 1$ and a highly spinning configuration ($\chi_1 = \chi_2 = 0.9$). On the left, injection and recovery are both performed with \texttt{SEOBNRv5PHM}, whereas on the right the template is \texttt{IMRPhenomTPHM}. In the former case all the parameters are recovered correctly; in the latter, instead, we underestimate the luminosity distance $d_L$ and recover a lower primary spin. The chirp mass $\mathcal{M}$ and the mass ratio $q$ also deviate from their injected values (most notably the former), while the secondary spin $\chi_2$ is recovered within the $90\%$ credible interval (see Table~\ref{tab:bias_intrinsic}).
The residual SNR here is $\rho_{\mathrm{res}} = 81.9$.
When using the same model for injection and recovery, we recover the \textit{injected} sky mode $(n_0, s+)$, whereas when recovering with \texttt{IMRPhenomTPHM} the preferred sky mode is the \textit{reflected} one $(n_0, s-)$.
In this second case, the difference in log-likelihood between the \textit{injected} and \textit{reflected} sky modes is $\Delta \log \mathcal{L} = -39.56$, and the \textit{reflected} mode is favored with a $\log_{10}$ Bayes factor of $\log_{10} B = 17.03$.
The same figure also shows the Fisher-information-matrix results (black): they agree well with PE in the \texttt{SEOBNRv5PHM}--\texttt{SEOBNRv5PHM} case, but differ in the recovery of the mass ratio in the \texttt{SEOBNRv5PHM}--\texttt{IMRPhenomTPHM} case. The PE and the likelihood optimization also agree on the preferred sky mode.

\begin{figure*}[t]
	\centering
	\includegraphics[height=0.455\linewidth]{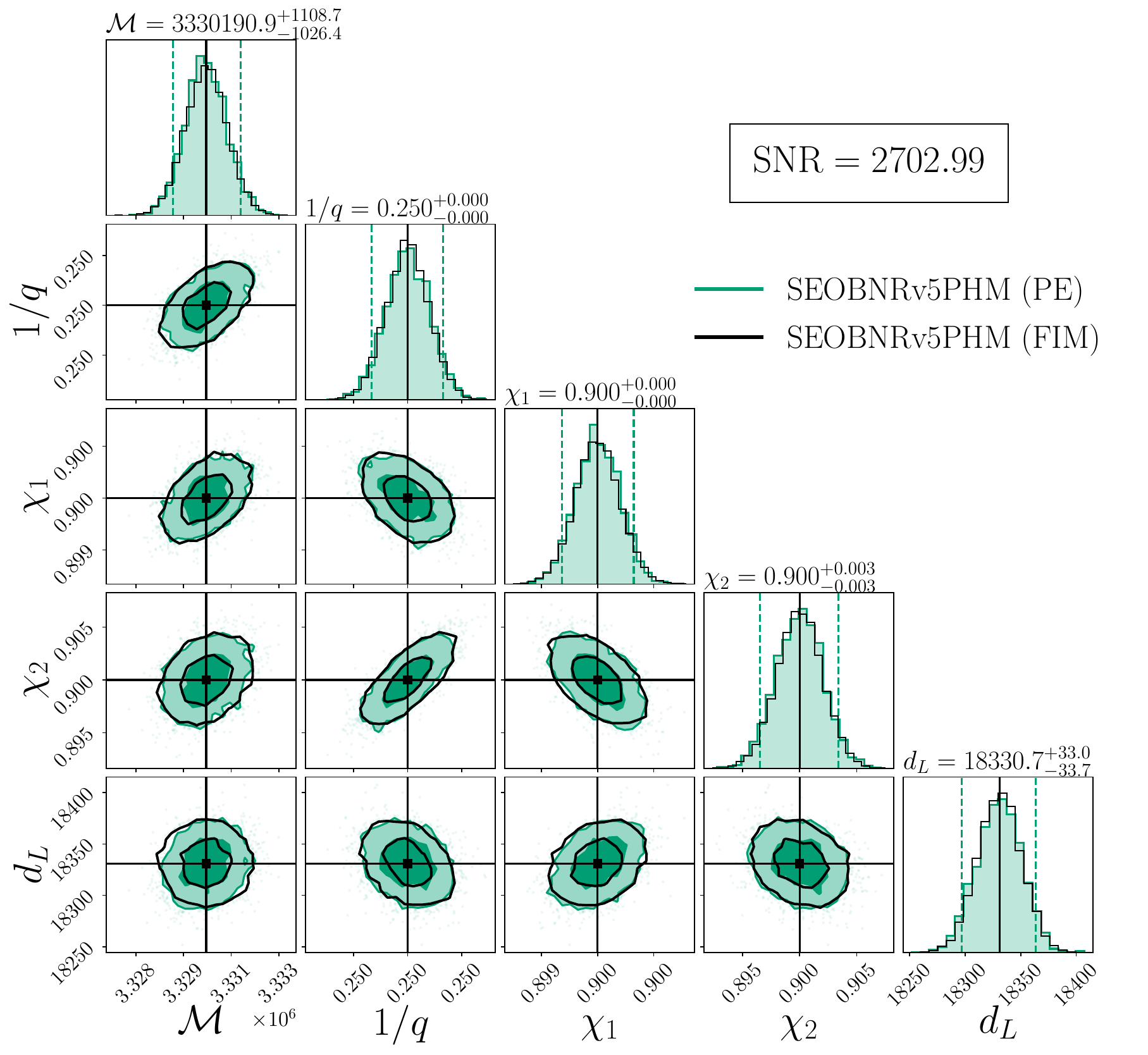}\hfill
	\includegraphics[height=0.455\linewidth]{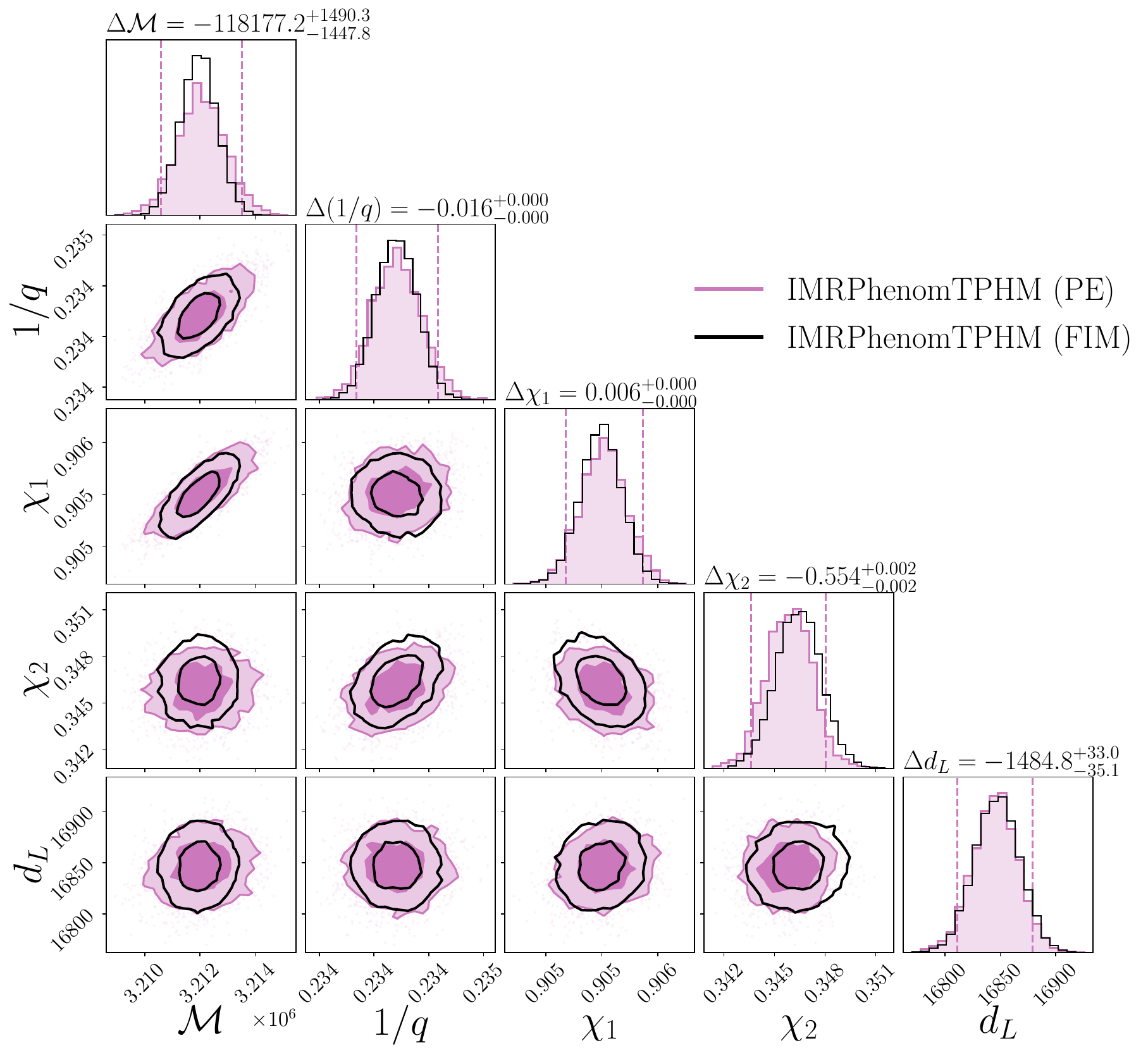}
	\caption{Same as Fig.~\ref{fig:1e7_q1_0.9_0.9_intrinsic}, but for $q = 4$.
This is the configuration with the highest mismatch $\mathrm{MM}$ between the two waveform models at the injected parameters (see Table~\ref{tab:QC_overlaps}).}
	\label{fig:1e7_q4_0.9_0.9_intrinsic}
\end{figure*}

When considering more unequal-mass systems ($q=4$), we find larger biases for the same spin configuration $\chi_1 = \chi_2 = 0.9$ (Fig.~\ref{fig:1e7_q4_0.9_0.9_intrinsic}); in particular, the secondary spin is strongly underestimated (Table~\ref{tab:bias_intrinsic}).
For this case, we have $\rho_{\mathrm{res}} = 185$.
Once again, recovering with \texttt{SEOBNRv5PHM} leads the sampler to the \textit{injected} sky mode, while with the \texttt{IMRPhenomTPHM} template the sampler identifies the \textit{reflected} sky mode, $(n_0, s-)$ in Eq.~\eqref{eq:sky_modes}.
Analyzing the results of the ``sky-octants'' PE, we find that the \textit{reflected} sky mode is indeed preferred over the \textit{injected} one, with a log-likelihood difference $\Delta \log \mathcal{L} = \log \mathcal{L}(n_0, s+) - \log \mathcal{L}(n_0, s-) = -35.14$, and a log-Bayes factor of $\log_{10} B = 15.28$ in favor of $(n_0, s-)$, consistent with the ``whole-sky'' PE.
In this case, the Fisher estimates are more consistent with the PE results for both recovery models.

For the runs that employ different waveform models, we observe a ``sky-mode jump'' in some cases (see Table~\ref{tab:mtot_comparison}); even when the \textit{injected} sky mode is recovered, the sky location, the inclination or polarization angle, and the merger time are in general biased (Table~\ref{tab:bias_extrinsic}).

\begin{table*}[t]
  \centering
  \caption{PE biases for the intrinsic parameters ($\mathcal{M}, 1/q, \chi_1, \chi_2, \chi_{\mathrm{eff}}, d_L$), for the different spin configurations $(\chi_1, \chi_2)$ and mass ratios $q=1$ and $q=4$, injecting \texttt{SEOBNRv5PHM} and recovering with \texttt{IMRPhenomTPHM}. We define $\Delta \theta = \theta_{\mathrm{median}} - \theta_{\mathrm{inj}}$ for each of the parameters, while $\sigma$ is the standard deviation associated with the posterior distribution.
  All runs use $N_{\mathrm{live}} = 500$, except for the equal-mass $(\chi_1, \chi_2) = (-0.7, -0.5)$ configuration, which uses $N_{\mathrm{live}} = 1000$, as reported in Appendix~\ref{app:QC_runs}. The injected effective spin $\chi_{\mathrm{eff}}$ is given at the top of each block, separately for the two mass ratios.}
  \label{tab:bias_intrinsic}
  \footnotesize
  \setlength{\tabcolsep}{6pt}%
  \setlength{\aboverulesep}{0pt}%
  \setlength{\belowrulesep}{0pt}%
  \setlength{\extrarowheight}{0pt}%
  \newcommand{\Tstrut}{\rule{0pt}{\dimexpr\ht\strutbox+3pt\relax}}%
  \begin{ruledtabular}
  \begin{tabular}{r r|r r r|r r r}
     & & \multicolumn{3}{c|}{$q=1$} & \multicolumn{3}{c}{$q=4$} \\ \cline{3-8}
    \multicolumn{1}{c}{\Tstrut$(\chi_1, \chi_2)$} & \multicolumn{1}{c|}{$\theta$} & \multicolumn{1}{c}{$\Delta\theta$} & \multicolumn{1}{c}{$\sigma$} & \multicolumn{1}{c|}{$\Delta\theta/\sigma$} & \multicolumn{1}{c}{$\Delta\theta$} & \multicolumn{1}{c}{$\sigma$} & \multicolumn{1}{c}{$\Delta\theta/\sigma$} \\
    \hline
    \multirow{7}{*}{$(-0.7,\, -0.5)$} & \Tstrut & \multicolumn{3}{c|}{$\chi_{\mathrm{eff}} = -0.60$} & \multicolumn{3}{c}{$\chi_{\mathrm{eff}} = -0.66$} \\ \cline{3-8}
     & \Tstrut$\mathcal{M}\,[M_\odot]$ & $3.75 \times 10^{4}$ & $2.52 \times 10^{3}$ & $1.49 \times 10$ & $-2.07 \times 10^{5}$ & $1.92 \times 10^{4}$ & $-1.08 \times 10$ \\
     & $1/q$ & $-6.38 \times 10^{-2}$ & $1.21 \times 10^{-3}$ & $-5.28 \times 10$ & $-1.96 \times 10^{-2}$ & $2.42 \times 10^{-3}$ & $-8.10$ \\
     & $\chi_1$ & $2.37 \times 10^{-1}$ & $3.94 \times 10^{-3}$ & $6.01 \times 10$ & $-9.04 \times 10^{-2}$ & $6.60 \times 10^{-3}$ & $-1.37 \times 10$ \\
     & $\chi_2$ & $-1.67 \times 10^{-1}$ & $3.27 \times 10^{-3}$ & $-5.12 \times 10$ & $-2.12 \times 10^{-1}$ & $1.72 \times 10^{-2}$ & $-1.23 \times 10$ \\
     & $\chi_{\mathrm{eff}}$ & $3.81 \times 10^{-2}$ & $2.88 \times 10^{-3}$ & $1.32 \times 10$ & $-1.16 \times 10^{-1}$ & $7.66 \times 10^{-3}$ & $-1.51 \times 10$ \\
     & $d_L\,[\mathrm{Mpc}]$ & $-1.65 \times 10^{3}$ & $8.06 \times 10$ & $-2.04 \times 10$ & $-6.92 \times 10^{2}$ & $1.29 \times 10^{2}$ & $-5.34$ \\
    \hline
    \multirow{7}{*}{$(0.7,\, -0.5)$} & \Tstrut & \multicolumn{3}{c|}{$\chi_{\mathrm{eff}} = 0.10$} & \multicolumn{3}{c}{$\chi_{\mathrm{eff}} = 0.46$} \\ \cline{3-8}
     & \Tstrut$\mathcal{M}\,[M_\odot]$ & $4.50 \times 10^{4}$ & $1.74 \times 10^{3}$ & $2.59 \times 10$ & $-8.91 \times 10^{4}$ & $1.66 \times 10^{3}$ & $-5.38 \times 10$ \\
     & $1/q$ & $-2.52 \times 10^{-2}$ & $1.02 \times 10^{-3}$ & $-2.47 \times 10$ & $-1.12 \times 10^{-2}$ & $1.56 \times 10^{-4}$ & $-7.16 \times 10$ \\
     & $\chi_1$ & $-2.90 \times 10^{-2}$ & $4.38 \times 10^{-3}$ & $-6.63$ & $1.77 \times 10^{-3}$ & $6.84 \times 10^{-4}$ & $2.59$ \\
     & $\chi_2$ & $4.60 \times 10^{-2}$ & $4.75 \times 10^{-3}$ & $9.69$ & $-4.14 \times 10^{-1}$ & $2.45 \times 10^{-3}$ & $-1.69 \times 10^{2}$ \\
     & $\chi_{\mathrm{eff}}$ & $1.57 \times 10^{-2}$ & $1.24 \times 10^{-3}$ & $1.27 \times 10$ & $-6.97 \times 10^{-2}$ & $5.23 \times 10^{-4}$ & $-1.33 \times 10^{2}$ \\
     & $d_L\,[\mathrm{Mpc}]$ & $-1.53 \times 10^{3}$ & $6.80 \times 10$ & $-2.26 \times 10$ & $-2.06 \times 10^{3}$ & $3.37 \times 10$ & $-6.12 \times 10$ \\
    \hline
    \multirow{7}{*}{$(0.0,\, 0.0)$} & \Tstrut & \multicolumn{3}{c|}{$\chi_{\mathrm{eff}} = 0.00$} & \multicolumn{3}{c}{$\chi_{\mathrm{eff}} = 0.00$} \\ \cline{3-8}
     & \Tstrut$\mathcal{M}\,[M_\odot]$ & $4.91 \times 10^{4}$ & $1.88 \times 10^{3}$ & $2.61 \times 10$ & $6.18 \times 10^{4}$ & $4.11 \times 10^{3}$ & $1.51 \times 10$ \\
     & $1/q$ & $-8.65 \times 10^{-3}$ & $3.02 \times 10^{-4}$ & $-2.86 \times 10$ & $1.59 \times 10^{-2}$ & $5.45 \times 10^{-4}$ & $2.91 \times 10$ \\
     & $\chi_1$ & $-1.51 \times 10^{-1}$ & $5.64 \times 10^{-3}$ & $-2.67 \times 10$ & $-4.76 \times 10^{-3}$ & $2.54 \times 10^{-3}$ & $-1.87$ \\
     & $\chi_2$ & $1.96 \times 10^{-1}$ & $6.74 \times 10^{-3}$ & $2.91 \times 10$ & $9.25 \times 10^{-2}$ & $1.09 \times 10^{-2}$ & $8.47$ \\
     & $\chi_{\mathrm{eff}}$ & $2.20 \times 10^{-2}$ & $1.48 \times 10^{-3}$ & $1.48 \times 10$ & $1.56 \times 10^{-2}$ & $1.91 \times 10^{-3}$ & $8.18$ \\
     & $d_L\,[\mathrm{Mpc}]$ & $-2.43 \times 10^{3}$ & $7.00 \times 10$ & $-3.47 \times 10$ & $-8.89 \times 10^{2}$ & $6.40 \times 10$ & $-1.39 \times 10$ \\
    \hline
    \multirow{7}{*}{$(0.9,\, 0.9)$} & \Tstrut & \multicolumn{3}{c|}{$\chi_{\mathrm{eff}} = 0.90$} & \multicolumn{3}{c}{$\chi_{\mathrm{eff}} = 0.90$} \\ \cline{3-8}
     & \Tstrut$\mathcal{M}\,[M_\odot]$ & $-6.77 \times 10^{4}$ & $6.49 \times 10^{2}$ & $-1.04 \times 10^{2}$ & $-1.18 \times 10^{5}$ & $8.89 \times 10^{2}$ & $-1.33 \times 10^{2}$ \\
     & $1/q$ & $-7.10 \times 10^{-4}$ & $1.37 \times 10^{-4}$ & $-5.20$ & $-1.57 \times 10^{-2}$ & $9.09 \times 10^{-5}$ & $-1.73 \times 10^{2}$ \\
     & $\chi_1$ & $-4.90 \times 10^{-2}$ & $3.14 \times 10^{-3}$ & $-1.56 \times 10$ & $5.52 \times 10^{-3}$ & $2.09 \times 10^{-4}$ & $2.65 \times 10$ \\
     & $\chi_2$ & $-3.05 \times 10^{-3}$ & $3.15 \times 10^{-3}$ & $-9.70 \times 10^{-1}$ & $-5.54 \times 10^{-1}$ & $1.36 \times 10^{-3}$ & $-4.09 \times 10^{2}$ \\
     & $\chi_{\mathrm{eff}}$ & $-2.60 \times 10^{-2}$ & $3.02 \times 10^{-4}$ & $-8.61 \times 10$ & $-1.01 \times 10^{-1}$ & $2.54 \times 10^{-4}$ & $-3.96 \times 10^{2}$ \\
     & $d_L\,[\mathrm{Mpc}]$ & $-3.77 \times 10^{2}$ & $3.54 \times 10$ & $-1.07 \times 10$ & $-1.49 \times 10^{3}$ & $2.08 \times 10$ & $-7.15 \times 10$ \\
  \end{tabular}
  \end{ruledtabular}
\end{table*}

The impact of waveform systematics for the systems considered here is strong, in most cases leading to statistically significant biases in the recovered parameters. Their significance is further enhanced by the narrow width of the Bayesian posteriors, a consequence of the high SNR. In fact, since $\sigma\propto 1/\rho$ while the systematic offset is independent of $\rho$, the ratio $\Delta\theta/\sigma$ grows linearly with the SNR.
We report all the PE biases in Table~\ref{tab:bias_intrinsic} (intrinsic parameters) and in Table~\ref{tab:bias_extrinsic} of Appendix~\ref{app:QC_runs} (extrinsic parameters), where we quote the difference between the median and the injected value, $\Delta \theta = \theta_{\mathrm{median}} - \theta_{\mathrm{inj}}$, together with the standard deviation $\sigma$ of the Bayesian posteriors. In most cases, the recovered parameters deviate from the injected values by many $\sigma$. Among the intrinsic parameters, the exceptions are $\chi_2$ for $q=1$, $(\chi_1, \chi_2) = (0.9, 0.9)$, and $\chi_1$ for $q=4$, $(\chi_1, \chi_2) = (0.7, -0.5)$ and $(0.0, 0.0)$.
The extrinsic parameters are also strongly biased, with a few exceptions. For $q=1$, all the extrinsic parameters except $\phi_0$ are recovered within $\sim 2\sigma$ for $(\chi_1, \chi_2) = (-0.7, -0.5)$, and $\iota$ is less biased for $(0.7, -0.5)$. For $q=4$, a less biased recovery occurs for $\phi_0$ in the $(0.7, -0.5)$ case, and for $\phi_0$, $\lambda$, $\beta$, and $\Delta t_M$ in the $(-0.7, -0.5)$ case. In general, even when we do not observe a sky-mode jump, the recovered sky location is shifted by several $\sigma$ from the injection.

\begin{figure*}
	\centering
	\includegraphics[width=\linewidth]{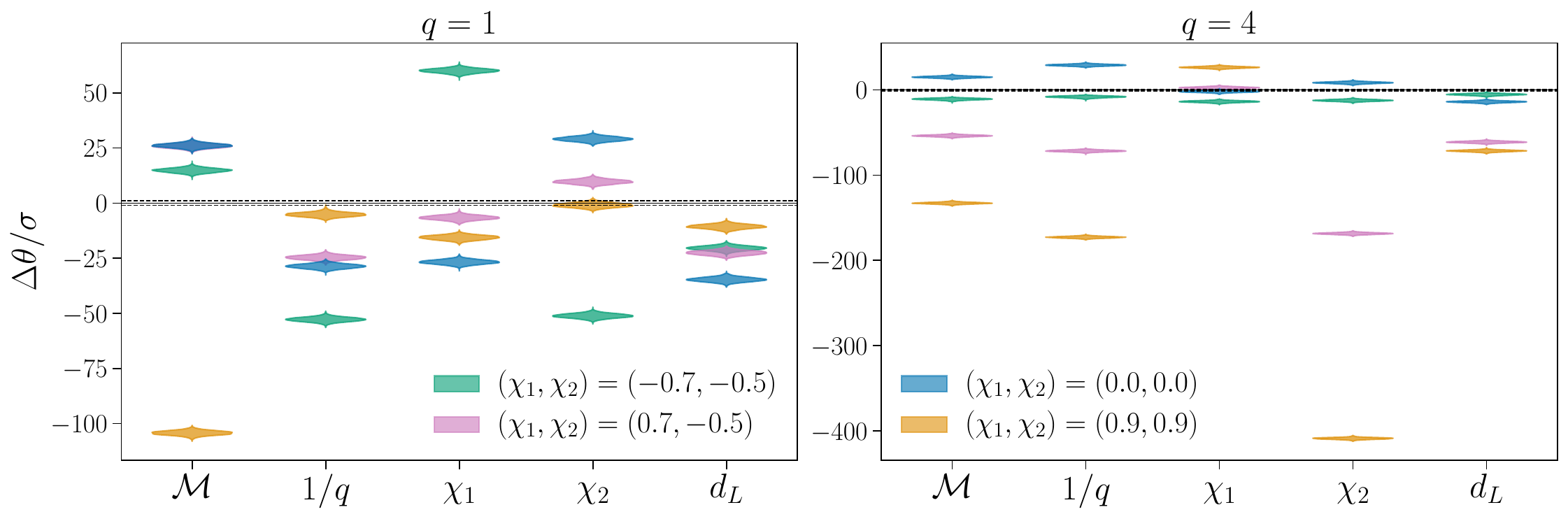}
	\caption{Biases for the intrinsic parameters ($\mathcal{M}, 1/q, \chi_1, \chi_2, d_L$), for the runs injecting a \texttt{SEOBNRv5PHM} signal and recovering with \texttt{IMRPhenomTPHM}. The different spin configurations are reported in the legend. On the $y$ axis, we report the ratio between the biases $\Delta \theta_i = \theta_{\mathrm{median}} - \theta_{\mathrm{inj}}$ and the standard deviations $\sigma_i$ of the Bayesian posteriors.
The horizontal dashed lines mark $\Delta \theta_i / \sigma_i = \pm 1$.
  All runs use $N_{\mathrm{live}} = 500$, except for the equal-mass $(\chi_1, \chi_2) = (-0.7, -0.5)$ configuration, which uses $N_{\mathrm{live}} = 1000$, as reported in Appendix~\ref{app:QC_runs}.}
	\label{fig:violin_QC_full_intrinsic}
\end{figure*}

It is also instructive to track how the biases vary across the different injected $\chi_1$, $\chi_2$, and mass-ratio configurations, as shown in Fig.~\ref{fig:violin_QC_full_intrinsic}.
In the equal-mass case ($q=1$), as shown in the left panel, the value of the chirp mass $\mathcal{M}$ is overestimated for all the spin configurations, except the ($0.9$, $0.9$) one, while $1/q$ is always underestimated, i.e., $q$ is overestimated (since the injected value sits at the boundary of the prior).
As for the spin components, $\chi_1$ is underestimated and $\chi_2$ overestimated for the opposite-sign configuration ($\chi_1 = 0.7, \chi_2 = -0.5$), and the trend is reversed for the negative-spin configuration, $\chi_1 = -0.7, \chi_2 = -0.5$, where our run recovers swapped spins, as shown in Fig.~\ref{fig:1e7_q1_-0.7_-0.5_intrinsic}. For $q=4$ (right panel), the biases grow substantially for the opposite-sign ($\chi_1 = 0.7, \chi_2 = -0.5$) and highly spinning ($\chi_1 = \chi_2 = 0.9$) configurations, while for the negative-spin and nonspinning ones they remain comparable to, or even smaller than, those in the equal-mass case; this is consistent with the larger mismatches between the two models found at higher mass ratios and large aligned spins, at least for ground-based detectors~\cite{Ramos-Buades:2023ehm}, and with the mismatches in Table~\ref{tab:QC_overlaps}. For $q=4$, the highly spinning configuration is the most biased in every parameter, whereas for $q=1$ no single configuration is.
Turning to the luminosity distance, for $q=1$, $d_L$ is best recovered for the $(0.9, 0.9)$ case, while for $q=4$ this happens in the negative-spin configuration ($\chi_1 = -0.7, \chi_2 = -0.5$). Interestingly, the luminosity distance is underestimated in all cases, for both mass ratios.

In Table~\ref{tab:bias_intrinsic}, we also report the biases in the effective spin, $\chi_{\mathrm{eff}} = (q \chi_1 + \chi_2)/(q + 1)$, computed from the posterior samples of $1/q$, $\chi_1$, and $\chi_2$. As expected, $\chi_{\mathrm{eff}}$ is generally more tightly constrained than the individual spin components. For $q=1$, its bias $\Delta\chi_{\mathrm{eff}}$ is in most cases smaller than those of $\chi_1$ and $\chi_2$, while for $q=4$ it lies between the two. However, since the posterior of $\chi_{\mathrm{eff}}$ is also narrower, the biases in units of $\sigma$ are generally of the same order as those of the individual spins, and $\chi_{\mathrm{eff}}$ is still recovered many $\sigma$ away from the injected value in all cases.

\begin{table}[ht]
  \centering
  \caption{
    For each of the quasicircular runs ($M = 10^{7}\,M_\odot$) injecting \texttt{SEOBNRv5PHM} and recovering with \texttt{IMRPhenomTPHM}, we report the following values: the SNR of the injection ($\rho_{\mathrm{inj}}$),
  the mismatch between injection and template at the injected parameters ($\mathrm{MM}$, Eq.~\eqref{eq:mismatch}),
  the maximum log-likelihood obtained by maximizing only over the luminosity distance and the parameters used for the mismatch ($\log\mathcal{L}_{\mathrm{max}}^{\mathrm{MM}}$; see Eq.~\eqref{eq:lnL_overlap}),
  the maximum log-likelihood from the PE runs ($\log\mathcal{L}_{\mathrm{max}}$), and the residual SNR relative to the injected one ($\rho_{\mathrm{res}}/\rho_{\mathrm{inj}}$).
  }
  \label{tab:QC_overlaps}
  \footnotesize
  \setlength{\tabcolsep}{1.4pt}%
  \begin{ruledtabular}
  \begin{tabular}{r|ccccc}
    $(\chi_1, \chi_2)$ & $\rho_{\mathrm{inj}}$ & $\mathrm{MM}$ & $\log\mathcal{L}_{\mathrm{max}}^{\mathrm{MM}}$ & $\log\mathcal{L}_{\mathrm{max}}$ & $\rho_{\mathrm{res}}/\rho_{\mathrm{inj}}$ \\
    \hline
    \multicolumn{6}{l}{$q = 1$} \\
    $(-0.7, -0.5)$ & $1.27\times10^{3}$ & $1.86\times10^{-3}$ & $-2.99\times10^{3}$ & $-3.56\times10^{2}$ & $2.10\times10^{-2}$ \\
    $(0.7, -0.5)$ & $1.64\times10^{3}$ & $2.03\times10^{-3}$ & $-5.47\times10^{3}$& $-1.68\times10^{3}$ & $3.53\times10^{-2}$ \\
    $(0.0, 0.0)$ & $1.63\times10^{3}$ & $1.95\times10^{-3}$ & $-5.19\times10^{3}$ & $-8.81\times10^{2}$ & $2.58\times10^{-2}$ \\
    $(0.9, 0.9)$ & $3.17\times10^{3}$ & $1.35\times10^{-3}$ & $-1.35\times10^{4}$ & $-3.35\times10^{3}$ & $2.58\times10^{-2}$ \\
    \hline
    \multicolumn{6}{l}{$q = 4$} \\
    $(-0.7, -0.5)$ & $8.63\times10^{2}$ & $2.55\times10^{-3}$ & $-1.90\times10^{3}$ & $-1.55\times10^{3}$ & $6.44\times10^{-2}$ \\
    $(0.7, -0.5)$ & $1.77\times10^{3}$ & $8.22\times10^{-3}$ & $-2.58\times10^{4}$ & $-4.47\times10^{3}$ & $5.34\times10^{-2}$ \\
    $(0.0, 0.0)$ & $9.49\times10^{2}$ & $3.25\times10^{-3}$ & $-2.92\times10^{3}$ & $-1.75\times10^{3}$ & $6.23\times10^{-2}$ \\
    $(0.9, 0.9)$ & $2.70\times10^{3}$ & $1.51\times10^{-2}$ & $-1.09\times10^{5}$ & $-1.72\times10^{4}$ & $6.85\times10^{-2}$ \\
  \end{tabular}
  \end{ruledtabular}
\end{table}

To estimate the effects of waveform systematics on the analysis of LISA signals, for each of our quasicircular runs we compute a set of quantities that characterize the differences between the two waveform models, as shown in Table~\ref{tab:QC_overlaps}.
These are: the SNR of the injection, $\rho_{\mathrm{inj}}$; the mismatch $\mathrm{MM}$ between the two models at the injected parameters; the log-likelihood maximized only over the luminosity distance and the parameters entering the mismatch ($d_L$, $t_M$, $\psi$, $\phi_0$; Eq.~\eqref{eq:lnL_overlap}), $\log\mathcal{L}_{\mathrm{max}}^{\mathrm{MM}}$; the maximum log-likelihood from the full PE run, $\log\mathcal{L}_{\mathrm{max}}$; and the residual SNR relative to the injected one, $\rho_{\mathrm{res}}/\rho_{\mathrm{inj}}$. We note that the equal-mass case with $(\chi_1,\chi_2)=(-0.7,-0.5)$ employs $N_{\mathrm{live}} = 1000$, as explained in Appendix~\ref{app:QC_runs}.
As expected, the mismatch, as defined in Eq.~\eqref{eq:mismatch}, is smaller for the $q=1$ systems and larger for $q=4$, where the two models differ the most.
In particular, both the smallest and the largest mismatch $\mathrm{MM}$ at the injected parameters are found for the highly spinning configuration ($\chi_1 = \chi_2 = 0.9$), for $q=1$ and $q=4$, respectively.
For $q=1$, the fractional residual SNR is lowest for the negative-spin configuration, and highest for the $\chi_1 = 0.7, \chi_2 = -0.5$ one; in the unequal-mass case, instead, the latter has the lowest fractional residual SNR, while the highly spinning one has the highest. In general, the fractional residual SNR is larger for $q=4$ than for $q=1$, as expected from the larger mismatches.
The implications of such a residual for the LISA global fit are further discussed in Sec.~\ref{sec:impact_on_LISA_science}.

\subsection{Extension of the parameter-space coverage}
\label{subsec:fisher_coverage_qc}

We extend our investigation of systematic uncertainties to a broader parameter space using the likelihood-optimization method described in Sec.~\ref{subsec:likelihood_optimization}.
We consider binaries with a total mass of $M = 10^7 \, M_{\odot}$ and mass ratios $q=1$ and $q=4$, varying both component spins across their full allowed range while keeping all other parameters fixed to the values in \cref{tab:params}.
Because the luminosity distance is held constant, the SNR varies across the spin parameter space, increasing from negative to positive spins.
The SNRs are also generally lower for unequal-mass systems, ranging from approximately 500 to 2700 for $q=4$, compared to 1100 to 3200 for $q=1$.

\begin{figure*}
  \centering
  \includegraphics[width=\textwidth]{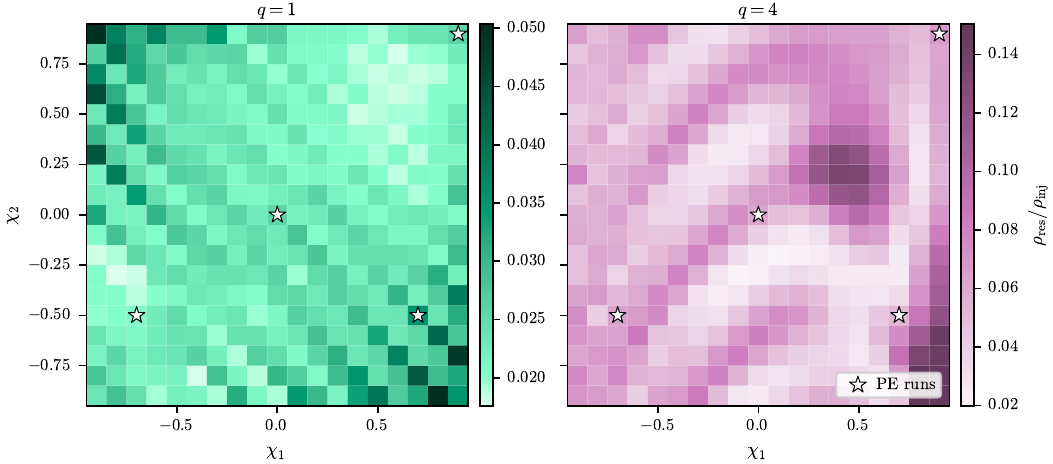}
  \caption{Fractional residual SNR due to waveform differences across the aligned-spin plane, for $q=1$ (left) and $q=4$ (right).
	We inject a quasicircular signal using the \texttt{SEOBNRv5PHM} waveform model with $M = 10^{7} \, M_{\odot}$ and the remaining parameters of \cref{tab:params}, and
	recover it with an \texttt{IMRPhenomTPHM} template in each of the eight sky octants.
	Stars mark the four spin configurations for which full \texttt{dynesty} runs are available (\cref{tab:QC_overlaps}).
	}
  \label{fig:qc_residual_snr}
\end{figure*}

In \cref{fig:qc_residual_snr}, we show the fractional residual SNR as a function of the injected component spins, $\chi_1$ and $\chi_2$, for equal-mass (left) and unequal-mass (right) binaries.
Overall, the fractional residuals are smaller for equal-mass systems, with values up to $5\%$, whereas for $q=4$ they can reach up to $15\%$.

For equal-mass binaries, the residuals exhibit the expected symmetry under exchange of the two component spins, since the waveform is invariant under $m_1\leftrightarrow m_2$, $\chi_1\leftrightarrow\chi_2$ (up to a phase shift of $\pi$ in the odd-$m$ modes).
They are largest when the spins have similar magnitudes but opposite signs, indicating that waveform differences are particularly pronounced for such configurations.
In contrast, the fractional residuals are relatively small when both spins have large magnitudes and the same sign.
Among these configurations, binaries with both spins aligned with the orbital angular momentum exhibit larger absolute residuals than those with both spins antialigned, due to their larger SNRs.

For unequal-mass binaries ($q=4$), the residuals become more pronounced for large positive values of the primary spin $\chi_1$, particularly when the secondary spin $\chi_2$ is negative.
Additionally, there is a second region with large fractional residuals at moderate spins. Repeating the fit with identical mode content in both the signal and the template, including either the $(2,2)$ and $(3,3)$ modes or the $(2,2)$ and $(4,4)$ modes, reveals that the inferred values of $\chi_2$ are biased in opposite directions. This indicates that when both are included simultaneously, the competing effects degrade the quality of the fit and result in a large residual. No such competition between modes was observed in the other regions of spin space explored.

\begin{figure}
  \centering
  \includegraphics[width=\columnwidth]{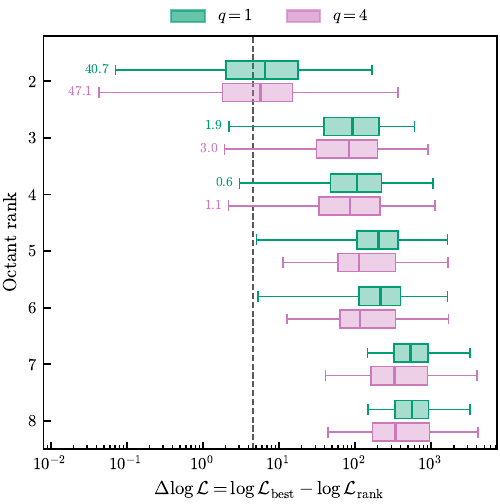}
  \caption{Octant hierarchy across the quasicircular spin grid of
	Fig.~\ref{fig:qc_residual_snr}, for $q=1$ and $q=4$.
  For every grid point the eight octant maxima returned by the search are ordered
	from best to worst, and we plot the gap $\Delta \log \mathcal{L} = \log
	\mathcal{L}_{\mathrm{best}} - \log \mathcal{L}_{\mathrm{rank}}$ of each secondary octant from
	the winner (nonnegative by construction, unlike the signed difference between the \textit{injected} and \textit{reflected} sky modes used in the text).
  The boxes span the interquartile range, the line inside each box marks the median, and the whiskers extend to the minimum and maximum over the grid.
  The dashed line marks $\Delta \log \mathcal{L} = \log 100 \simeq 4.6$, which corresponds to a 1\% probability of jumping from the best sky mode to a secondary mode. The numbers on the left give the percentage of grid points below this threshold.
  For a substantial fraction of the spin plane, the second-best octant lies within this threshold, while the remaining octants are strongly disfavored.}
  \label{fig:qc_octant_hierarchy}
\end{figure}

In \cref{fig:qc_octant_hierarchy}, we examine the relative likelihoods of the eight sky octants across the quasicircular spin parameter space. Here we briefly describe how to interpret the $\Delta\log\mathcal{L}$ axis in this figure. We aim to find the probability of a walker accepting a jump from the ``best'' sky mode to a secondary mode. In the Metropolis--Hastings algorithm, the acceptance probability is given by $\alpha = \min[1, P(\theta_{\rm{secondary}})/P(\theta_{\rm{best}})]$, where $P(\theta_{\rm{secondary}})$ and $P(\theta_{\rm{best}})$ are the posterior probabilities of the secondary and best points. Under the assumption that the prior weight at both points is the same, $\log \alpha = \log \mathcal{L}_{\rm{secondary}} - \log \mathcal{L}_{\rm{best}} = -\Delta\log\mathcal{L}$. Therefore, the dashed line at $\Delta\log\mathcal{L} = \log 100 \simeq 4.6$ corresponds to an $\alpha = \exp(-\log 100) = 1\%$ probability of jumping from the best sky mode to a secondary mode.

We find a clear hierarchy among the sky octants, with only the second-best octant providing a significant alternative to the preferred sky location. For both mass ratios, a substantial fraction of configurations exhibit a secondary mode with nonnegligible likelihood, and in some cases the two leading modes are nearly degenerate. The distributions of $\Delta\log\mathcal{L}$ are broadly similar in the two cases, although secondary modes are slightly more prominent for unequal-mass systems. Notably, the second-best octant almost always corresponds to the latitude-reflected sky position, $\beta_L\to-\beta_L$, within the same LISA-frame longitude quadrant, consistent with Refs.~\cite{Marsat:2020rtl, Yi:2026ucv}: a reflection about the plane of the constellation leaves the instantaneous response invariant at all frequencies, and is broken only by the motion of the detector during the signal, whereas the longitude shifts $n_{1,2,3}$ are exact only in the LWA and are also broken by the frequency dependence of the full response near merger. The remaining six octants are generally strongly disfavored, indicating that the sky-location ambiguity is effectively dominated by two competing modes.

\begin{figure}
	\centering
	\includegraphics[width=\columnwidth]{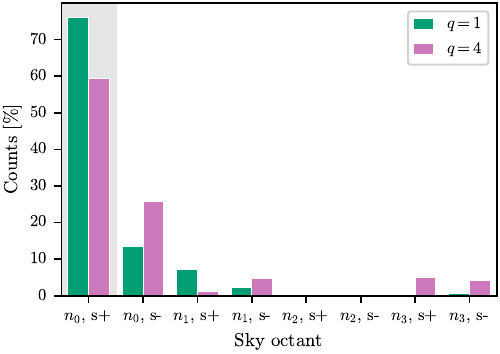}
	\caption{Fraction of the quasicircular spin grid on which each sky octant attains the highest
	log-likelihood, for $q=1$ and $q=4$.
  At each of the injected spin pairs, we inject a quasicircular \texttt{SEOBNRv5PHM} signal with
	$M = 10^{7} \, M_{\odot}$ and the remaining parameters of
	Table~\ref{tab:params}, and recover it with an \texttt{IMRPhenomTPHM} template in each of the eight octants of
	Eq.~\eqref{eq:sky_modes}.
  The bars give the share of grid points at which each octant wins.
  The injected sky position falls in $(n_0, s+)$, shaded.}
	\label{fig:qc_octant_accuracy}
\end{figure}

In Fig.~\ref{fig:qc_octant_accuracy}, we instead study the distribution of the ``winning octant'', i.e., the one with the highest log-likelihood among the eight, again for all the systems considered above. The histograms show the fraction of grid points at which each octant wins.
For $q=1$, the \textit{injected} sky mode is recovered $\simeq 75 \%$ of the time, while the \textit{reflected} sky mode is selected on $ \simeq 15 \%$ of the spin grid; $(n_1, s+)$ and $(n_1, s-)$ are then selected for less than $10 \%$ of the systems, while the other modes are essentially never selected.
For $q=4$ the search prefers the \textit{reflected} sky mode $(n_0, s-)$ on $ \simeq 25\%$ of the grid and recovers the true octant on $\simeq 60\%$ of it, with the rest distributed over $(n_1,s-)$, $(n_3,s+)$, $(n_3,s-)$ and, to a smaller extent, $(n_1,s+)$. The \textit{antipodal} sky mode $(n_2, s-)$, and its reflected counterpart $(n_2, s+)$, are essentially never selected for either mass ratio. The waveform-model mismatch alone is therefore enough to produce the sky-mode jump described in Sec.~\ref{subsec:sky_degeneracies} over a significant part of the spin plane, especially for more unequal-mass systems.

\subsection{Mismatch across different total masses}
\label{subsec:mismatch_mtot}

We calculate the mismatch between \texttt{SEOBNRv5PHM} and \texttt{IMRPhenomTPHM} as a function of the total mass $M$.
While biases, residual SNR, and sky-mode jumps provide detailed insight into differences between waveform models, we also consider the mismatch given its widespread use as a proxy for waveform accuracy for ground-based detectors.
Furthermore, computing the mismatch is significantly less computationally expensive than performing a full likelihood optimization.

\begin{figure*}
	\centering
	\includegraphics[width=\textwidth]{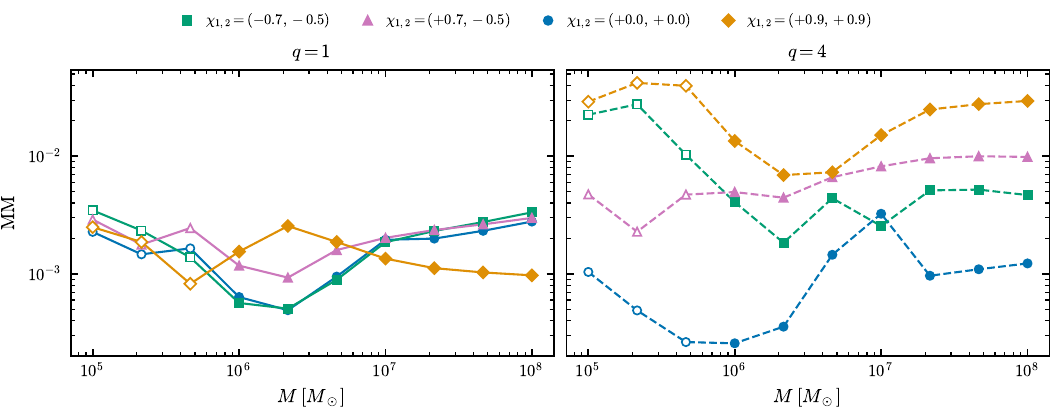}
	\caption{Mismatches between \texttt{SEOBNRv5PHM} and \texttt{IMRPhenomTPHM} across different values of the total mass $M$ of the system, for different mass ratios $q$ and spin configurations $\chi_{1,2}$;
   the rest of the parameters are the same as in Table~\ref{tab:params}. For some of the lower-mass systems, identified with empty markers, only the last two months of the signal before merger are considered, to keep the computational cost feasible.}
	\label{fig:mismatch}
\end{figure*}

In \cref{fig:mismatch} we show $\mathrm{MM}$, computed following \cref{eq:mismatch}, for the different spin configurations and total masses $M \in [10^{5}, 10^{8}] \, M_\odot$, using the \texttt{SciRDv1} PSD described
in \cref{eq:tdi_psd}. All the other parameters are the same as in \cref{tab:params}.

In order to keep the computational cost feasible, the low-mass systems denoted by empty markers in Fig.~\ref{fig:mismatch} are generated only for the last two months prior to merger.
In this lower-mass case the signals extend to the high-frequency region where nulls are present in the LISA PSD (see also Appendix~\ref{app:LISA_orbits}).
Since the PSD of \cref{eq:tdi_psd} assumes a constant armlength, these nulls are fixed in frequency, with the first at ${\approx} 60 \, \rm{mHz}$ and subsequent ones at multiples of this.
Robust analyses of these systems require a more careful treatment of the LISA PSD, e.g., via time-frequency analysis, which is beyond the scope of this work.
Here, we mask out the frequencies that lie within 5\% of any null.

For the equal-mass case, the mismatches span from $\simeq 5 \times 10^{-4}$ to $\simeq 3.5 \times 10^{-3}$; for all the spin configurations, with the exception of $(\chi_1, \chi_2) = (0.9, 0.9)$, the mismatch decreases with increasing total mass up to $M \simeq 2 \times 10^{6}\,M_\odot$, where it reaches a minimum, and then increases again.
In the $q=4$ case, mismatches are noticeably higher for all the spin configurations, reaching $\mathrm{MM} \simeq 4 \times 10^{-2}$ at the low-mass end for the highly spinning one. Here the trend described above is less evident: $M \simeq 2 \times 10^{6}\,M_\odot$ still gives the lowest value for the negative-spin and highly spinning configurations, while for the other two the minimum lies at lower masses.

We note that analogous spaghetti plots used to assess waveform accuracy for ground-based detectors typically involve averaging over signal parameters, such as the source position, polarization angle, and reference phase~\cite{Pompili:2023tna}, thereby smoothing out some of the sharp features in the mismatch curves.\footnote{This is in addition to the maximization over these parameters in the template.}
Here, instead, we fix these parameters to the same values adopted throughout the rest of our simulations.
This facilitates a direct comparison with our other results, at the expense of retaining these features.
In particular, we observe that the reference phase can have a measurable impact on the mismatch.
This is because the reference phase is defined at a reference frequency during the inspiral, whereas the models differ most at merger, with the accumulated phase difference depending on the reference phase.

\subsection{Variation with total mass}
\label{subsec:variation_mtot}

With the likelihood-optimization method, we also study the effect of using two different waveform models for the quasicircular case at a lower total mass, $M = 4 \times 10^{6}\,M_\odot$. The results for the eight systems (two mass ratios and four spin configurations) are reported in Table~\ref{tab:mtot_comparison}.

We find that the residual SNR $\rho_{\mathrm{res}}$ is appreciably lower at $M = 4\times10^{6}\,M_\odot$ for four of the eight systems, changes by at most a few percent for three (the two negative-spin systems and the $q=4$ opposite-sign one), and is higher only for the equal-mass, highly spinning system. Since the injected SNR also changes with the total mass, $\rho_{\mathrm{res}}/\rho_{\mathrm{inj}}$ provides a more direct comparison: at the lower mass it is smaller for the negative-spin and nonspinning configurations, and larger for the highly spinning one, for both mass ratios; for the opposite-sign configuration, it decreases for $q=1$ and increases for $q=4$.

The preferred sky mode is the same at the two masses for all systems except the $q=4$, highly spinning one, for which we recover the correct sky mode $(n_0, s+)$ at the lower mass instead of the \textit{reflected} sky mode $(n_0, s-)$.
We also compare the difference in log-likelihood between the \textit{injected} and \textit{reflected} sky modes, $\Delta\log\mathcal{L} = \log\mathcal{L}(n_0, s+) - \log\mathcal{L}(n_0, s-)$, whose magnitude measures how strongly the degeneracy between the two is broken. At the lower mass, $|\Delta\log\mathcal{L}|$ is larger for all the equal-mass systems and, by a smaller amount, for the negative-spin and nonspinning $q=4$ systems; for the remaining two $q=4$ systems it is smaller, and for the highly spinning one it also changes sign. With the exception of the $q=1$, highly spinning system, a decrease (increase) of the fractional residual SNR at the lower mass is accompanied by an increase (decrease) of $|\Delta\log\mathcal{L}|$. As already mentioned, the larger $|\Delta\log\mathcal{L}|$ found for most systems, and for all the equal-mass ones, is consistent with the detector motion (and the departure from the LWA at higher frequencies) having a larger impact on lower-mass systems, whose signals are longer.

Finally, we compare these trends with the mismatches of Sec.~\ref{subsec:mismatch_mtot}. For $q=1$, the mismatch and the fractional residual SNR change in the same direction for all four spin configurations: both are lower at the lower mass, except for the highly spinning system, for which both are higher. For $q=4$, they instead change in opposite directions in three cases out of four, the exception being the nonspinning system (for the negative-spin one, interpolating Fig.~\ref{fig:mismatch} gives $\mathrm{MM} \simeq 3.7\times10^{-3}$ at $M = 4\times10^{6}\,M_\odot$). A similar picture holds for the sky-mode preference: the mismatch and $|\Delta\log\mathcal{L}|$ change in opposite directions for three of the $q=1$ systems (all but the highly spinning one), and in the same direction for three of the $q=4$ systems (all but the nonspinning one). The mismatch at the injected parameters is therefore not a reliable indicator of how the residual SNR, or the strength of the sky-mode preference, varies with the total mass.

\begin{table}
	\caption{
    Residual SNR $\rho_\mathrm{res}$, fractional residual $\rho_\mathrm{res} / \rho_\mathrm{inj}$, recovered sky mode and $\Delta\log\mathcal{L} = \log\mathcal{L}(n_0, s+) - \log\mathcal{L}(n_0, s-)$ for the eight systems at two total masses. The injection lies in octant $(n_0, s+)$, so $\Delta\log\mathcal{L} > 0$ means the true octant is preferred over its mirror. These results are obtained using the likelihood-optimization method.}
	\label{tab:mtot_comparison}
	\footnotesize
	\begin{ruledtabular}
		\begin{tabular}{crrrcr}
			$q$ & $(\chi_1, \chi_2)$ & $\rho_\mathrm{res}$ & $\rho_{\rm{res}} / \rho_{\rm{inj}}$ & Sky mode & $\Delta\log\mathcal{L}$ \\
			\hline\noalign{\vskip 3pt}
			\multicolumn{6}{c}{$M = 10^{7}\,M_\odot$} \\
			\hline
			\multirow{4}{*}{1}
			  & $(-0.7, -0.5)$ & $2.66\times10$ & $2.1\times10^{-2}$  & $(n_0, s+)$ & $+0.18$ \\
			  & $(0.7, -0.5)$  & $5.79\times10$ & $3.5\times10^{-2}$ & $(n_0, s+)$ & $+9.13$ \\
			  & $(0.0, 0.0)$   & $4.19\times10$ & $2.6\times10^{-2}$ & $(n_0, s+)$ & $+10.17$ \\
			  & $(0.9, 0.9)$   & $8.19\times10$ & $2.6\times10^{-2}$ & $(n_0, s-)$ & $-40.08$ \\
			\cline{2-6}
			\multirow{4}{*}{4}
			  & $(-0.7, -0.5)$ & $5.55\times10$ & $6.4\times10^{-2}$ & $(n_0, s-)$ & $-8.91$ \\
			  & $(0.7, -0.5)$  & $9.45\times10$ & $5.3\times10^{-2}$ & $(n_0, s+)$ & $+74.92$ \\
			  & $(0.0, 0.0)$   & $5.91\times10$ & $6.2\times10^{-2}$ & $(n_0, s+)$ & $+9.85$ \\
			  & $(0.9, 0.9)$   & $1.86\times10^{2}$ & $6.9\times10^{-2}$ & $(n_0, s-)$ & $-33.97$ \\
			\hline\noalign{\vskip 3pt}
			\multicolumn{6}{c}{$M = 4\times10^{6}\,M_\odot$} \\
			\hline
			\multirow{4}{*}{1}
			  & $(-0.7, -0.5)$ & $2.69\times10$ & $1.8\times10^{-2}$ & $(n_0, s+)$ & $+20.13$ \\
			  & $(0.7, -0.5)$  & $4.04\times10$ & $2.4\times10^{-2}$ & $(n_0, s+)$ & $+43.50$ \\
			  & $(0.0, 0.0)$   & $2.88\times10$ & $1.7\times10^{-2}$ & $(n_0, s+)$ & $+57.97$ \\
			  & $(0.9, 0.9)$   & $1.07\times10^{2}$ & $4.2\times10^{-2}$ & $(n_0, s-)$ & $-148.93$ \\
			\cline{2-6}
			\multirow{4}{*}{4}
			  & $(-0.7, -0.5)$ & $5.38\times10$ & $5.3\times10^{-2}$ & $(n_0, s-)$ & $-12.71$ \\
			  & $(0.7, -0.5)$  & $9.43\times10$ & $6.3\times10^{-2}$ & $(n_0, s+)$ & $+70.42$ \\
			  & $(0.0, 0.0)$   & $3.89\times10$ & $3.8\times10^{-2}$ & $(n_0, s+)$ & $+10.92$ \\
			  & $(0.9, 0.9)$   & $1.54\times10^{2}$ & $8.1\times10^{-2}$ & $(n_0, s+)$ & $+27.01$ \\
		\end{tabular}
	\end{ruledtabular}
\end{table}

\section{Effects of missing eccentricity}
\label{sec:missing_eccentricity}

In this section, we focus on the effects of neglecting eccentricity when analyzing MBHB signals.
Because GW emission circularizes the orbit~\cite{Peters:1964zz}, MBHBs have traditionally been expected to enter the detector band with low eccentricity, so one may think that quasicircular waveform models are sufficient to describe such signals without significant biases. This expectation, however, does not hold universally: as discussed in Sec.~\ref{sec:introduction}, interactions with stars, gas, or a third MBH can leave the binary with a substantial eccentricity when it enters the LISA band.

For ground-based detectors, neglecting eccentricity is known to bias, in particular, the chirp mass (see, e.g., Refs.~\cite{Favata:2021vhw, OShea:2021faf, Divyajyoti:2023rht, RoyChowdhury:2026xgb}). The detectability of eccentricity in LISA MBHB signals, and the biases from recovering eccentric signals with quasicircular templates, have been studied in Refs.~\cite{Porter:2010mb, Garg:2023lfg, Garg:2024oeu, Yang:2026mam, Zhong:2026pjg}. The closest study to ours is Ref.~\cite{Yang:2026mam}, which combines Bayesian inference with FIM-based bias estimates in the linear approximation (see Appendix~\ref{sec:cv_bias}) to quantify the biases in the chirp mass, symmetric mass ratio, and luminosity distance of MBHBs, using nonspinning, inspiral-only frequency-domain waveforms. For LISA, its authors find that these biases become comparable to the statistical uncertainties already for eccentricities of $e \sim 10^{-2}$--$10^{-1}$, defined at a reference frequency of $10^{-4}\,\mathrm{Hz}$, although for systems lighter than those considered here. Reference~\cite{Zhong:2026pjg} instead includes eccentricity in the templates and shows, with an FIM analysis of simulated population catalogs, that it improves the precision of the sky localization and luminosity-distance measurements. However, eccentric waveform models are usually more computationally expensive than their quasicircular counterparts, and they add two parameters to the search, which makes Bayesian inference with eccentric templates significantly costlier and quasicircular templates a tempting choice.

Dealing with high-mass MBHBs, characterized by large SNRs and short signal durations, requires stringent standards on waveform accuracy; it is therefore essential to quantify the impact of missing physics.
In this work, we inject an \textit{eccentric} signal and recover it with a \textit{quasicircular} template, using inspiral-merger-ringdown (IMR), aligned-spin waveforms with higher modes and the full time-domain LISA response, and we assess the effects on PE, including the sky-mode recovery. As shown in Sec.~\ref{subsec:injection_setup} (see Fig.~\ref{fig:TDI_FFT_and_TD_eccentric}), the TDI channel morphology changes significantly for $e = 0.1$, so we expect substantial PE biases at moderate eccentricities.

\texttt{SEOBNRv5EHM} does not exactly reduce to \texttt{SEOBNRv5HM} at zero eccentricity, and for these high-SNR signals this already produces small but noticeable shifts in the posteriors (e.g., in $\chi_2$; see Appendix~\ref{app:v5EHM_vs_v5HM_e0}). To isolate the effect of eccentricity, we therefore inject \texttt{SEOBNRv5EHM} signals with eccentricity $e$ and recover them with the same model at fixed $e_{\mathrm{template}} = 0$; in what follows, $e$ always refers to the injected signal.

\subsection{Biases in the recovery of eccentric systems}
\label{subsec:eccentric_biases}

This subsection is devoted to estimating the impact of the $e_{\mathrm{template}} = 0$ choice described above.
For our signals, we choose $M = 10^{7} \, M_{\odot}$, $q = 4$, $\chi_1 = 0.2$, and $\chi_2 = 0.1$, while the remaining parameters are listed in Table~\ref{tab:params}.
These values correspond to a moderately spinning, aligned-spin system.
We investigate two cases of injected eccentricity, $e = 0.01$ and $e = 0.1$, and for both we set the relativistic anomaly to $\zeta = \pi$.
Both $e$ and $\zeta$ are defined at $f_{\mathrm{ref}} = f_{\mathrm{min}} = 10^{-4} \, \mathrm{Hz}$.\footnote{Here $f_{\rm ref}$ refers to the orbit-averaged $(2,2)$ frequency, $\langle\Omega\rangle/\pi$.} Once again, we report the results from the ``sky-octants'' runs, combined as explained in Sec.~\ref{subsec:sky_degeneracies}.

\paragraph{$e = 0.01$ case}
\label{par:einj_001}

\begin{figure*}[tp]
	\centering
	\includegraphics[width=0.8\linewidth]{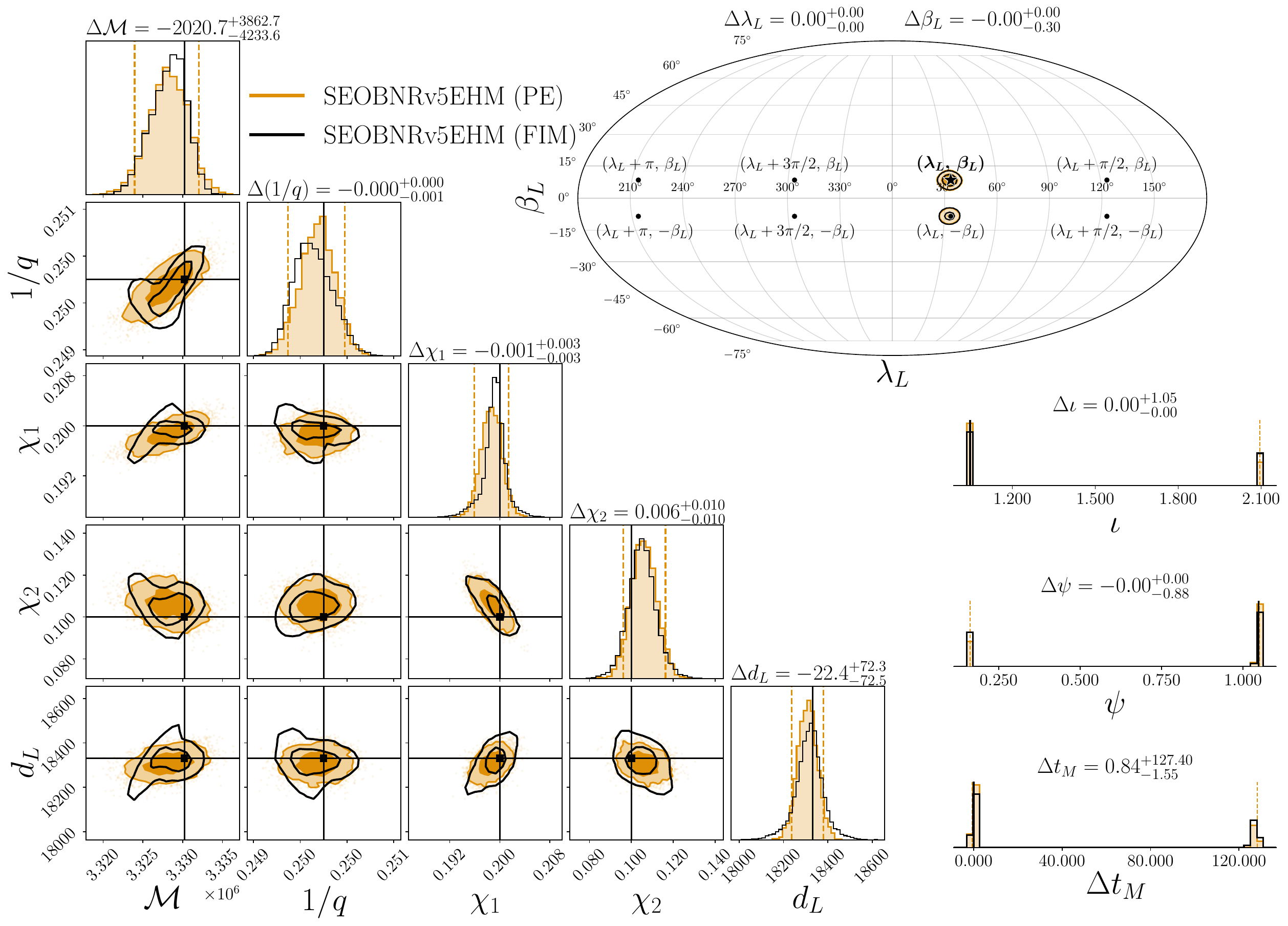}
	\caption{Posterior distributions from a Bayesian analysis of an injected \texttt{SEOBNRv5EHM} waveform with $e=0.01$ and $\rho_{\mathrm{inj}} = 1.12\times10^{3}$, recovered using the \texttt{SEOBNRv5EHM} waveform model with fixed $e_{\mathrm{template}} = 0$, employing the \texttt{dynesty} sampler with $N_{\mathrm{live}} = 500$. In black we show the results from the FIM analysis.
The corner plot (bottom left) shows the intrinsic parameters $\mathcal{M}$, $1/q$, $\chi_1$, $\chi_2$, and $d_L$; the contours in the 2D panels represent the $50\%$ and $90\%$ credible regions.
The sky map (top right) shows the recovered sky mode (orange contours) in the LISA frame, as in Sec.~\ref{subsec:lisa_response}, together with the positions of the sky degeneracies (black dots), labeled with respect to the injected $(\lambda_L, \beta_L)$; the injected sky position is marked by a black star.
The right column shows the 1D posterior distributions for $\iota$, $\psi$, and $\Delta t_M$ (SSB frame).
In all panels, the injected parameter values are indicated by solid black lines (black squares in the 2D panels), while the dashed vertical lines mark the bounds of the $90\%$ credible interval of the posterior distributions.
The titles report the difference between the median and the injected value, together with the $90\%$ credible interval of each parameter recovered with the template waveform model ($\lambda_L$ and $\beta_L$ in radians).}
	\label{fig:v5EHM_v5EHM_e0.01}
\end{figure*}

The results for the lower-eccentricity case are reported in Fig.~\ref{fig:v5EHM_v5EHM_e0.01}.
For the intrinsic parameters, the biases are slight and the true parameters lie well within the bounds of the $90\%$ credible interval of the recovered posteriors. All the PE biases are reported in Tables~\ref{tab:bias_intrinsic_ecc} and~\ref{tab:bias_extrinsic_ecc}. In this case, the residual SNR is also very low, with $\rho_{\mathrm{res}} = 3.14$.

Although the sampler correctly identifies the \textit{injected} sky mode, the ``sky-octants'' run also finds substantial support for a secondary mode, the \textit{reflected} one $(n_0, s-)$, which was not found in the ``whole-sky'' run. The log-likelihood difference between the \textit{injected} and the \textit{reflected} modes is only $\Delta \log \mathcal{L} = 0.17$, i.e., the two modes are essentially degenerate.

When comparing with the results obtained with the maximum-likelihood optimization and the Fisher analysis, we see similar behavior regarding the ``multimodal'' recovery of the sky location. The posteriors for the intrinsic parameters are also compatible; the irregular shape of the Fisher posteriors arises because
our method superposes Gaussian distributions, one for each weighted sky mode, so the result is not necessarily Gaussian.

\paragraph{$e = 0.1$ case}
\label{par:einj_01}

\begin{figure*}[tp]
	\centering
	\includegraphics[width=0.8\linewidth]{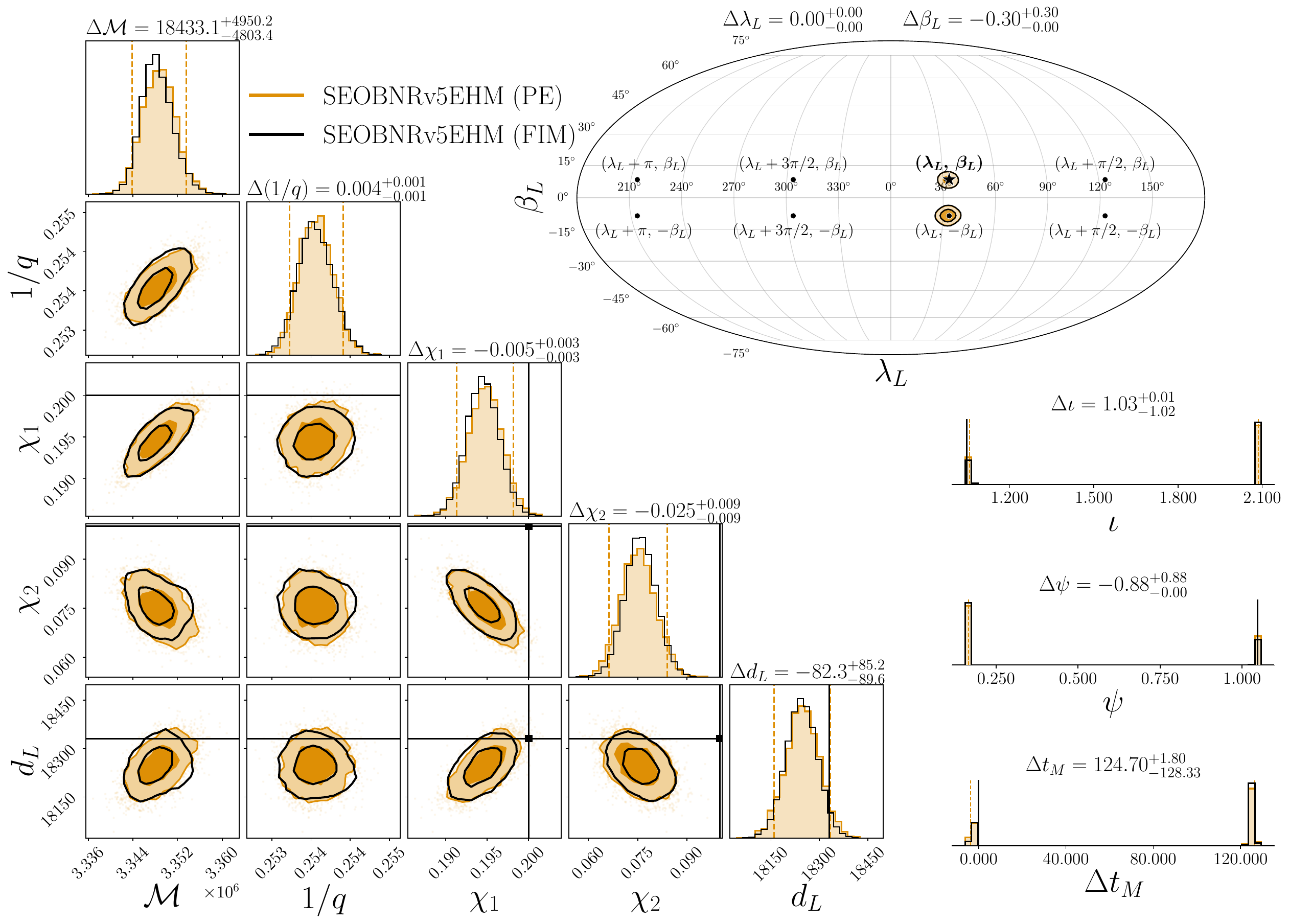}
	\caption{Same as Fig.~\ref{fig:v5EHM_v5EHM_e0.01}, for $e=0.1$ and $\rho_{\mathrm{inj}} = 1.12\times10^{3}$.}
	\label{fig:v5EHM_v5EHM_e0.1}
\end{figure*}

The picture changes for the higher-eccentricity case, shown in Fig.~\ref{fig:v5EHM_v5EHM_e0.1}.
An injected eccentricity of $e = 0.1$ is sufficient to prevent the recovery of the \textit{injected} sky mode: as for some of the quasicircular systems of Sec.~\ref{sec:waveform_systematics_qc}, the ``whole-sky'' run converges only to the \textit{reflected} sky mode.
The ``sky-octants'' method, however, also recovers the \textit{injected} mode, albeit with lower log-likelihood and evidence. We find $\Delta \log \mathcal{L} = \log \mathcal{L}(n_0, s+) - \log \mathcal{L}(n_0, s-) = - 0.76$, while the Bayes factor in favor of the \textit{reflected} mode is only $\log_{10} B = 0.30$, compatible with zero within the evidence uncertainties.
In Appendix~\ref{app:nlive_behavior} we study how increasing the number of live points affects this ``whole-sky'' run.

The effect on the intrinsic parameters ($\mathcal{M}, q, \chi_1, \chi_2, d_L$) is also substantial. The chirp mass and $1/q$ are overestimated (i.e., $q$ is underestimated), whereas both spin components and the luminosity distance are underestimated. An overestimated $\mathcal{M}$ is expected since eccentricity accelerates the inspiral, which a quasicircular template mimics with a larger chirp mass (see, e.g., Refs.~\cite{Favata:2021vhw, OShea:2021faf} for ground-based detectors). For all of these parameters except the luminosity distance, the injected value lies outside the $90\%$ credible interval.
The residual SNR is $\rho_{\mathrm{res}} = 28.7$, and the biases predicted by the FIM analysis agree reasonably well with those from the PE, as shown in Fig.~\ref{fig:v5EHM_v5EHM_e0.1}.

\begin{figure}[t]
	\centering
	\includegraphics[width=\columnwidth]{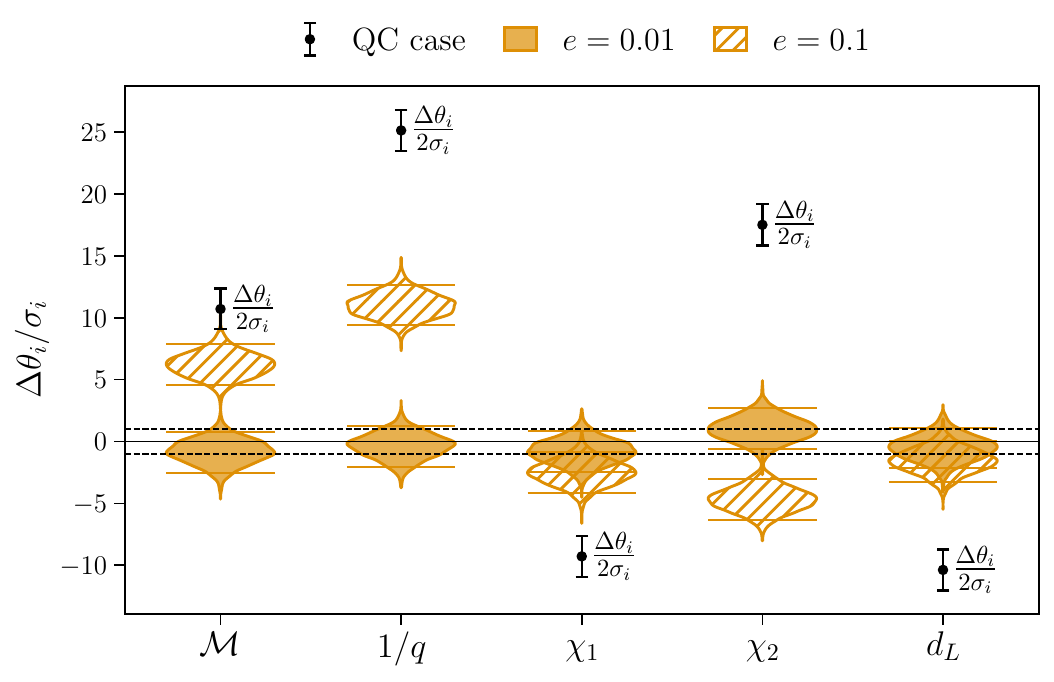}
	\caption{Biases for the intrinsic parameters ($\mathcal{M}, 1/q, \chi_1, \chi_2, d_L$) for the runs injecting a \texttt{SEOBNRv5EHM} signal with $e = 0.01$ (orange, filled) and $e = 0.1$ (orange, striped), recovered using the \texttt{SEOBNRv5EHM} waveform model with fixed $e_{\mathrm{template}} = 0$. On the $y$ axis, we report the ratio between the biases $\Delta \theta_i = \theta_{\mathrm{median}} - \theta_{\mathrm{inj}}$ and the standard deviations $\sigma_i$ of the Bayesian posteriors.
	The horizontal lines on the violins indicate the $90\%$ credible interval of the posterior distributions, while the dashed horizontal lines mark $\Delta \theta_i / \sigma_i = \pm 1$. The black markers are shown as a reference for a quasicircular run with the same intrinsic parameters as the ones presented here, but injecting \texttt{SEOBNRv5PHM} and recovering with \texttt{IMRPhenomTPHM}.
  For visualization purposes, the biases in the quasicircular case have been divided by 2.}
	\label{fig:violin_ecc_full_intrinsic}
\end{figure}

In Fig.~\ref{fig:violin_ecc_full_intrinsic}, we plot the biases for the two cases, together with a comparison to a quasicircular system with the same parameters (injecting \texttt{SEOBNRv5PHM} and recovering with \texttt{IMRPhenomTPHM}).
 Again, the lower-eccentricity configuration is not significantly biased, while the $e = 0.1$ case leads to a significant difference in the recovered parameters. It is interesting to see that in both cases the biases from missing eccentricity are noticeably smaller than the
 ones due to different quasicircular waveform models, at least for the source considered here.

\begin{table}[tp]
  \centering
  \caption{PE biases for the intrinsic parameters ($\mathcal{M}, 1/q, \chi_1, \chi_2, d_L$), injecting a \texttt{SEOBNRv5EHM} signal with $e = 0.01$ and $e = 0.1$, recovered using the \texttt{SEOBNRv5EHM} waveform model with fixed $e_{\mathrm{template}} = 0$. We define $\Delta \theta = \theta_{\mathrm{median}} - \theta_{\mathrm{inj}}$ for each of the parameters, while $\sigma$ is the standard deviation associated with the posterior distribution.}
  \label{tab:bias_intrinsic_ecc}
  \footnotesize
  \setlength{\tabcolsep}{6pt}%
  \setlength{\aboverulesep}{0pt}%
  \setlength{\belowrulesep}{0pt}%
  \setlength{\extrarowheight}{1.5pt}%
  \begin{ruledtabular}
  \begin{tabular}{r r|r r r}
    \multicolumn{1}{c}{$e$} & \multicolumn{1}{c|}{$\theta$} & \multicolumn{1}{c}{$\Delta\theta$} & \multicolumn{1}{c}{$\sigma$} & \multicolumn{1}{c}{$\Delta\theta/\sigma$} \\
    \hline
    \multirow{5}{*}{$0.01$} & $\mathcal{M}\,[M_\odot]$ & $-2.02 \times 10^{3}$ & $2.47 \times 10^{3}$ & $-8.20 \times 10^{-1}$ \\
     & $1/q$ & $-9.16 \times 10^{-5}$ & $2.94 \times 10^{-4}$ & $-3.10 \times 10^{-1}$ \\
     & $\chi_1$ & $-1.35 \times 10^{-3}$ & $1.65 \times 10^{-3}$ & $-8.20 \times 10^{-1}$ \\
     & $\chi_2$ & $6.06 \times 10^{-3}$ & $6.09 \times 10^{-3}$ & $9.90 \times 10^{-1}$ \\
     & $d_L\,[\mathrm{Mpc}]$ & $-2.24 \times 10$ & $4.44 \times 10$ & $-5.00 \times 10^{-1}$ \\
    \hline
    \multirow{5}{*}{$0.1$} & $\mathcal{M}\,[M_\odot]$ & $1.84 \times 10^{4}$ & $2.98 \times 10^{3}$ & $6.18$ \\
     & $1/q$ & $3.69 \times 10^{-3}$ & $3.37 \times 10^{-4}$ & $1.10 \times 10$ \\
     & $\chi_1$ & $-5.20 \times 10^{-3}$ & $2.07 \times 10^{-3}$ & $-2.51$ \\
     & $\chi_2$ & $-2.49 \times 10^{-2}$ & $5.32 \times 10^{-3}$ & $-4.68$ \\
     & $d_L\,[\mathrm{Mpc}]$ & $-8.23 \times 10$ & $5.25 \times 10$ & $-1.57$ \\
  \end{tabular}
  \end{ruledtabular}
\end{table}

\begin{table}[tp]
  \centering
  \caption{Same as Table~\ref{tab:bias_intrinsic_ecc}, but for the remaining sampled parameters ($\iota, \phi_0, \psi, \lambda, \beta, \Delta t_M$).}
  \label{tab:bias_extrinsic_ecc}
  \footnotesize
  \setlength{\tabcolsep}{6pt}%
  \setlength{\aboverulesep}{0pt}%
  \setlength{\belowrulesep}{0pt}%
  \setlength{\extrarowheight}{1.5pt}%
  \begin{ruledtabular}
  \begin{tabular}{r r|r r r}
    \multicolumn{1}{c}{$e$} & \multicolumn{1}{c|}{$\theta$} & \multicolumn{1}{c}{$\Delta\theta$} & \multicolumn{1}{c}{$\sigma$} & \multicolumn{1}{c}{$\Delta\theta/\sigma$} \\
    \hline
    \multirow{6}{*}{$0.01$} & $\iota$ & $2.09 \times 10^{-3}$ & $4.67 \times 10^{-1}$ & $4.48 \times 10^{-3}$ \\
     & $\phi_0$ & $-2.07 \times 10^{-1}$ & $1.80 \times 10^{-1}$ & $-1.15$ \\
     & $\psi$ & $-2.15 \times 10^{-3}$ & $3.94 \times 10^{-1}$ & $-5.46 \times 10^{-3}$ \\
     & $\lambda$ & $-2.78 \times 10^{-4}$ & $1.24 \times 10^{-1}$ & $-2.24 \times 10^{-3}$ \\
     & $\beta$ & $-1.77 \times 10^{-4}$ & $1.09 \times 10^{-1}$ & $-1.62 \times 10^{-3}$ \\
     & $\Delta t_M\,[\mathrm{s}]$ & $8.38 \times 10^{-1}$ & $5.67 \times 10$ & $1.48 \times 10^{-2}$ \\
    \hline
    \multirow{6}{*}{$0.1$} & $\iota$ & $1.03$ & $4.81 \times 10^{-1}$ & $2.15$ \\
     & $\phi_0$ & $-3.12$ & $2.03 \times 10^{-1}$ & $-1.54 \times 10$ \\
     & $\psi$ & $-8.77 \times 10^{-1}$ & $4.12 \times 10^{-1}$ & $-2.13$ \\
     & $\lambda$ & $-2.77 \times 10^{-1}$ & $1.32 \times 10^{-1}$ & $-2.09$ \\
     & $\beta$ & $-2.46 \times 10^{-1}$ & $1.16 \times 10^{-1}$ & $-2.12$ \\
     & $\Delta t_M\,[\mathrm{s}]$ & $1.25 \times 10^{2}$ & $6.02 \times 10$ & $2.07$ \\
  \end{tabular}
  \end{ruledtabular}
\end{table}

\subsection{Extension of the parameter-space coverage}
\label{subsec:fisher_coverage_ecc}

\begin{figure*}
  \centering
  \includegraphics[width=\textwidth]{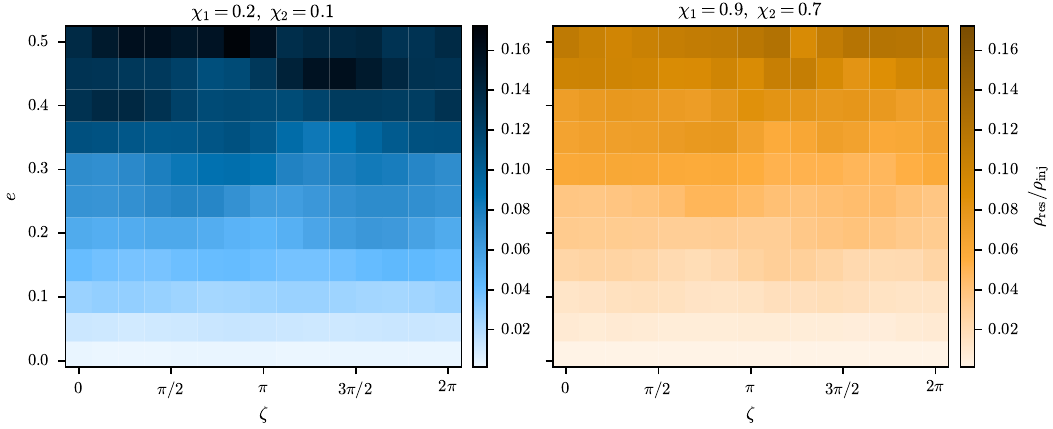}
  \caption{Fractional residual SNR left by neglecting eccentricity in the template, over a grid of
	injected eccentricities $e \in [0.01, 0.5]$ and relativistic anomalies
	$\zeta \in [0, 2\pi]$, for two spin configurations: $\chi_1 = 0.2, \chi_2 = 0.1$ (left) and
	$\chi_1 = 0.9, \chi_2 = 0.7$ (right).
  At each point, we inject a \texttt{SEOBNRv5EHM} signal with
	$M = 10^{7} \, M_{\odot}$, $q = 4$, and the remaining parameters of
	Table~\ref{tab:params}, and recover it with the \emph{same} model with
	$e_{\mathrm{template}} = 0$ imposed.
  The residual SNR $\rho_{\mathrm{res}}$ is built from the best of the eight octant maxima and then divided by the injected SNR $\rho_{\mathrm{inj}}$ as in Fig.~\ref{fig:qc_residual_snr}.}
  \label{fig:ecc_residual_snr}
\end{figure*}

\begin{figure}
	\centering
	\includegraphics[width=\columnwidth]{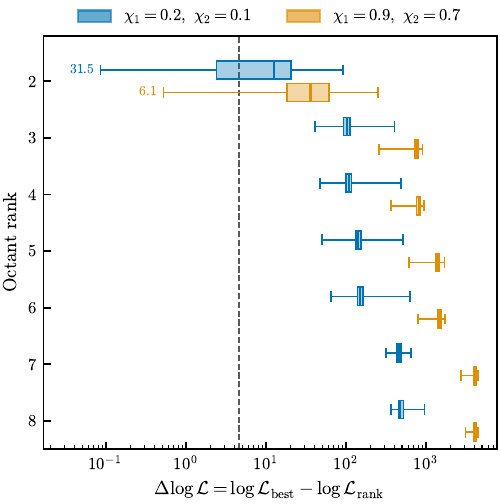}
	\caption{
  Octant hierarchy across the eccentric grid of Fig.~\ref{fig:ecc_residual_snr}, for
	$\chi_1 = 0.2, \chi_2 = 0.1$ and $\chi_1 = 0.9, \chi_2 = 0.7$.
  Axes, ranking, and the $1\%$ secondary-mode line are as in Fig.~\ref{fig:qc_octant_hierarchy}.}
	\label{fig:ecc_octant_hierarchy}
\end{figure}

\begin{figure}
	\centering
	\includegraphics[width=\columnwidth]{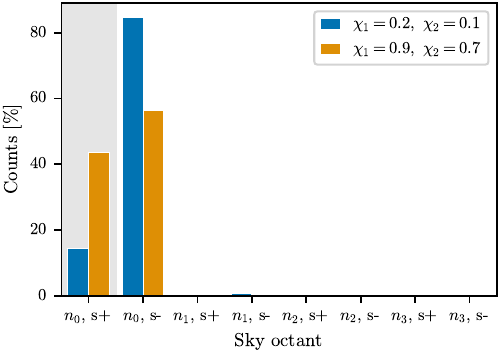}
	\caption{As in Fig.~\ref{fig:qc_octant_accuracy}, for the eccentric grid.
  A \texttt{SEOBNRv5EHM} signal with $M = 10^{7} \, M_{\odot}$ and $q = 4$ is
	injected over eccentricities $e \in [0.01, 0.5]$ and relativistic
	anomalies $\zeta \in [0, 2\pi]$, and recovered with the \emph{same} model with
	$e_{\mathrm{template}} = 0$ imposed, for two spin configurations.}
	\label{fig:ecc_octant_accuracy}
\end{figure}

Similarly to the procedure for the quasicircular runs, after checking that the likelihood-optimization results are consistent with those from full PE, we use the former to explore a larger region of parameter space, examining how the results change as we vary the injected eccentricity $e$ and relativistic anomaly $\zeta$.
As in Sec.~\ref{sec:waveform_systematics_qc}, in Fig.~\ref{fig:ecc_residual_snr} we show the fractional residual SNR for different values of eccentricity and relativistic anomaly, for two different spin configurations: $(\chi_1, \chi_2) = (0.2, 0.1)$ (left)
and $(\chi_1, \chi_2) = (0.9, 0.7)$ (right). In both cases, we see that the fractional residual grows with the injected eccentricity, as expected, since this increases the difference between the injected and template waveforms, while the injected SNR varies less.
The trend with respect to $\zeta$ is less evident, with variations in the fractional residual SNR of a few percent. In general, the absolute values of $\rho_{\mathrm{res}}$ are higher for the highly spinning configuration: for $(\chi_1, \chi_2) = (0.2, 0.1)$
we reach $\rho_{\mathrm{res}} \simeq 230$, while in the more highly spinning case we reach $\rho_{\mathrm{res}} \simeq 362$, both at $e = 0.5$, the maximum value considered for the injected eccentricity. In terms of the fractional residual SNR, however, the two spin configurations are comparable, with slightly
higher values for the low-spin configuration: at $e = 0.5$, we find $\rho_{\mathrm{res}}/\rho_{\mathrm{inj}} \gtrsim 16\%$ for the low-spin system and $\simeq 13\%$ for the highly spinning one.

Figure~\ref{fig:ecc_octant_hierarchy} again shows the octant hierarchy for the two spin configurations, following the same conventions as Fig.~\ref{fig:qc_octant_hierarchy}. In contrast to the quasicircular systems, here the distribution of $\Delta \log \mathcal{L}$
across the sky octants is narrower, with a generally larger gap between the ``best'' octants and the others. This is more evident for the $(0.9, 0.7)$ spin configuration, whose distribution overlaps little with that of the lower-spin system.
Neglecting eccentricity leaves the octant ordering well resolved over most of the grid, but the low-spin case has $\simeq 31\%$ of its points within the $1\%$ line.

Reconstructing the preferred octant across the parameter grid (as shown in Fig.~\ref{fig:ecc_octant_accuracy}), we see that it is almost always either the \textit{injected} or the \textit{reflected} sky mode, with a preference for $(n_0, s-)$, which wins on more than $80\%$ of the grid for the lower-spin system
and on $\simeq 55\%$ of the grid for the more highly spinning one. In almost all other cases the \textit{injected} sky mode is preferred, with $(n_1, s-)$ appearing in a few cases for the $(0.2, 0.1)$ spin configuration.

In general, for the parameters we considered, we see that the sky degeneracies are more affected by missing eccentricity than by quasicircular waveform differences, with the \textit{reflected} mode being selected more frequently. This holds even though secondary modes within the $1\%$ line are rarer than in the quasicircular grid, i.e., the posteriors are less often multimodal but more often favor the wrong sky mode.

The maximum values of the fractional residual SNR in the $q=1$ quasicircular case are comparable with those obtained at moderate injected eccentricity ($e \sim 0.1$), but the eccentric residuals become larger already for $e \gtrsim 0.2$. If we consider the $q=4$ case of Fig.~\ref{fig:qc_residual_snr}, the fractional
$\rho_{\mathrm{res}}$ due to the differences between \texttt{SEOBNRv5PHM} and \texttt{IMRPhenomTPHM} is of the same order of magnitude as that obtained for the eccentric cases, in both spin configurations.

\section{Impact on LISA science}
\label{sec:impact_on_LISA_science}
So far, we have focused on the impact of systematic biases on the inferred parameters
of individual events.
However, the ultimate goal is to understand how these biases may affect the
science that LISA will enable.
In this section, we examine several key LISA science applications and
discuss how systematic errors in waveform modeling and PE may affect
the astrophysical and fundamental-physics conclusions drawn from the observed population.

\subsection{Consequences for the LISA global fit}
\label{subsec:impact_on_global_fit}

\begin{figure*}[t]
	\centering
  \includegraphics[width=1.0\linewidth]{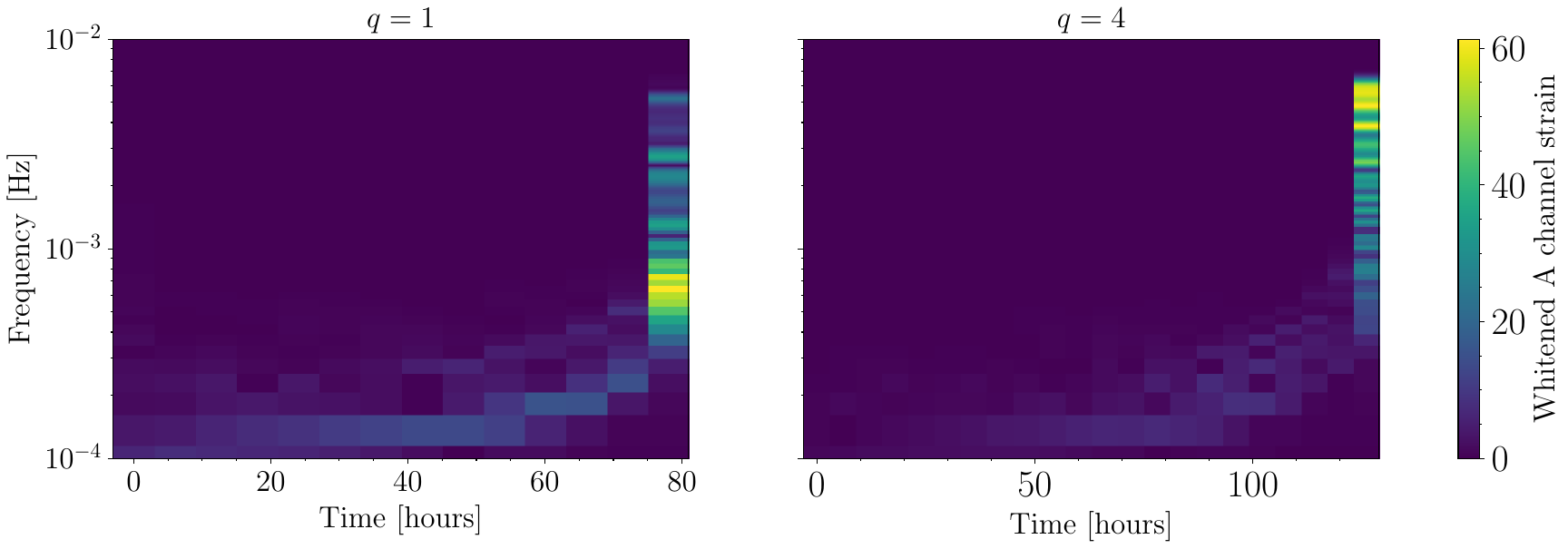}
	\includegraphics[width=1.0\linewidth]{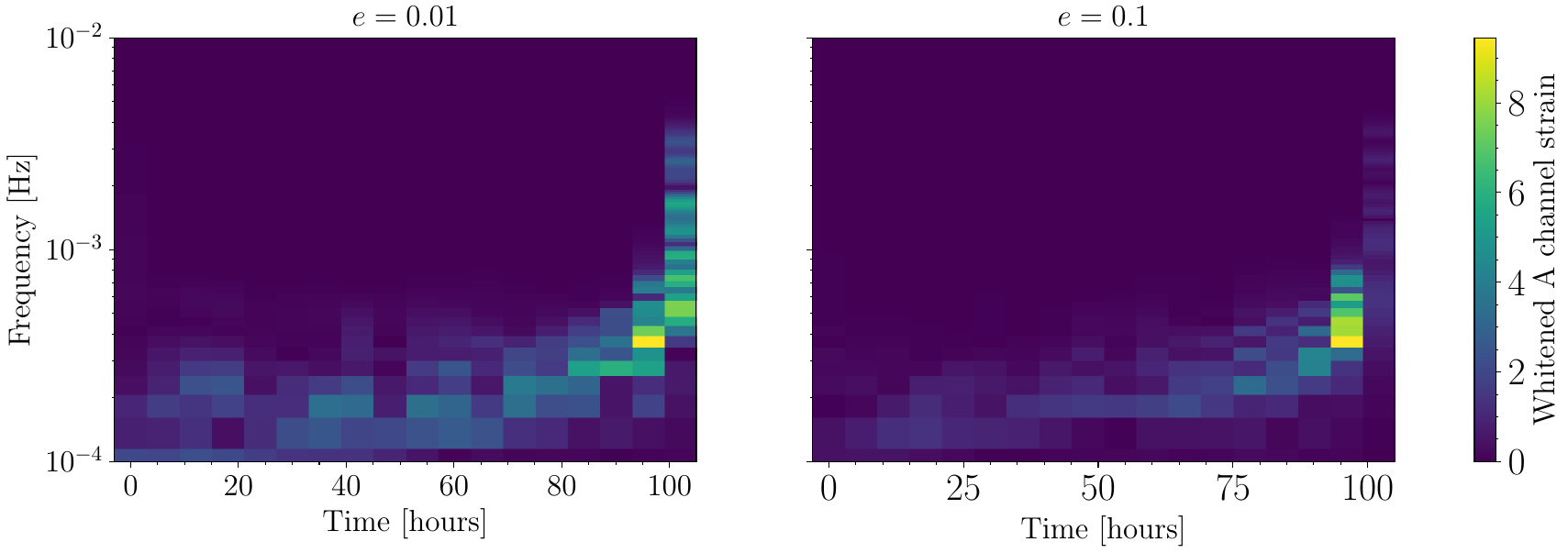}
  \caption{Time-frequency structure of the whitened residual strain. (Top) Residuals originating from waveform systematics between \texttt{SEOBNRv5PHM} and \texttt{IMRPhenomTPHM}; residual strain time series are computed using the maximum-likelihood templates from the PE in Figs.~\ref{fig:1e7_q1_0.9_0.9_intrinsic} and~\ref{fig:1e7_q4_0.9_0.9_intrinsic}. (Bottom) Residual strain time series from neglecting the eccentricity in the recovery of signals injected with eccentricities $e = 0.01$ and $e = 0.1$, using the maximum-likelihood templates from the PE in Figs.~\ref{fig:v5EHM_v5EHM_e0.01} and~\ref{fig:v5EHM_v5EHM_e0.1}. In all cases the residuals are transformed from the time domain to the short-time Fourier transform domain using a Tukey window of length $4320\,\mathrm{s}$, and are whitened by the LISA noise PSD, which is rescaled to account for the effect of the window.}
  \label{fig:TF_residuals}
\end{figure*}

Waveform mismodeling affects the inference from LISA data in two distinct ways, which are best understood geometrically~\cite{Flanagan:1997kp, Cutler:2007mi, Lindblom:2008cm}. The component of the waveform error $\delta H$ tangent to the template manifold is absorbed by a shift of the template parameters: it produces the biases discussed so far, which directly affect the astrophysical inference on the source itself. The component orthogonal to it, $\delta H_{\perp}$, cannot be absorbed by any choice of the parameters and is left in the data after subtracting the best-fit waveform, with SNR $\rho_{\mathrm{res}}$ (see Appendix~\ref{sec:cv_bias}).
Consequently, the impact of the waveform mismodeling on the global fit can be framed as the question ``\textit{How does the data residual affect the recovery of other sources in the data?}''

In the LSA, the residual of an imperfectly subtracted source $\mathrm{I}$ acts on any other source $\mathrm{II}$ as an unmodeled signal~\cite{Antonelli:2021vwg}, and biases its parameters by
\begin{equation}
  \label{eq:residual_bias}
  \delta \theta_{\mathrm{II}}^{i} \simeq \left(\Gamma_{\mathrm{II}}^{-1}\right)^{ij}
  \left\langle \partial_j H_{\mathrm{II}} \,\middle|\, \delta H_{\perp, \mathrm{I}} \right\rangle ,
\end{equation}
the analog of Eq.~\eqref{eq:cv_bias} for the tangent space of source $\mathrm{II}$: the residual of $\mathrm{I}$ affects $\mathrm{II}$ through its component along the template manifold of $\mathrm{II}$. In a global fit, the residual is projected in the same way onto every component of the signal model, so it can be absorbed by the parameters of other resolved sources
or by glitch models, while whatever is not absorbed remains as excess, non-Gaussian power in the final residual, which could bias the noise model and therefore stochastic-background searches~\cite{Rosati:2024lcs}.
We split the discussion of the impact of waveform systematics on the global fit into two parts: (i) the effect of residuals from mismodeled quasicircular waveforms; and (ii) the effect of residuals from neglecting eccentricity in the waveform model.

As seen in Fig.~\ref{fig:QC_waveforms_1e7} and the top panel of Fig.~\ref{fig:TF_residuals}, the systematics between different quasicircular waveform models are concentrated around merger; consequently, the residual power should be transient, i.e., localized in time. Although some very weak harmonic-like features are present in the inspiral within the time-frequency residual in Fig.~\ref{fig:TF_residuals}, we do not explore whether these features can be coherently matched by a new MBHB template with different parameters; this is left to future work. Owing to the burst-like nature of the residual, it should have a small impact on the recovery of long-lived deterministic sources, such as Galactic binaries, as well as stochastic ``sources'' such as the Galactic foreground. The impact is likely to be more significant for other short-lived sources, such as the merger of heavy $(\gtrsim 10^7\,M_\odot)$ MBHBs and short-lived glitches (see, e.g., Fig.~2 of Ref.~\cite{Spadaro_2023}).

In stark contrast, neglecting the presence of eccentricity in the waveform model results in long-lived residuals (see Figs.~\ref{fig:TDI_FFT_and_TD_eccentric} and~\ref{fig:TF_residuals}). The clear contrast between the transient nature of the residuals from quasicircular waveform systematics and the long-lived nature of the residuals from neglecting eccentricity is evident in Fig.~\ref{fig:TF_residuals}. The secular effect of eccentricity (a faster inspiral) is partially degenerate with quasicircular parameters such as the chirp mass, and is partly absorbed into the biases of Sec.~\ref{sec:missing_eccentricity}. Eccentricity also modulates the amplitude and frequency of each $(\ell, m)$ mode over the radial period, which no quasicircular template can reproduce: this part of the error is largely orthogonal to the template manifold, so $\rho_{\mathrm{res}}$ grows steeply with $e$ (Fig.~\ref{fig:ecc_residual_snr}). Since this residual builds up over the inspiral, its overlap with other long-lived signals is not suppressed by its duration.
Thus, the residuals from neglecting eccentricity (especially in low-mass MBHB systems, i.e., those with a long inspiral before merger) may bias the noise model and the recovery of other long-lived, broadband sources, such as low-mass MBHBs. For the long-lived residual to bias the recovery of other MBHBs in the data, the two sources would need to overlap substantially in time and frequency, which is astrophysically unlikely. However, the long-lived residuals may be fitted with a new MBHB template, leading to a false detection; this possibility will be studied in the context of the future LISA common datasets~\cite{Baghi:2022ucj}. Previous common datasets such as \textit{Sangria}~\cite{Katz:2024oqg,Deng:2025wgk}, \textit{Spritz}~\cite{Muratore:2025knh} and \textit{Yorsh}~\cite{Bandopadhyay:2025fyx} have served as valuable benchmarks for the community to test various analysis methods.

\subsection{Identification of EM counterparts}

The late inspiral and merger of MBHBs occurring within gas-rich environments such as an AGN disk could produce EM counterparts~\cite{Gutierrez_2022,Krauth_2025,Franchini_2024}. Among other science cases, multimessenger observations of MBHB mergers have the potential to constrain $H_0$, using these sources as bright sirens~\cite{Mangiagli:2023ize}. However, the ability to identify the EM counterpart of an MBHB merger relies on accurate and precise sky localization, which we have shown to be significantly biased in cases of both (i) quasicircular waveform systematics (Table~\ref{tab:bias_extrinsic} in Appendix~\ref{app:QC_runs}, and Figs.~\ref{fig:qc_octant_hierarchy} and~\ref{fig:qc_octant_accuracy}) and (ii) neglecting eccentricity in the waveform model (Figs.~\ref{fig:v5EHM_v5EHM_e0.1} and~\ref{fig:ecc_octant_accuracy}, and Table~\ref{tab:bias_extrinsic_ecc}). Selecting the \textit{reflected} mode places the source at $\beta_L\to-\beta_L$ in the LISA frame, many posterior standard deviations from the true position (Table~\ref{tab:bias_extrinsic}), so that EM follow-up would target the wrong region of the sky. Therefore, the lack of an accurate waveform model can lead to an incorrect sky localization, which may result in a missed EM counterpart. It is worth noting that this study has focused on MBHB systems with a fiducial total mass of $10^7\,M_\odot$; as a result, the signal is short-lived and the sky-localization information is dominated by the merger. It has, however, been shown previously that precise sky localization for lower-mass MBHBs requires accurate modeling of the late-inspiral and merger phases (see Fig.~8 of Ref.~\cite{CalbournDavies_2025}).

\subsection{Cosmology}
There is currently a $\gtrsim 5\sigma$~\cite{Riess:2021jrx, H0DN:2025lyy} tension between measurements of the Hubble--Lema\^itre constant, $H_0$, obtained at high redshift from observations of the cosmic microwave background assuming $\Lambda$CDM~\cite{Planck:2018vyg} and
those inferred from the local distance ladder using Cepheid variables and Type Ia supernovae~\cite{Riess:2021jrx, H0DN:2025lyy}, although some distance-ladder calibrations find lower values~\cite{Freedman:2024eph}.
The advent of GW astronomy offers an independent avenue for measuring $H_0$ and
may therefore provide an important contribution to resolving this tension.
Indeed, GW observations have already yielded several independent measurements of $H_0$~\cite{LIGOScientific:2017adf, LIGOScientific:2021aug, LIGOScientific:2025jau},
although their current precision remains insufficient to resolve the discrepancy.

A measurement of $H_0$ requires estimates of both the luminosity distance and
redshift of the source.
GW observations directly provide information about the luminosity distance,
but determining the source redshift requires additional observations or assumptions.
For GW events accompanied by an EM counterpart,
most notably neutron-star binaries among stellar-origin compact binaries, and
MBHB systems with associated accretion disks,
the redshift can be obtained through spectroscopic or photometric observations of the host galaxy.
For systems without an identified EM counterpart, the redshift can instead be inferred
statistically using galaxy catalogs or galaxy cross-correlation techniques.

Both approaches rely on accurate measurements of the source sky position and luminosity distance
to construct an unbiased localization volume.
Events with the smallest localization volumes are consequently the most informative,
as they contain fewer potential host galaxies and therefore enable a more precise
statistical determination of the source redshift and, ultimately, of $H_0$. Our results show that waveform systematics can affect both the sky position and the luminosity distance. In all our quasicircular PE runs, the luminosity distance is underestimated (see Table~\ref{tab:bias_intrinsic}), and since $d_L \propto 1/H_0$ at a given redshift, this would lead to an overestimate of $H_0$. Furthermore, if the wrong sky mode is selected, the localization volume is placed in the wrong region of the sky, and one would use the wrong part of the galaxy catalog (dark sirens) or look for the EM counterpart in the wrong place (bright sirens).

\subsection{Tests of general relativity}
\label{subsec:tests_of_gr}

Agnostic and consistency tests of GR~\cite{LISA:2022kgy} search for features absent from GR waveform models and
are therefore sensitive not only to genuine deviations from GR,
but also to unmodeled or inaccurately modeled physics.
In particular, coherent waveform errors can be absorbed by the additional degrees of freedom
introduced in these tests.
This is especially relevant for the loud, short MBHB signals considered here,
for which the residual SNRs quantified in Secs.~\ref{sec:waveform_systematics_qc} and~\ref{sec:missing_eccentricity}
can reach tens to hundreds.
In the language of Appendix~\ref{sec:cv_bias}, a GR test enlarges the template manifold, so that part of the residual $\delta H_{\perp}$, which cannot be absorbed by the GR parameters, can be absorbed by the deviation parameters.
Such systematics have already been shown to mimic deviations from GR in LISA MBHB
observations~\cite{Toubiana:2023cwr, Garg:2024qxq,  Pitte:2024zbi, Capuano:2025kkl}.
We do not attempt a quantitative forecast, but briefly discuss the implications
for two leading classes of tests.

As an example,
theory-agnostic tests of GR introduce phenomenological modifications at various perturbative orders in the amplitude and phase of GWs, and subsequently measure them directly from the data~\cite{Arun:2006hn,Li:2011cg,Agathos:2013upa,Yunes:2009ke,Mehta:2022pcn, Piarulli:2025rvr}.
For neglected eccentricity, the residual contains both the modulations over the radial period and the part of the secular inspiral dephasing that is not absorbed by the quasicircular parameters. The phase deformations in theory-agnostic tests are smooth in frequency and likely cannot reproduce the former, but they can absorb the latter, which enters at negative PN order and hence overlaps mostly with the lowest-order deformations, potentially leading to spurious nonzero deviation coefficients. For the heavy systems considered here, quasicircular modeling errors are instead concentrated around merger (Fig.~\ref{fig:QC_waveforms_1e7}), and are expected to mostly affect late-inspiral phase deformations.
A natural diagnostic of this contamination is the projection of the best-fit residual onto the agnostic phase deformations, after removing their components along the tangent space of the GR model~\cite{Seymour:2026bjg}.
We defer a quantitative assessment to future work.

Waveform systematics can similarly affect IMR consistency tests~\cite{Ghosh:2016qgn, Ghosh:2017gfp},
which compare the remnant mass and spin inferred from the inspiral, propagated using numerical-relativity fits,
with those inferred from the postinspiral signal.
Because modeling errors need not bias these two portions of the signal in the same way,
they can produce an apparent inconsistency even within GR.
Parametrized IMR tests are subject to the same effect,
with deviation parameters potentially absorbing the resulting biases.
Thus, waveform systematics must be accounted for when interpreting GR tests with
loud LISA MBHB signals.

\subsection{Environmental effects}

Environmental parameters are likewise susceptible to biases from waveform systematics~\cite{Zwick:2022dih}.
In particular, the secular dephasing produced by neglected eccentricity or by inaccuracies
in the quasicircular waveform can be partially absorbed by the phase correction
associated with environmental effects, leading to a spurious inference of an
apparent environmental contribution.
This is especially relevant for LISA MBHBs because eccentricity and gas-induced dephasing
can themselves be degenerate during the inspiral~\cite{Garg:2024oeu},
so an imperfectly modeled eccentric or quasicircular signal may be interpreted as
evidence for gas-driven migration or accretion~\cite{Garg:2024zku}.
Gas-induced dephasing enters at a negative PN order and is nearly orthogonal to the vacuum PN phase terms~\cite{Zwick:2026zks}; it is therefore mimicked mainly by errors with a similar secular, low-frequency structure, such as the dephasing due to eccentricity, and less by the merger-dominated quasicircular modeling errors of the heavy systems considered here.
Conversely, an unmodeled environmental contribution can bias the inferred eccentricity
and other intrinsic parameters~\cite{Barausse:2014tra}.
Environmental effects are therefore not only a potential source of waveform systematics for tests of GR~\cite{Copparoni:2026tkg}, but their inferred parameters can themselves be contaminated by waveform-modeling errors.
Quantifying the projection of the residuals associated with eccentricity and
quasicircular modeling errors onto the environmental phase correction
would provide a direct measure of this bias and is left to future work.
We note that environmental effects are expected to be measurable mainly in lighter, lower-redshift MBHBs with a long inspiral in band~\cite{Garg:2024oeu, Zwick:2026zks}, so these considerations apply primarily to such systems rather than to the heavy binaries studied here. Even when undetectable in individual events, unmodeled environmental effects leave residuals that can accumulate over the MBHB population in the global fit~\cite{Zwick:2026zks}.

\section{Discussion and conclusions}
\label{sec:discussion}

In this work, we have analyzed the effects of inaccuracies in waveform modeling for high-mass, aligned-spin MBHBs ($M = 10^{7} \, M_\odot$), focusing on (i) the impact of using different waveform models in the quasicircular case, and (ii) the consequences of neglecting orbital eccentricity in the recovery of such systems.
To this end, we injected \texttt{SEOBNRv5PHM} signals and recovered them with \texttt{IMRPhenomTPHM}, the two quasicircular models planned for the production and analysis of the common datasets within the LISA Science Ground Segment, and injected eccentric \texttt{SEOBNRv5EHM} signals and recovered them with the same model at zero eccentricity.

Although we employ the time-domain LISA response, for these systems, characterized by high SNRs ($\sim 10^{3}$) and very short durations, the results remain very similar to those obtained in the LWA, where the degeneracy between the eight sky modes described in Eq.~\eqref{eq:sky_modes} is exact. For this reason,
we conducted PE on eight different sky octants and combined them, weighted by their evidences, to obtain the combined posterior.

For quasicircular systems, we focused on two cases, corresponding to the best and the worst overlap at the injected parameters ($q=1$ and $q=4$, respectively, with $\chi_1 = \chi_2 = 0.9$). In both cases, the differences between injection and template are significant, and they lead to strong biases in the recovered parameters, especially for the more unequal-mass case. Among the intrinsic parameters of these two systems, we observe an underestimated chirp mass; the primary spin $\chi_1$ is underestimated for $q=1$, while for $q=4$ it is overestimated. For $q=1$, $\chi_2$ is recovered within the $90\%$ credible interval, while for $q=4$, it is significantly underestimated. In the equal-mass case, we obtain a residual SNR $\rho_{\mathrm{res}} \simeq 82$, while in the unequal-mass case we reach $\rho_{\mathrm{res}} \simeq 185$.
When also considering the six additional configurations in Appendix~\ref{app:QC_runs}, we find that for $q=4$ the biases grow for the $(\chi_1, \chi_2) = (0.7, -0.5)$ and the $(0.9,0.9)$ systems, while for the negative-spin and nonspinning ones they remain similar to, or smaller than, those in the $q=1$ case. It is interesting to note that, in all eight PE runs, the differences between the two models lead to an underestimate of the luminosity distance.

We also compared the PE results with those obtained from the maximum-likelihood optimization and the Fisher information matrix described in Secs.~\ref{subsec:likelihood_optimization} and~\ref{subsec:fisher_matrix}, finding reasonable agreement. We then used the latter techniques to expand the parameter-space coverage by analyzing the impact of waveform systematics for
$q=1$ and $q=4$, for different values of $\chi_1$ and $\chi_2$. We find that the residual SNR can reach $15\%$ of the injected SNR for the more unequal-mass systems, for large positive values of the primary spin, particularly when the secondary spin is negative, while it reaches up to $5\%$ for $q=1$.

We observe a ``sky-mode jump'' in a significant fraction of the systems we have analyzed, i.e., the
recovered sky location is ``shifted'' with respect to the true one, and the maximum-likelihood point identified by the sampler falls into one of the other seven sky modes (in the LISA frame) described in Sec.~\ref{subsec:sky_degeneracies}.
When analyzing the impact on the sky localization, we see that waveform differences can lead to the selection of a secondary mode in $\simeq 25\%$ of the cases for $q=1$
and $\simeq 40 \%$ for $q=4$. For both mass ratios, the secondary sky mode most likely to be selected is the \textit{reflected} sky mode, $(n_0, s-)$ from Eq.~\eqref{eq:sky_modes}.
This is particularly important for the analysis of such systems, since the biases considered here are sufficient to alter the reconstruction of the sky location; as explained in more detail in Sec.~\ref{sec:impact_on_LISA_science}, this represents a serious issue in the search for EM counterparts of such GW signals.

We also briefly analyzed a lower-mass case, $M = 4 \times 10^{6} \, M_\odot$. The fractional residual SNR remains at the level of a few percent, decreasing or increasing with respect to the higher-mass systems depending on the spin configuration, while the magnitude of $\Delta \log \mathcal{L}$ between the \textit{injected} and \textit{reflected} sky modes increases for six of the seven systems whose preferred sky mode is unchanged. In the eighth system ($q=4$, $\chi_1 = \chi_2 = 0.9$), the lower-mass system prefers the \textit{injected} sky mode instead of its mirror. The impact of the LISA motion is indeed more significant for longer signals, helping to break the degeneracies between the sky modes in most of the cases we considered, although not always in favor of the \textit{injected} one. Finally, the mismatch is not a reliable indicator of these changes: it varies with the total mass in the same direction as the fractional residual SNR for $q=1$, but in the opposite direction for most of the $q=4$ systems (Sec.~\ref{subsec:variation_mtot}).

Similar conclusions apply to the analysis of eccentric signals with a quasicircular template. Here we analyzed two cases with PE, $e = 0.01$ and $e = 0.1$. For the former, the biases in the recovery of the intrinsic parameters are not significant, and the \textit{injected} sky position is recovered, even though the \textit{reflected} sky mode also has substantial support. The latter value of orbital eccentricity
is sufficient to produce significant biases and to marginally favor the \textit{reflected} sky mode, although its impact on the intrinsic parameters is less severe than that of using different waveform models in the quasicircular case for the same source. The absolute residual SNRs are $\rho_{\mathrm{res}} \simeq 3$ ($e = 0.01$) and $\rho_{\mathrm{res}} \simeq 29$ ($e = 0.1$).
Consistent results were obtained with the Fisher analysis. We then computed the fractional residual SNR for $q=4$ and two spin configurations ($\chi_1 = 0.2$, $\chi_2 = 0.1$ and $\chi_1 = 0.9$, $\chi_2 = 0.7$), over a grid of injected eccentricities $e \in [0.01, 0.5]$ and relativistic anomalies $\zeta \in [0, 2\pi]$.
As expected, the fractional residual SNR grows with the injected orbital eccentricity, and it is comparable for the two spin configurations, reaching, at $e = 0.5$, $\rho_{\mathrm{res}}/ \rho_{\mathrm{inj}} \gtrsim 16\%$ for the moderately spinning and $\simeq 13\%$ for the highly spinning system, while $\zeta$ modulates it at the level of a few percent.
These values are comparable to the largest fractional residuals due to the difference between waveform models in the quasicircular case. Neglecting eccentricity also biases the preferred sky octant away from the injected one in a large part of the grid: for the moderately spinning system the \textit{reflected} sky mode, $(n_0, s-)$, is preferred in more than $80\%$ of the grid, while for the highly spinning system it is recovered in $\simeq 55\%$ of the cases. In both configurations, the jumps mostly remain within the longitude quadrant of the injection.

In general, we find that for these MBHB systems the degeneracy between the sky modes is particularly strong. Introducing a difference between the injection and recovery waveforms usually breaks this degeneracy, but not in a consistent way: depending on the system, the posterior can favor either the \textit{injected} or the \textit{reflected} sky mode, often with a Bayes factor that would be considered decisive ($\log_{10}B = 17.03$ and $15.28$ for the two highly spinning systems of Sec.~\ref{sec:waveform_systematics_qc}). Since the posterior on the wrong sky mode is as narrow as the one on the correct one, its width alone cannot reveal that the wrong mode was selected. Therefore, it is important to employ inference strategies that explore all the sky modes, such as the ``sky-octants'' approach of Ref.~\cite{Yi:2026ucv} that we adopted here, and to report the evidence of each sky mode instead of a single localization.

As explained in Sec.~\ref{sec:impact_on_LISA_science}, in both the quasicircular and the eccentric case, waveform inaccuracies leave residuals that could affect the LISA global fit, through the noise model and the recovery of other sources that overlap with them in time and frequency. Waveform inaccuracies can also have an impact on the identification of the EM counterpart of such systems, on the determination of cosmological parameters, on tests of GR, and on the estimation of environmental effects. In particular, the underestimate of the luminosity distance noted above would translate into an overestimate of $H_0$.
In Sec.~\ref{subsec:impact_on_global_fit} we analyzed time-frequency traces of the residuals for both the quasicircular $(\chi_1, \chi_2) = (0.9, 0.9)$ configurations and the eccentric runs. The quasicircular residuals are concentrated around merger, with only weak harmonic-like features during the inspiral, whereas the residuals from neglecting eccentricity are long-lived and could be fitted by an additional MBHB template. It would be interesting to assess whether this is the case by performing PE or a Fisher analysis on such residual signals.

Throughout this work, we have employed the time-domain LISA response, assuming first-generation TDI and ``analytic'' orbits to describe the spacecraft motion, except for a test case using more ``realistic'' orbits, discussed in Appendix~\ref{app:realistic_orbits}. We leave for future work a more systematic assessment of how such orbits affect the degeneracies between the different positions in the sky. This has already been proposed in Ref.~\cite{Garcia-Quiros:2025usi} for lower-mass systems, and it is indeed expected to have a larger effect for longer signals, where the motion of the detector leaves a more significant imprint on the shape of the TDI channels.
As both our lower-mass and ``realistic''-orbit tests show, however, in the presence of waveform differences a stronger degeneracy breaking does not by itself reduce the bias in the sky localization, since it can also favor the wrong sky mode.
Future extensions of this work could therefore include more studies with ``realistic'' orbits (and second-generation TDI), precessing systems, and a more systematic exploration of lower-mass cases. Another natural step would be to go beyond noiseless injections, including Gaussian noise realizations and the confusion foreground from unresolved Galactic binaries, or, more generally, to study the impact of waveform systematics within the context of the global fit using the common datasets~\cite{Katz:2024oqg,Deng:2025wgk}.

Overall, we conclude that, at SNRs $\sim 10^{3}$, current state-of-the-art models are not accurate enough for $10^7\,M_\odot$ MBHBs, and that their accuracy must improve substantially before these biases become negligible.

While this work was being finalized, we became aware of an independent and complementary study~\cite{Marsat:2026} that investigates measurement errors and waveform systematics using the LISA frequency-domain and time-domain response, together with the aligned-spin waveform models \texttt{SEOBNR\_ROM}, \texttt{IMRPhenomXHM}, and \texttt{NRHybSur}.

\begin{acknowledgments}

The authors would like to thank Sylvain Marsat for useful interactions.

We are also grateful to Marcus Haberland, Gonzalo Morrás, and Maria de Lluc Planas for sharing their experience in waveform modeling throughout the development of this work, and to Alessandro Santini for sharing his knowledge of LISA data analysis.
We also thank Aldo Gamboa and Peter James Nee for their expert advice on the dynamics of eccentric binaries.

Additionally, the authors are grateful to Alice Cravioglio, Tim Dietrich, Cheng Foo, Alberto Mangiagli, Harald Pfeiffer, Luca Sebastiani, and Michael J. Williams for useful scientific discussions and feedback, and to Raffi Enficiaud for technical support in developing and checking the code during the first part of this project.

Computations were performed on the Hypatia cluster at the Max Planck Institute for Gravitational Physics, Potsdam.

The authors acknowledge the use of Claude (Anthropic) for code debugging and language revision.

Lorenzo Pompili is supported by a UKRI Future Leaders Fellowship (grant number MR/Y018060/1).

\end{acknowledgments}

\clearpage
\appendix
\setcounter{dbltopnumber}{1}

\begin{figure*}[t]
	\centering
	\includegraphics[height=0.455\linewidth]{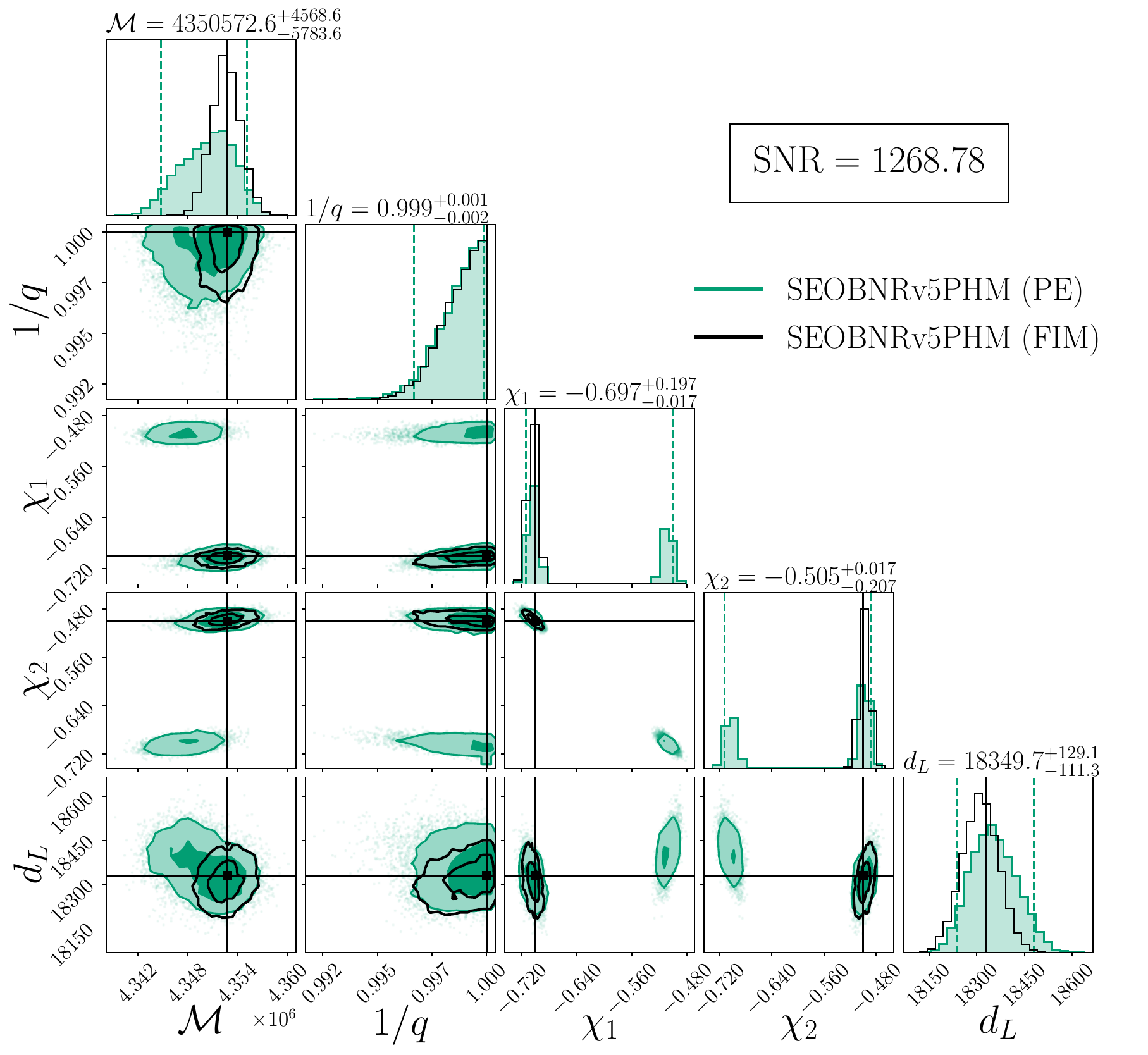}\hfill
	\includegraphics[height=0.455\linewidth]{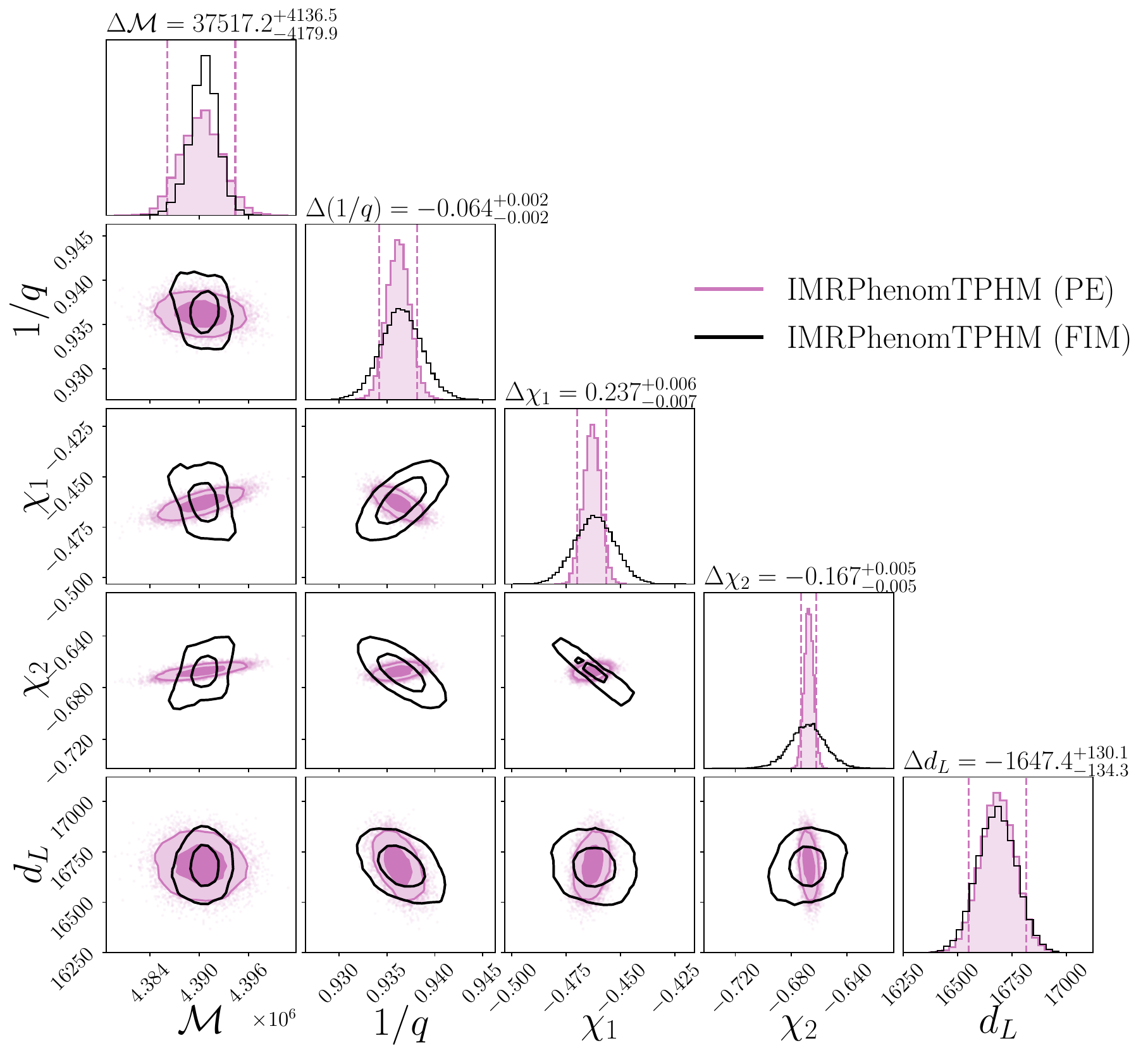}
	\caption{Posterior distributions of the intrinsic parameters from a Bayesian analysis of an injected \texttt{SEOBNRv5PHM} waveform with $M = 10^{7}\,M_\odot$, $q = 1$, $\chi_1 = -0.7$, and $\chi_2 = -0.5$, recovered using the \texttt{SEOBNRv5PHM} waveform model (green),
    and the \texttt{IMRPhenomTPHM} waveform model (pink), employing the \texttt{dynesty} sampler with $N_{\mathrm{live}} = 1000$. In black we show the results from the FIM analysis.
The injected parameter values are indicated by solid black lines, while the dashed vertical lines denote the $90\%$ credible intervals of the posterior distributions.
The contours in the 2D panels represent the $50\%$ and $90\%$ credible regions.
The titles report the median (left panel) and the difference between the median and the injected value (right panel), together with the $90\%$ credible interval of the parameters recovered with the template waveform model.
The injected SNR $\rho_{\mathrm{inj}}$ is reported in the black box.}
	\label{fig:1e7_q1_-0.7_-0.5_intrinsic}
\end{figure*}

\section{Long-wavelength approximation}
\label{app:LWA}

In the long-wavelength limit, we can define antenna patterns $F_+$ and $F_{\times}$ acting on the source-frame GW polarizations $h_+^{0}$ and $h_{\times}^{0}$ as~\cite{Cutler:1997ta}
\begin{figure*}[t]
	\centering
	\includegraphics[height=0.455\linewidth]{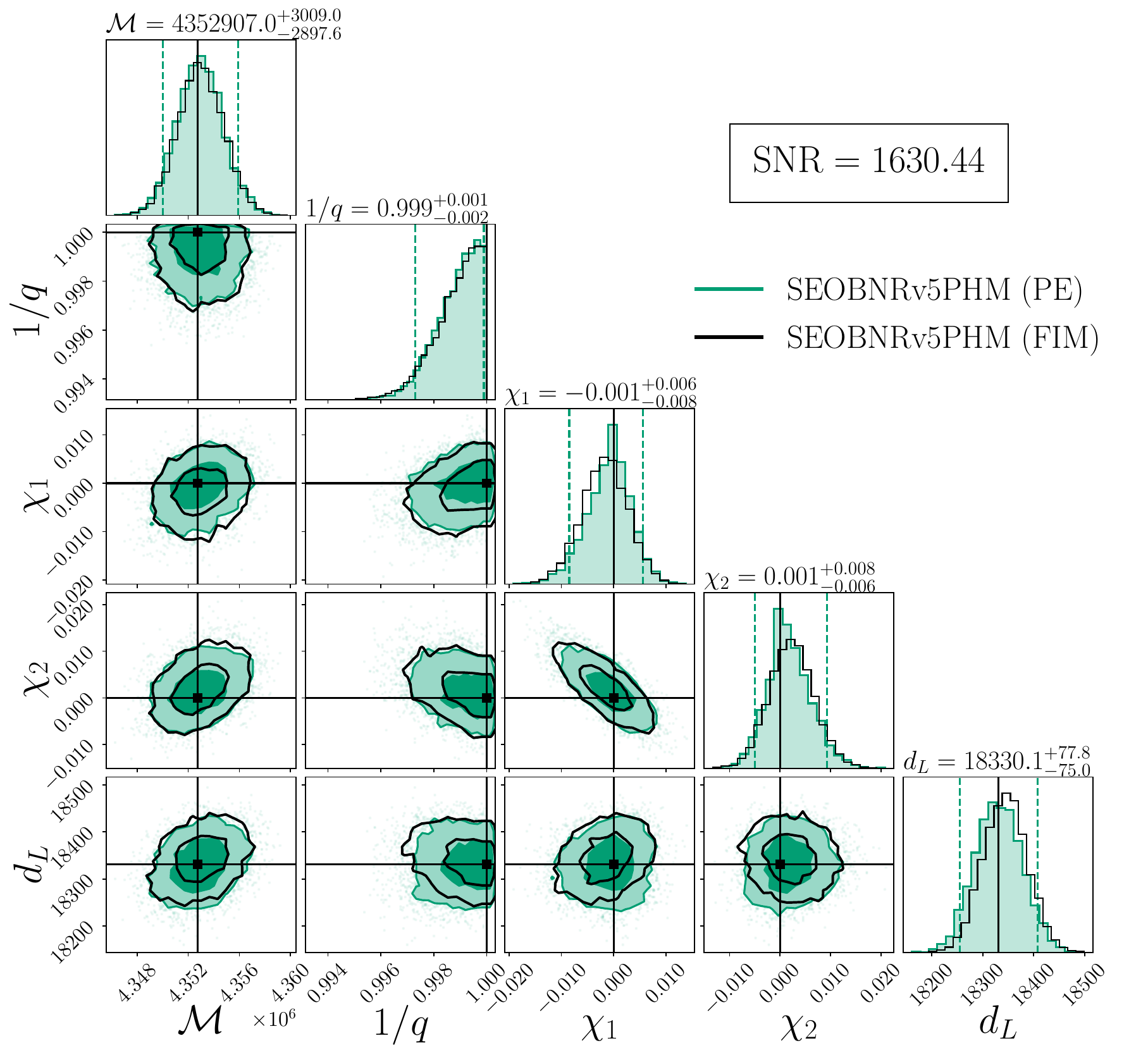}\hfill
	\includegraphics[height=0.455\linewidth]{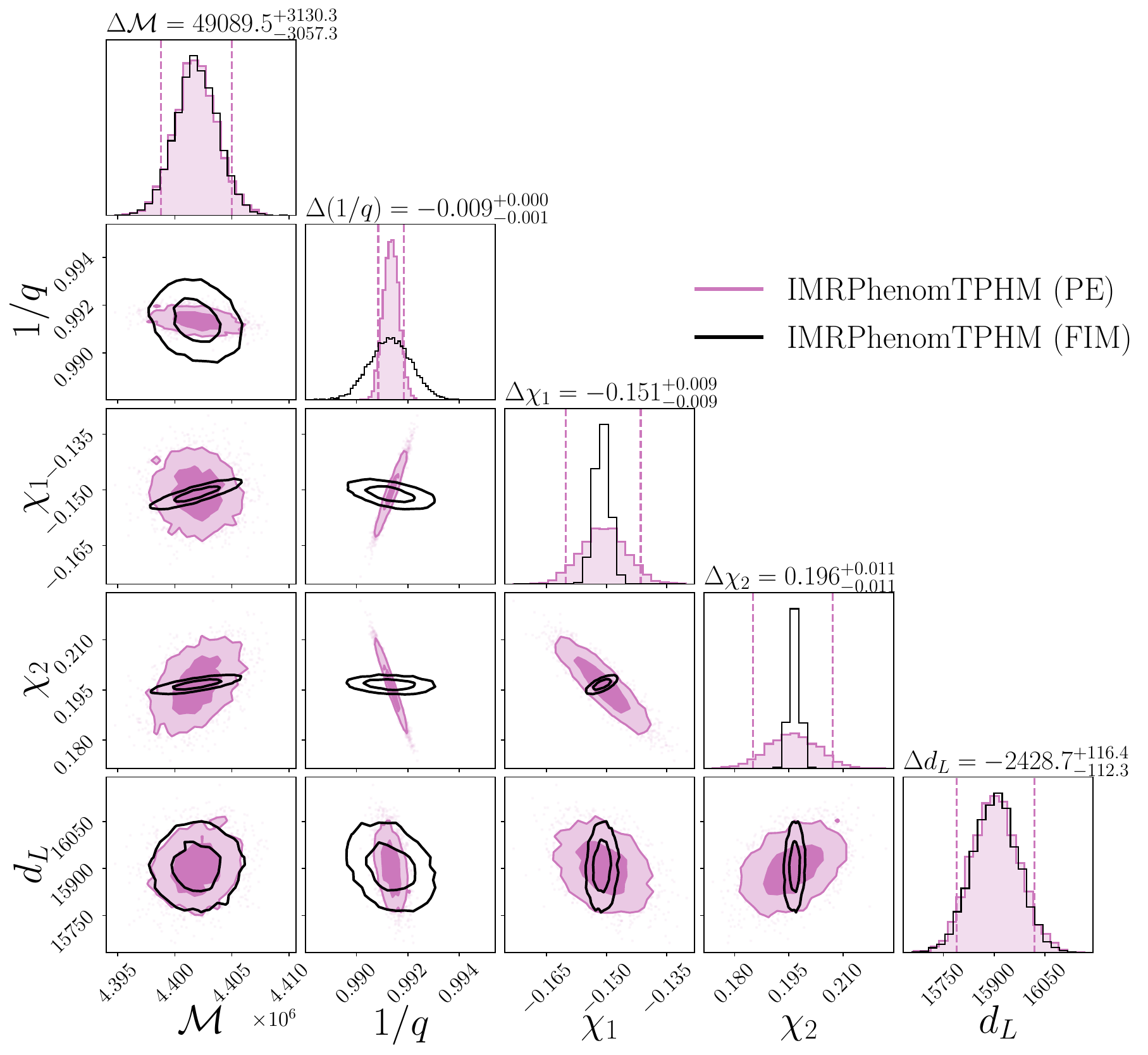}
	\caption{Same as Fig.~\ref{fig:1e7_q1_-0.7_-0.5_intrinsic}, but for $q = 1$, $\chi_1 = 0.0$, and $\chi_2 = 0.0$, employing $N_{\mathrm{live}} = 500$.}
	\label{fig:1e7_q1_0.0_0.0_intrinsic}
\end{figure*}
\begin{subequations}
\label{eq:antenna_patterns}
\begin{align}
F_{+}(\lambda_L,\beta_L,\psi_L) &= \cos(2\psi_L)\,F_{+,0}(\lambda_L,\beta_L) \nonumber \\
                          &\quad + \sin(2\psi_L)\,F_{\times,0}(\lambda_L,\beta_L),
                            \label{eq:Fplus} \\[4pt]
F_{\times}(\lambda_L,\beta_L,\psi_L) &= -\sin(2\psi_L)\,F_{+,0}(\lambda_L,\beta_L) \nonumber \\
                          &\quad + \cos(2\psi_L)\,F_{\times,0}(\lambda_L,\beta_L),
                            \label{eq:Fcross} \\[4pt]
F_{+,0}(\lambda_L,\beta_L) &= \tfrac{1}{2}\left(1 + \sin^{2}\beta_L\right)
                            \cos\!\left(2\lambda_L - \pi/3\right),
                            \label{eq:Fplus0} \\[4pt]
F_{\times,0}(\lambda_L,\beta_L) &= \sin\beta_L \,
                            \sin\!\left(2\lambda_L - \pi/3\right),
                            \label{eq:Fcross0}
\end{align}
\end{subequations}
and then the $A, E, T$ TDI channels become (at leading order in $2\pi fL/c$)
\begin{subequations}
\label{eq:AET-lowfreq}
\begin{align}
A &= -\frac{3}{\sqrt{2}}\left(\frac{L}{c}\right)^{2}
     \Big[\,F_{+}(\lambda_L,\beta_L,\psi_L)\,\ddot{h}_{+}^{0} \nonumber \\
  &\qquad\qquad + F_{\times}(\lambda_L,\beta_L,\psi_L)\,\ddot{h}_{\times}^{0}\,\Big],
     \label{eq:A-lowfreq} \\[4pt]
E &= -\frac{3}{\sqrt{2}}\left(\frac{L}{c}\right)^{2}
     \Big[\,F_{+}(\lambda_L + \pi/4,\beta_L,\psi_L)\,\ddot{h}_{+}^{0} \nonumber \\
  &\qquad\qquad + F_{\times}(\lambda_L + \pi/4,\beta_L,\psi_L)\,\ddot{h}_{\times}^{0}\,\Big],
     \label{eq:E-lowfreq} \\[4pt]
T &= 0.
     \label{eq:T-lowfreq}
\end{align}
\end{subequations}

As explained in Ref.~\cite{Marsat:2020rtl}, if we take the
parameters defined in the LISA frame as $(\lambda_L, \beta_L, \psi_L, \iota, \phi_0)$, where $\iota$ is the inclination angle and $\phi_0$ is the reference phase of the system, as defined in Eq.~\eqref{eq:GW_strain},
we can define a set of transformations that leave the TDI channels unchanged.
First of all, we have a $\beta_L \to -\beta_L$ \textit{reflection}, which can be combined with a transformation of $\psi_L$ and $\iota$ such that
\begin{equation}
\begin{split}
& (A, E, T)(\lambda_L, \beta_L, \psi_L, \iota, \phi_0) \\
& \qquad = (A, E, T)(\lambda_L, - \beta_L, \pi - \psi_L, \pi - \iota, \phi_0) ,
\end{split}
\end{equation}
given that, from Eqs.~\eqref{eq:GW_strain},~\eqref{eq:spherical_harm}, and~\eqref{eq:modes_symmetry},
\begin{equation}
  \iota \to \pi - \iota
  \quad\Longrightarrow\quad
  \begin{cases}
    h_{+}^{0} \to h_{+}^{0}, \\[4pt]
    h_{\times}^{0} \to -h_{\times}^{0},
  \end{cases}
\end{equation}
and taking into account Eqs.~\eqref{eq:antenna_patterns} and~\eqref{eq:AET-lowfreq}.

Second, if we shift $\lambda_L \to \lambda_L + \pi/2$ and $\psi_L \to \psi_L + \pi/2$, we get
\begin{equation}
\begin{split}
& (A, E, T)(\lambda_L, \beta_L, \psi_L, \iota, \phi_0) \\
& \qquad = (A, E, T)(\lambda_L + \pi/2, \beta_L, \psi_L + \pi/2, \iota, \phi_0) .
\end{split}
\end{equation}

\begin{figure*}[t]
	\centering
	\includegraphics[height=0.455\linewidth]{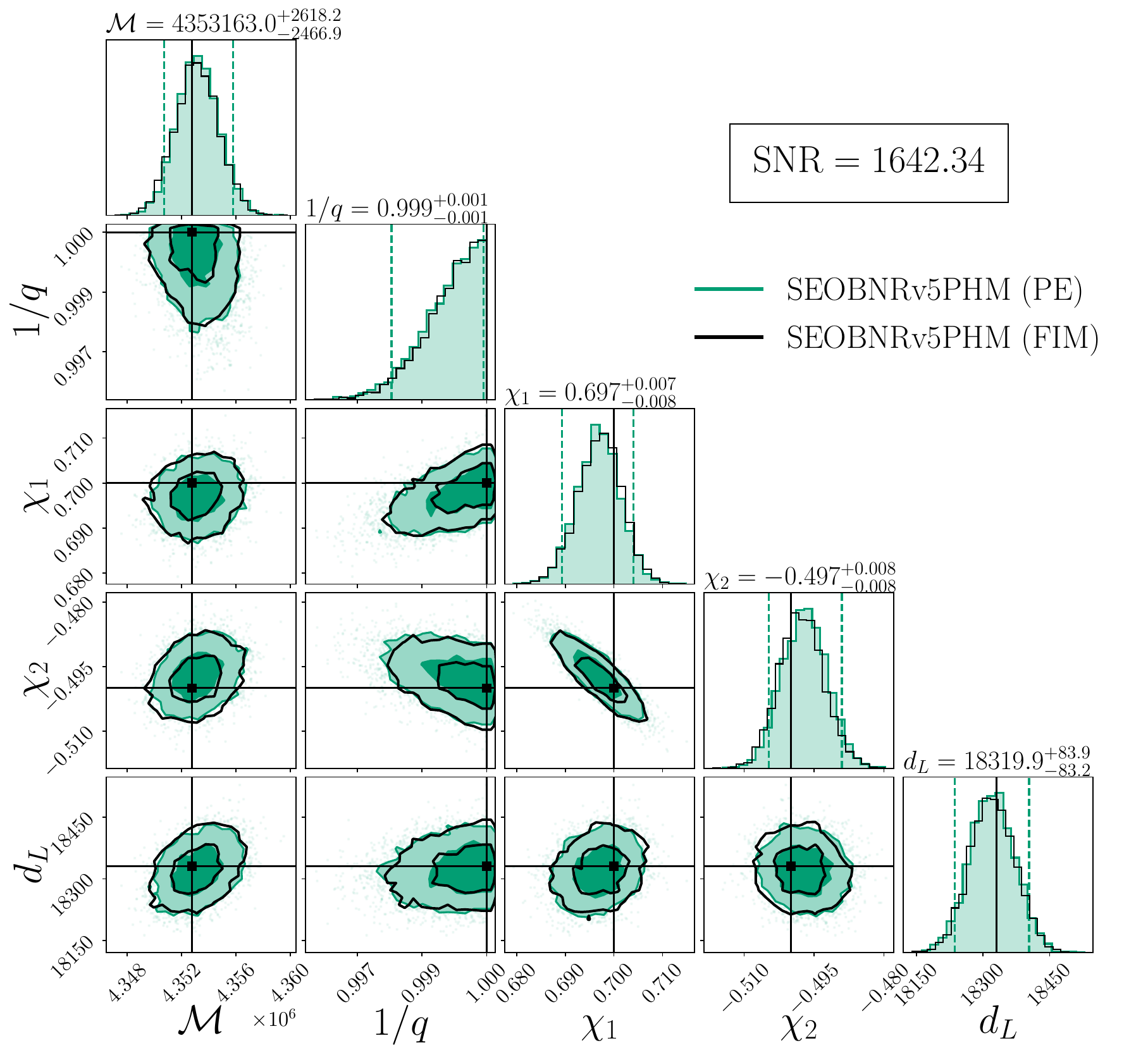}\hfill
	\includegraphics[height=0.455\linewidth]{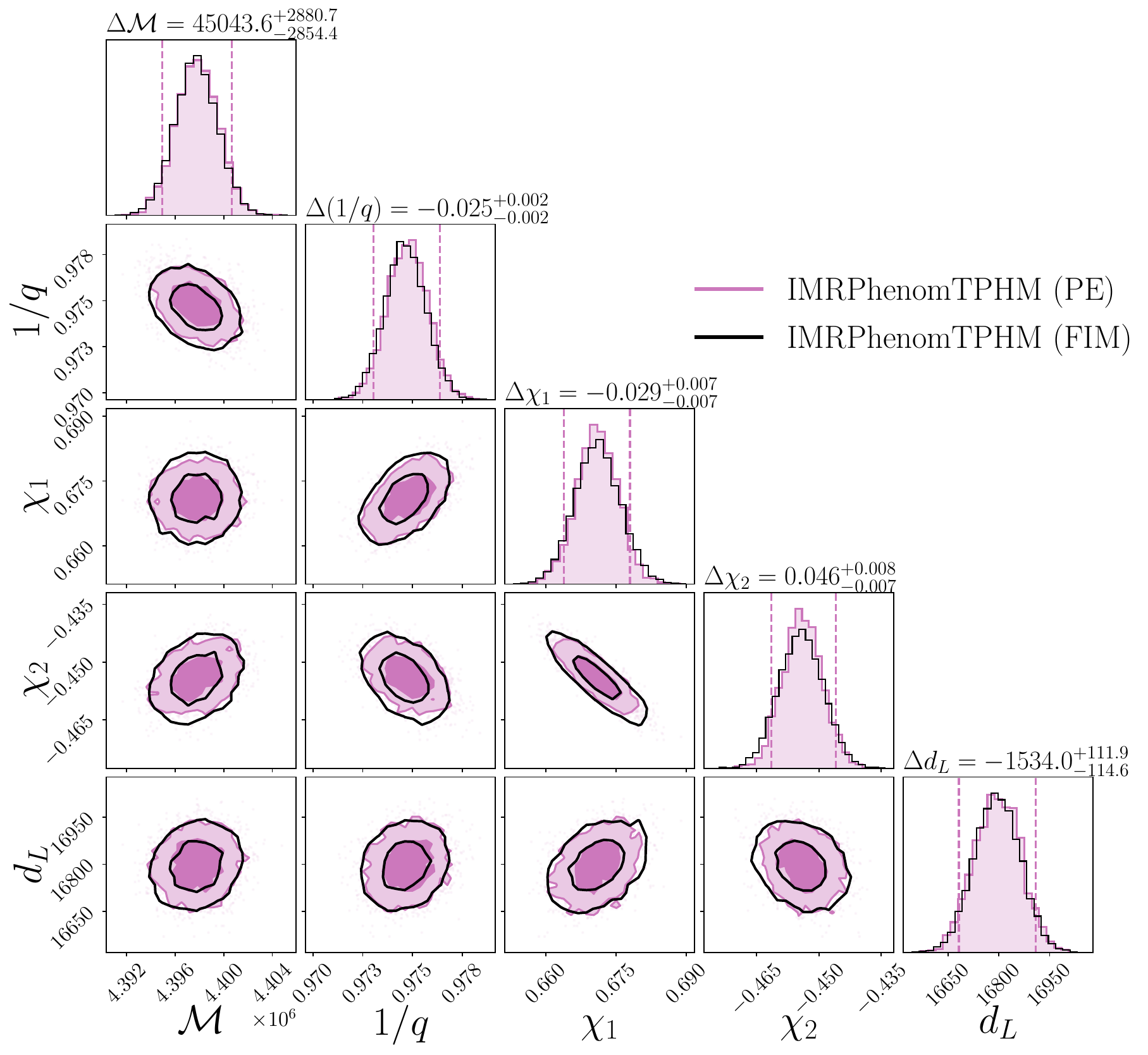}
	\caption{Same as Fig.~\ref{fig:1e7_q1_-0.7_-0.5_intrinsic}, but for $q = 1$, $\chi_1 = 0.7$, and $\chi_2 = -0.5$, employing $N_{\mathrm{live}} = 500$.}
	\label{fig:1e7_q1_0.7_-0.5_intrinsic}
\end{figure*}

If we combine these two transformations, we obtain the eight degenerate sky modes listed in Eq.~\eqref{eq:sky_modes}.

\section{Definition of LISA orbits}
\label{app:LISA_orbits}

In this work, we model the motion of the LISA constellation with the standard ``analytic'' orbits. The relevant parameters are
\begin{align}
  R      &= 1\,\mathrm{AU} , &
  \epsilon &= \frac{L}{2\sqrt{3}\,R} , \nonumber \\
  \Omega_\oplus &= \frac{2\pi}{Y_{\mathrm{sid}}} , &
  t_0    &= \frac{\kappa\,Y_{\mathrm{ast}}}{2\pi} ,
\end{align}
where $R$ is the orbital radius of the guiding center, $L$ the nominal
armlength (Sec.~\ref{subsec:lisa_response}), $\epsilon$ the eccentricity of the spacecraft orbits, $\Omega_\oplus$ the angular velocity of the guiding center,
and $\kappa$ the initial phase of the constellation, which sets the time offset $t_0$. Here
$Y_{\mathrm{sid}}$ is the J2000 sidereal year and $Y_{\mathrm{ast}}$ the astronomical (Julian) year.
The orbital and spacecraft phases are
\begin{equation}
  \alpha(t) = \Omega_\oplus\,(t_0 + t) , \qquad
  \gamma_n = \gamma_0 + \frac{2\pi(n-1)}{3} ,
\end{equation}
with $n = 1,2,3$ labeling the spacecraft and $\gamma_0$ the initial phase within the triangle. Their positions are then
given by
\begin{align}\label{eq:analytic_orbits}
  x_n &= R\cos\alpha \nonumber \\
      &\quad + R\epsilon\left[\sin\alpha\cos\alpha\sin\gamma_n
              - (1+\sin^2\alpha)\cos\gamma_n\right] , \\
  y_n &= R\sin\alpha \nonumber \\
      &\quad + R\epsilon\left[\sin\alpha\cos\alpha\cos\gamma_n
              - (1+\cos^2\alpha)\sin\gamma_n\right] , \\
  z_n &= -\sqrt{3}\,R\epsilon\cos(\alpha-\gamma_n) ,
\end{align}
and the corresponding velocities by
\begin{align}
  \dot{x}_n &= R\Omega_\oplus\left[-\sin\alpha + \epsilon\sin(\gamma_n-2\alpha)\right] , \\
  \dot{y}_n &= R\Omega_\oplus\left[\cos\alpha + \epsilon\cos(2\alpha-\gamma_n)\right] , \\
  \dot{z}_n &= \sqrt{3}\,R\epsilon\Omega_\oplus\sin(\alpha-\gamma_n) .
\end{align}

Orbits of this kind are commonly referred to in the literature as ``equal-armlength'' orbits, although they still include a small variation of the LISA armlengths over time, $\Delta L/c \approx 1.66 \times 10^{-3}\,\mathrm{s}$.
For further checks (Appendix~\ref{app:realistic_orbits}), we also consider ``realistic'' orbits. While the ``analytic'' orbits model the Keplerian motion of the LISA spacecraft to first order in the orbital eccentricity, the ``realistic'' orbits also include second-order terms, which induce a larger variation of the armlengths ($\Delta L/c \approx 4 \times 10^{-2}\,\mathrm{s}$); the corresponding orbital equations are given in Ref.~\cite{Rubbo:2003ap}. Although the armlengths vary in both orbital scenarios, we use first-generation TDI variables throughout; as discussed in Sec.~\ref{subsec:lisa_response}, this choice is not important for the noiseless data considered here.

The time-domain response function employed here induces nulls in the detector response that vary in time (owing to the varying armlengths); consequently, the corresponding PSD should also vary in time, an effect not accounted for in a standard frequency-domain analysis. This can lead to invalid likelihood computations even for noiseless data. The issue is inconsequential for the $M = 10^{7}\,M_\odot$ systems, however, since they remain in the low-frequency regime of the LISA band, below the frequencies at which the nulls appear; moreover, these systems inspiral and merge within the LISA band quickly enough that time-varying effects are likely negligible. The lower-mass signals used for the mismatches of Sec.~\ref{subsec:mismatch_mtot} instead reach these frequencies; for them, we mask out the frequencies around the nulls, as described there.

\begin{figure*}[t]
	\centering
	\includegraphics[height=0.455\linewidth]{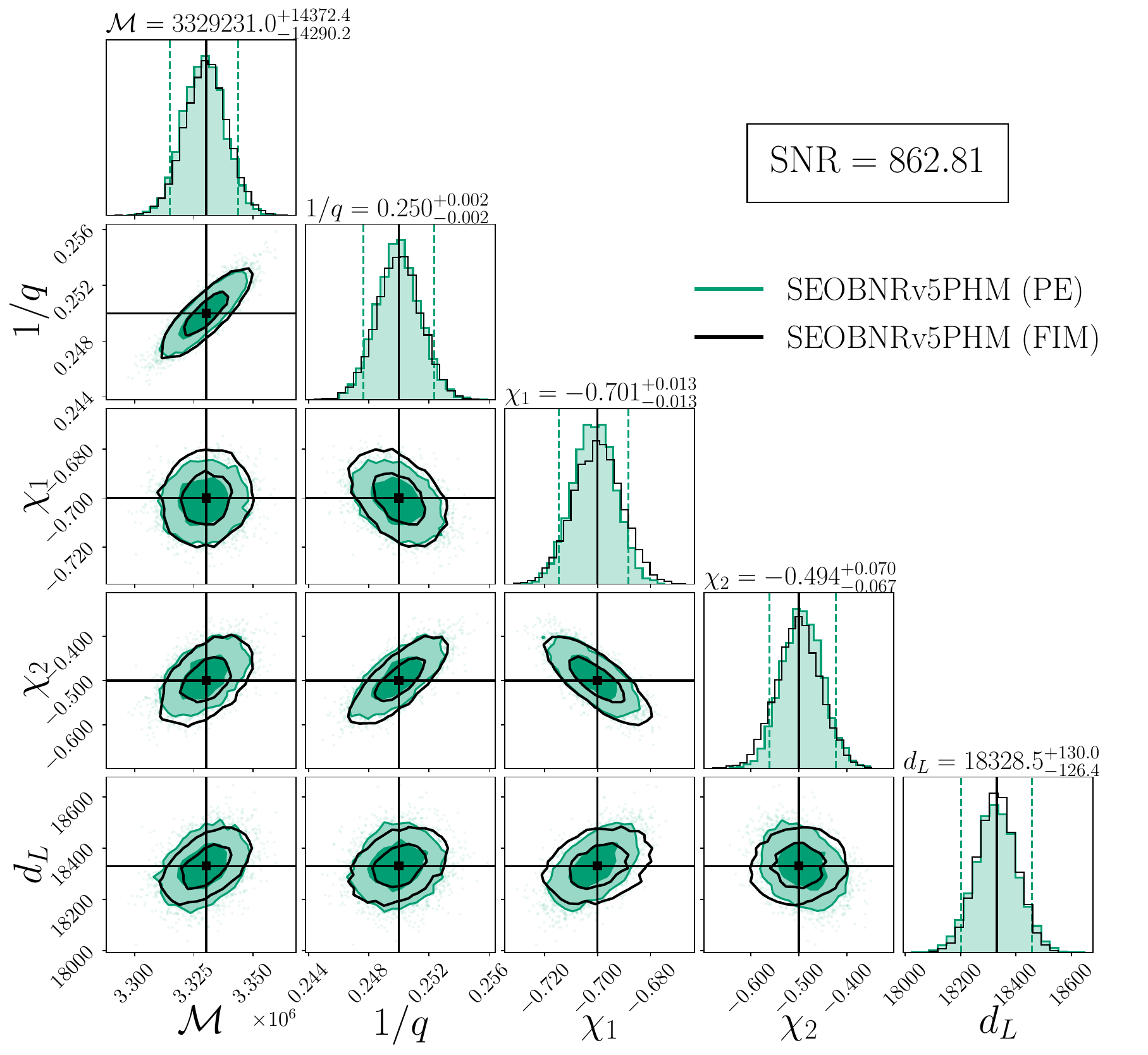}\hfill
	\includegraphics[height=0.455\linewidth]{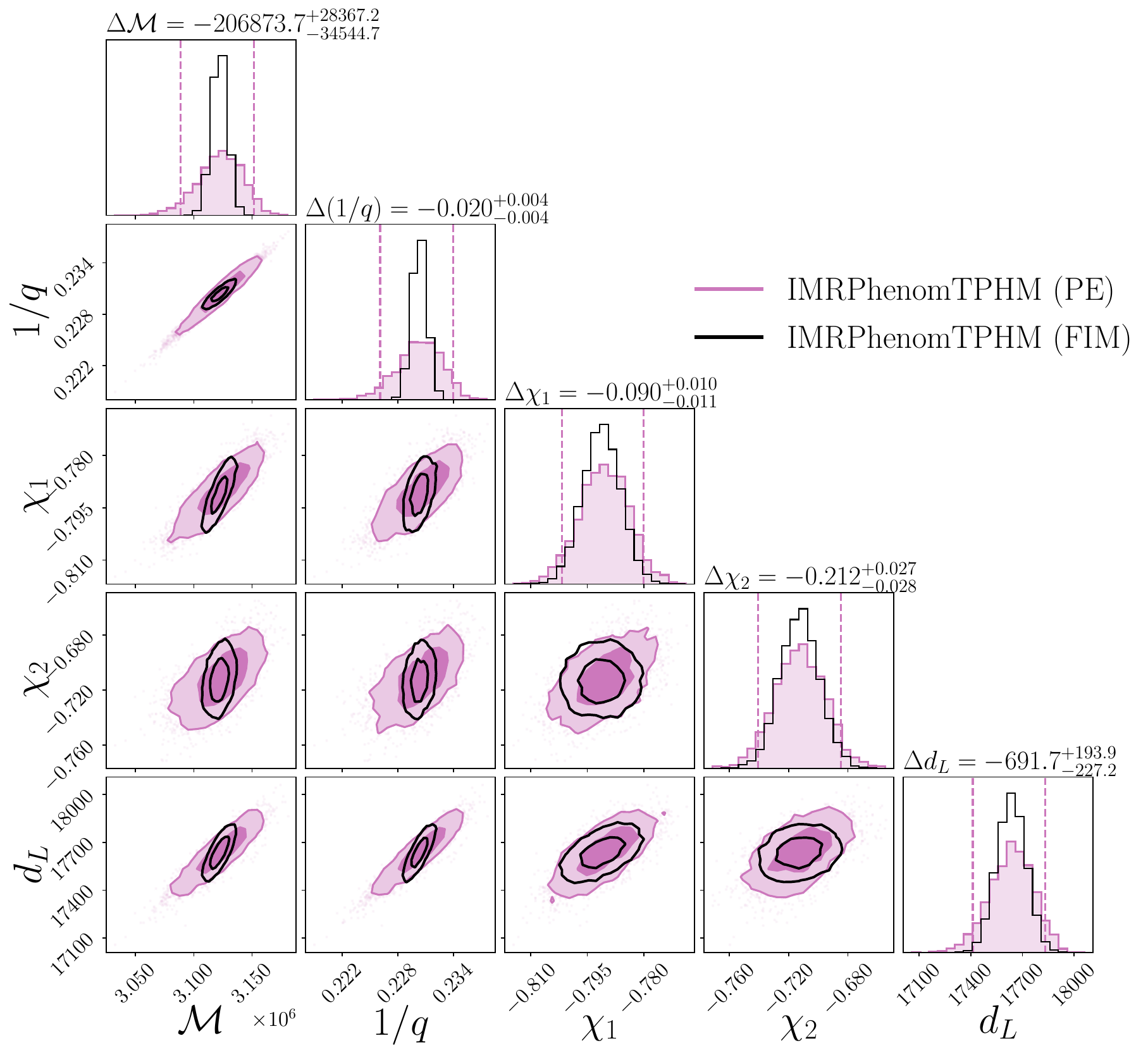}
	\caption{Same as Fig.~\ref{fig:1e7_q1_-0.7_-0.5_intrinsic}, but for $q = 4$, $\chi_1 = -0.7$, and $\chi_2 = -0.5$, employing $N_{\mathrm{live}} = 500$.}
	\label{fig:1e7_q4_-0.7_-0.5_intrinsic}
\end{figure*}

\section{Nested sampling}
\label{app:nested_sampling}

In this appendix, we provide a brief description of the nested-sampling algorithm, and the meaning of the $N_{\mathrm{live}}$ parameter mentioned in Sec.~\ref{subsec:bayesian_and_sampling}.

In this work, we employ the \texttt{dynesty}~\cite{Speagle:2019ivv} sampler, which uses nested sampling as a way of reconstructing the posterior shape by numerically approximating it with a series of samples $\{\boldsymbol{\theta}_1, \boldsymbol{\theta}_2, \ldots , \boldsymbol{\theta}_N \}$. Nested sampling focuses on estimating the evidence $p(d)$ by dividing the prior space into iso-likelihood surfaces of
value $\mathcal{L}$, and integrating over the enclosed prior volume. In this way, the multidimensional evidence integral is recast as a one-dimensional integral over the prior volume, $p(d) = \int_{0}^{1} \mathcal{L}(X)\,\mathrm{d}X$, which is usually far more tractable than evaluating it from its standard definition.
For a likelihood threshold $\mathcal{L}_{\rm th}$, the algorithm identifies the enclosed prior volume $X(\mathcal{L}_{\rm th})$ such that
\begin{equation}
X(\mathcal{L}_{\rm th}) = \int_{\mathcal{L}(\boldsymbol{\theta}) \geq \mathcal{L}_{\rm th}} \pi(\boldsymbol{\theta})\, \mathrm{d}\boldsymbol{\theta} .
\end{equation}
\begin{figure*}[t]
	\centering
	\includegraphics[height=0.455\linewidth]{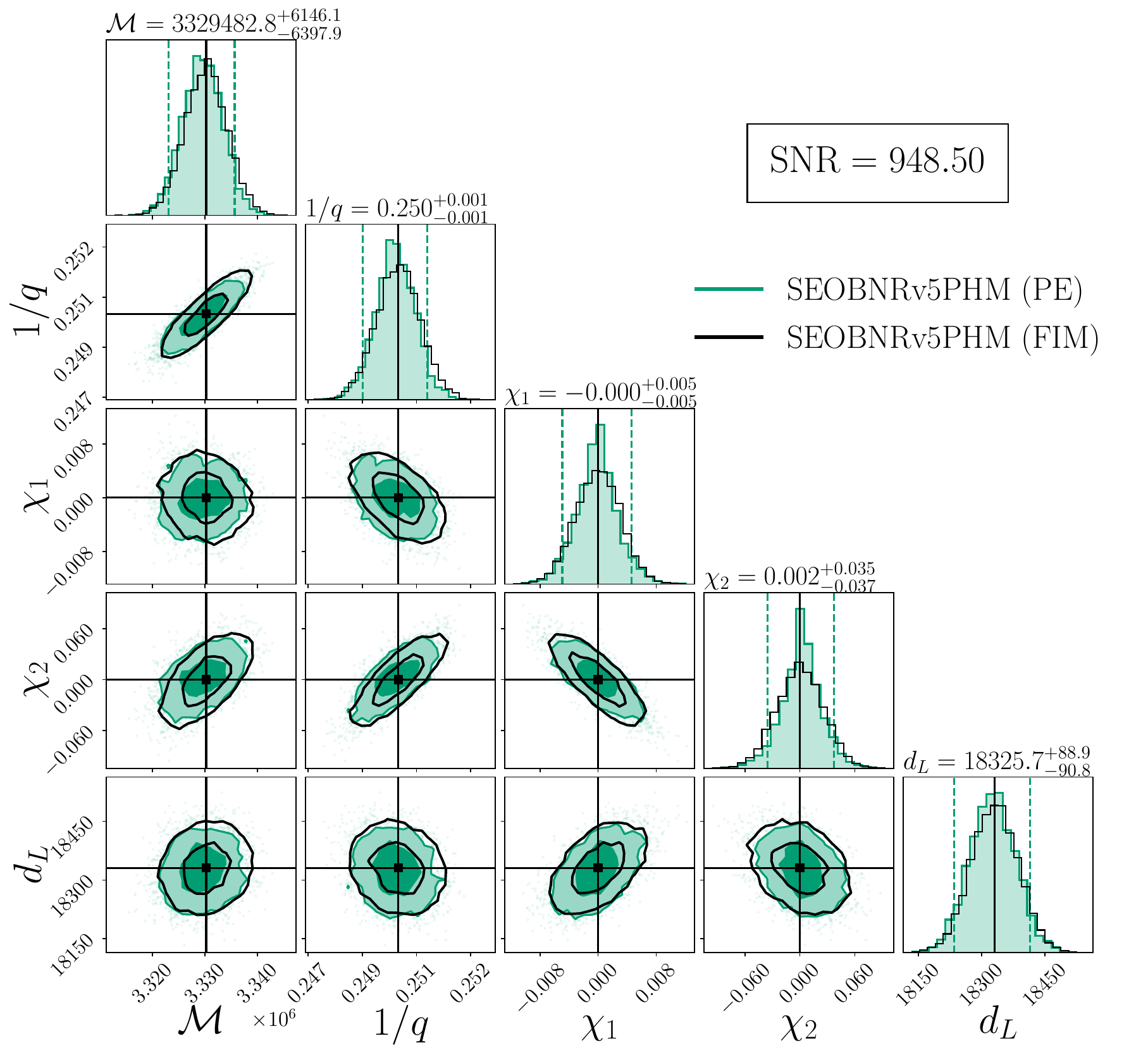}\hfill
	\includegraphics[height=0.455\linewidth]{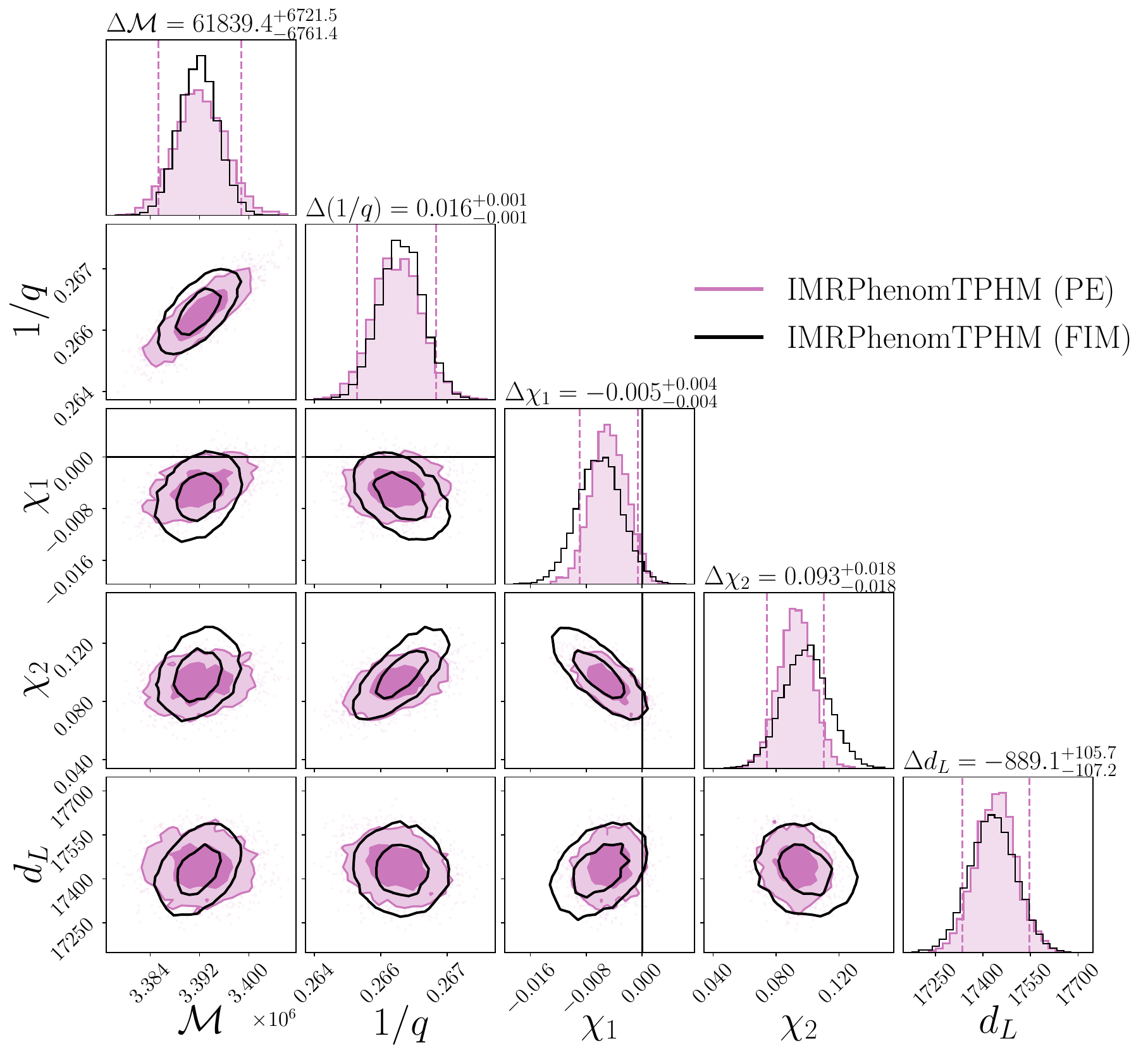}
	\caption{Same as Fig.~\ref{fig:1e7_q1_-0.7_-0.5_intrinsic}, but for $q = 4$, $\chi_1 = 0.0$, and $\chi_2 = 0.0$, employing $N_{\mathrm{live}} = 500$.}
	\label{fig:1e7_q4_0.0_0.0_intrinsic}
\end{figure*}
\begin{figure*}[t]
	\centering
	\includegraphics[height=0.455\linewidth]{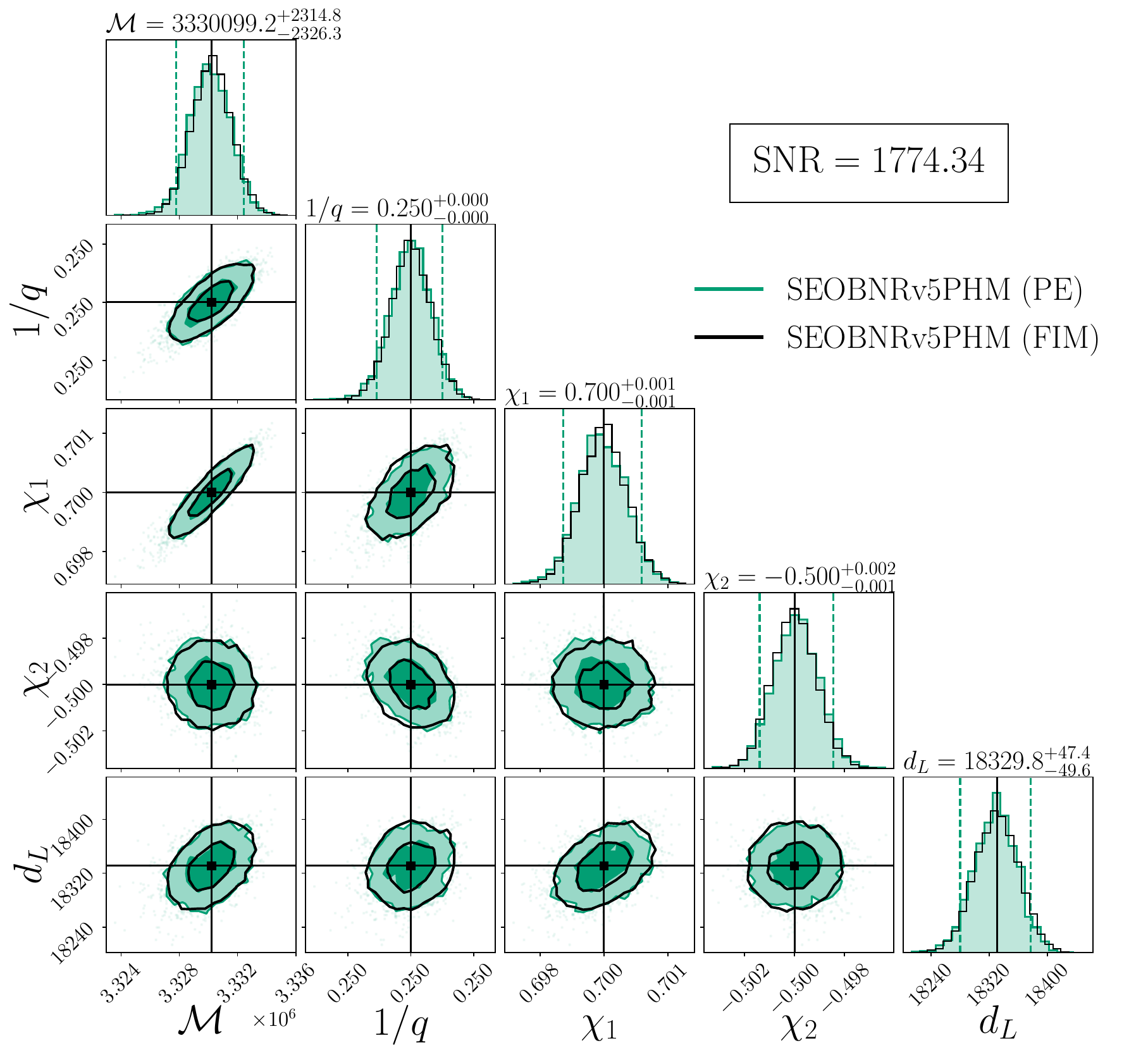}\hfill
	\includegraphics[height=0.455\linewidth]{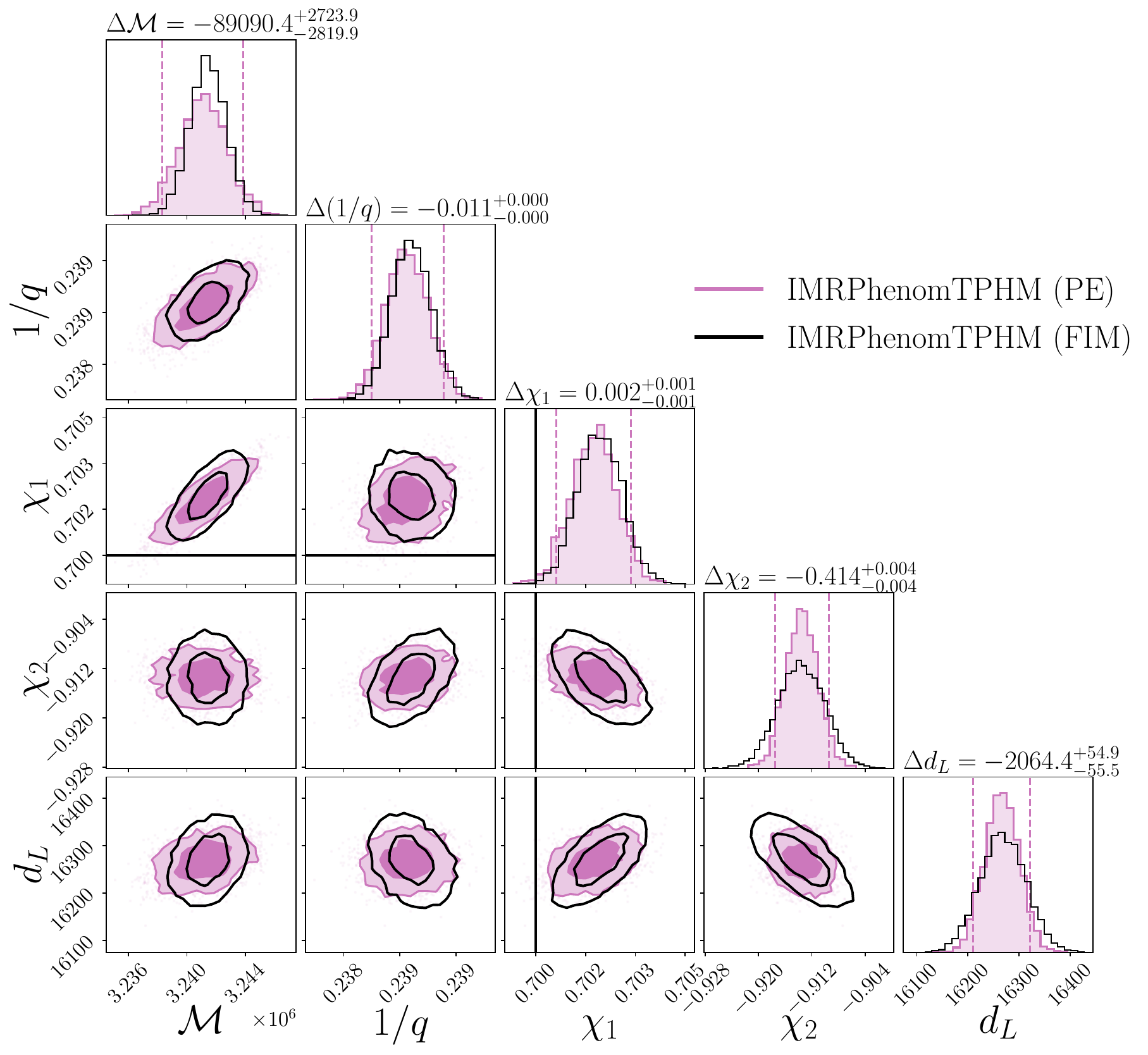}
	\caption{Same as Fig.~\ref{fig:1e7_q1_-0.7_-0.5_intrinsic}, but for $q = 4$, $\chi_1 = 0.7$, and $\chi_2 = -0.5$, employing $N_{\mathrm{live}} = 500$.}
	\label{fig:1e7_q4_0.7_-0.5_intrinsic}
\end{figure*}
A nested-sampling algorithm uses at each iteration a set of $N_{\mathrm{live}}$ ``live points'' to explore that volume,
iteratively removing the live point with the lowest value of $\mathcal{L}$, which then becomes a so-called ``dead point'', and replacing it with a new point drawn from the prior with higher likelihood. After $i$ iterations, $i$ dead points have been accumulated, and the enclosed prior volume is statistically estimated as $X_i \approx \exp\left(-i/N_{\mathrm{live}}\right)$.
Once the stopping condition is reached, and the set of dead points $\{\boldsymbol{\theta}_1, \boldsymbol{\theta}_2, \ldots , \boldsymbol{\theta}_N \}$ has been collected, the total evidence is computed using the trapezoidal rule,
with $\mathcal{L}_i = \mathcal{L}(\boldsymbol{\theta}_i)$ and the stored values of $X_i$, while the posterior is reconstructed by weighting each dead point by $\mathcal{L}_i\,\Delta X_i$.
Increasing the number of live points makes the prior volume shrink more slowly, allowing a finer exploration, and leads to a better estimate of the evidence and, therefore, of the posteriors.

\section{Semianalytic maximization over the extrinsic parameters}
\label{sec:fstat}

In this appendix, we describe a semianalytic procedure for maximizing the likelihood over the four extrinsic parameters $(d_L,\psi,\iota,\phi_0)$ at fixed values of the reduced parameter vector $\boldsymbol{\vartheta}$ of \cref{eq:search_vector}.
The maximization is performed analytically over $(d_L, \psi)$, and numerically over $(\iota, \phi_0)$.

The LISA response described in Sec.~\ref{subsec:lisa_response} is linear in the two GW polarizations and, therefore,  the Fourier-domain TDI variables $\tilde{H}^{k}$, $k \in \{A, E, T\}$, can be written in terms of two linear operators, $\mathrm{R}_{+}^{k}$ and $\mathrm{R}_{\times}^{k}$, acting on them, $\tilde{H}^{k} = \mathrm{R}^k_+[h_+] + \mathrm{R}^k_\times[h_\times]$.
The operator $\mathrm{R}_{+/\times}^{k}$ is linear for real-valued functions.
To simplify notation, we define the real-valued operator of a complex function $u$ as
\begin{equation}
	\label{eq:E_R}
	\mathrm{R}^k[u] \equiv \mathrm{R}^k_+\!\left[\Re\{u\} \right] - \mathrm{R}^k_\times\!\left[\Im\{u\} \right].
\end{equation}

Combining \cref{eq:GW_strain,eq:psi_rotation}, the observer-frame strain can be written as
\begin{equation}
 	h = \frac{d_L^{\rm ref}}{d_L}\, e^{-2i\psi}\, h_{\rm ref},
	\qquad
	h_{\rm ref} = \frac{1}{d_L^{\rm ref}} \sum_{\ell m} h_{\ell m}(t;\bm{\xi})\, {}_{-2}Y_{\ell m}(\iota,\phi_0),
 	\label{eq:E_href}
\end{equation}
where $d_L^{\rm ref}$ is an arbitrary, fixed reference distance.
The reference waveform $h_{\rm ref}$ depends on $(\bm{\xi},\iota,\phi_0)$ but is independent of $d_L$ and $\psi$.
Using the real linearity of the response operator, we express the
template response as
\begin{equation}
 	\mathrm{R}^k[h] = a_1 w_1 + a_2 w_2,
	\qquad
	w_1 \equiv \mathrm{R}^{k}[h_{\rm ref}],
	\quad
	w_2 \equiv \mathrm{R}^{k}[ih_{\rm ref}],
	\label{eq:E_uv}
\end{equation}
where the two real amplitude parameters are given by
\begin{equation}
	a_1 = \frac{d_L^{\rm ref}}{d_L}\cos 2\psi,
	\qquad
	a_2 = -\frac{d_L^{\rm ref}}{d_L}\sin 2\psi.
	\label{eq:E_amps}
\end{equation}
The basis vectors $w_1$ and $w_2$ therefore correspond to the TDI responses evaluated at $d_L^{\rm{ref}}$ with $\psi = 0$ and $\psi = -\pi/4$, respectively.
This is because multiplication of the complex strain by $i$ transforms the polarizations according to $(h_+, h_\times) \mapsto (h_\times, -h_+)$, corresponding to a shift $\psi \mapsto \psi - \pi/4$.

The transformation in \cref{eq:E_amps} implies that maximizing over $(d_L, \psi)$ is equivalent to maximizing over $\bm{a} = (a_1, a_2)$.
Substituting \cref{eq:E_uv} into the Gaussian log-likelihood of \cref{eq:likelihood}, we obtain (with $Q$ and $\bm b$ defined in \cref{eq:E_Qb} below)
\begin{equation}
	\log\mathcal{L} = \bm{a}^{\rm T}\bm{b} - \frac{1}{2}\bm{a}^{\rm T}Q\bm{a} - \frac{1}{2}\langle d|d\rangle.
	\label{eq:E_quadratic}
\end{equation}
Since $(d_L, \psi)$ enter only through $(a_1, a_2)$, the likelihood can be maximized over these
two parameters \textit{exactly}, as in the standard
$\mathcal{F}$-statistic~\cite{Buonanno:2009zt,Capano:2013raa,Deng:2025qhx}.
Here, $Q$ is the $2\times2$ matrix of inner products of $(w_1, w_2)$ and $\bm{b}$ is the vector of
their projections onto the data,
\begin{equation}
	Q =
	\begin{pmatrix}
		\langle w_1|w_1\rangle & \langle w_1|w_2\rangle\\
		\langle w_1|w_2\rangle & \langle w_2|w_2\rangle
	\end{pmatrix},
	\qquad
	\bm{b} =
	\begin{pmatrix}
		\langle w_1|d\rangle\\
		\langle w_2|d\rangle
	\end{pmatrix}.
	\label{eq:E_Qb}
\end{equation}
Since $Q$ is positive definite (as long as $w_1$ and $w_2$ are linearly independent), the maximum is located at $\hat{\bm{a}} = Q^{-1} \bm{b}$.
The corresponding maximum log-likelihood is
\begin{equation}
	\max_{d_L,\psi}\log\mathcal{L} = \log\mathcal{L}_{\mathcal{F}}(\iota,\phi_0;\boldsymbol{\vartheta}) - \frac{1}{2}\langle d|d\rangle,
	\quad
	\log\mathcal{L}_{\mathcal{F}} \equiv \frac{1}{2}\bm{b}^{\rm T}Q^{-1}\bm{b}.
	\label{eq:E_LF}
\end{equation}
This is the $\mathcal{F}$-statistic~\cite{Buonanno:2009zt,Capano:2013raa,Deng:2025qhx}.
Inverting \cref{eq:E_amps}, the maximum-likelihood estimates of $d_L$ and $\psi$ are obtained as
\begin{equation}
	\hat{d}_L = \frac{d_L^{\rm ref}} {\sqrt{\hat{a}_1^2+\hat{a}_2^2}},
	\qquad
	\hat{\psi} = -\frac{1}{2} \arg\left(\hat{a}_1 + i\,\hat{a}_2\right) \pmod{\pi}.
	\label{eq:E_invert}
\end{equation}
We note that both the maximum likelihood and the recovered physical parameters are independent of the choice of $d_L^{\rm{ref}}$, which we fix to the injected value.

For waveforms containing only the $(2,2)$ mode, the dependence on $(\iota, \phi_0)$ can also be absorbed into the amplitude parameters, recovering the standard $\mathcal{F}$-statistic~\cite{Buonanno:2009zt,Deng:2025qhx}.
This is not possible in the presence of higher harmonics due to the distinct angular dependence of individual modes.
We therefore maximize over $(\iota,\phi_0)$ numerically, as described below.

A direct numerical maximization of $\log\mathcal{L}_{\mathcal{F}}$ over $(\iota,\phi_0)$ would require repeated evaluations of the waveform projection and the associated noise-weighted inner products.
These operations can be avoided by constructing an angle-independent basis of TDI responses to the individual spherical-harmonic modes.

The linearity of $\mathrm{R}^k$ allows us to decompose $(w_1, w_2)$ as
\begin{equation}
	\begin{aligned}
		w_1 &= \sum_{\ell m} \left(\Re\{{}_{-2}Y_{\ell m}\}\,B_{\ell m} + \Im\{{}_{-2}Y_{\ell m}\}\,C_{\ell m} \right),\\
		w_2 &= \sum_{\ell m} \left(\Re\{{}_{-2}Y_{\ell m}\}\,C_{\ell m} - \Im\{{}_{-2}Y_{\ell m}\}\,B_{\ell m}\right),
	\end{aligned}
	\label{eq:E_modes}
\end{equation}
where
\begin{equation}
	B_{\ell m} \equiv \frac{\mathrm{R}^k[h_{\ell m}]}{d_L^{\rm ref}},
	\qquad
	C_{\ell m} \equiv \frac{\mathrm{R}^k[ih_{\ell m}]}{d_L^{\rm ref}}.
	\label{eq:E_basis}
\end{equation}
The $2N$ basis vectors $\{g_I\}=\{B_{\ell m},C_{\ell m}\}$, where $N$ is the number of $(\ell,m)$ harmonics including negative $m$, depend only on $\boldsymbol{\vartheta}$ and are independent of all four extrinsic parameters.
For each $\boldsymbol{\vartheta}$, we precompute the basis, its Gram matrix, and its projections onto the data,
\begin{equation}
	G_{IJ}=\langle g_I|g_J\rangle,
	\qquad
	p_I=\langle g_I|d\rangle.
\end{equation}
The angular dependence is then entirely encoded in the real coefficient vectors
\begin{equation}
	\begin{aligned}
		\bm{c} &= \bigl(\Re\{{}_{-2}Y_{\ell m}\}, \Im\{{}_{-2}Y_{\ell m}\}\bigr)_{\ell m},\\
		\bm{s} &= \bigl(-\Im\{{}_{-2}Y_{\ell m}\}, \Re\{{}_{-2}Y_{\ell m}\}\bigr)_{\ell m},
	\end{aligned}
\end{equation}
such that $w_1 = \sum_I c_I g_I$ and $w_2 = \sum_I s_I g_I$.
Consequently, the quantities entering the $\mathcal{F}$-statistic can be expressed as
\begin{equation}
	Q =
	\begin{pmatrix}
		\bm{c}^{\rm T}G\bm{c} & \bm{c}^{\rm T}G\bm{s}\\
		\bm{c}^{\rm T}G\bm{s} & \bm{s}^{\rm T}G\bm{s}
	\end{pmatrix},
	\qquad
	\bm{b} =
	\begin{pmatrix}
		\bm{c}^{\rm T}\bm{p}\\
		\bm{s}^{\rm T}\bm{p}
	\end{pmatrix}.
	\label{eq:E_Qb_modes}
\end{equation}
Crucially, evaluating $\log\mathcal{L}_{\mathcal{F}}$ at a new $(\iota,\phi_0)$ does not require additional waveform or response computation.
This is beneficial because those evaluations dominate the computational cost of the optimization.\footnote{The same holds true for a full PE run.}

The angular maximization is performed by evaluating $\log\mathcal{L}_{\mathcal{F}}$ on a uniform grid spanning $\iota\in[0.05,\pi-0.05]$ and $\phi_0\in[0,2\pi)$, and subsequently refining the estimate using local Nelder--Mead optimization.
The grid excludes face-on and face-off configurations because $\phi_0$ and $\psi$ become degenerate at these inclinations.
However, for the systems considered in this work, neither the injected nor the recovered values lie close to these boundaries.

The resulting log-likelihood over the reduced parameter space is given by
\begin{equation}
	\log\mathcal{L}_{\rm reduced}(\boldsymbol{\vartheta}) = \max_{\iota,\phi_0} \log\mathcal{L}_{\mathcal{F}}(\iota,\phi_0;\boldsymbol{\vartheta}) - \frac{1}{2}\langle d|d\rangle.
	\label{eq:E_profile}
\end{equation}
This is the objective function maximized by the differential evolution algorithm described in Sec.~\ref{subsec:likelihood_optimization}.

The decomposition in \cref{eq:E_modes} relies on the strict linearity of the response operator.
For the PE, we apply a data-dependent taper at the beginning of each TDI segment, based on the locations of local extrema.
If applied independently to individual modes, this prescription would violate the linearity required by the mode decomposition, since distinct tapers would be applied to each mode.
To circumvent this issue, we construct the taper window from a reference projection of the full waveform and subsequently apply the same window to all individual mode responses.
We hold the window fixed throughout the maximization over the extrinsic parameters for a given $\boldsymbol{\vartheta}$.

\begin{table*}[tp]
  \centering
  \caption{Same as Table~\ref{tab:bias_intrinsic}, but for the remaining sampled parameters ($\iota, \phi_0, \psi, \lambda, \beta, \Delta t_M$).}
  \label{tab:bias_extrinsic}
  \footnotesize
  \setlength{\tabcolsep}{12pt}%
  \setlength{\aboverulesep}{0pt}%
  \setlength{\belowrulesep}{0pt}%
  \setlength{\extrarowheight}{1.5pt}%
   \begin{ruledtabular}
   \begin{tabular}{r r r r r|r r r}
     & & \multicolumn{3}{c|}{$q=1$} & \multicolumn{3}{c}{$q=4$} \\
    $(\chi_1, \chi_2)$ & $\theta$ & $\Delta\theta$ & $\sigma$ & $\Delta\theta/\sigma$ & $\Delta\theta$ & $\sigma$ & $\Delta\theta/\sigma$ \\
    \hline
    \multirow{6}{*}{$(-0.7,\, -0.5)$} & $\iota$ & $1.03$ & $5.16 \times 10^{-1}$ & $2.01$ & $1.08$ & $4.12 \times 10^{-2}$ & $2.63 \times 10$ \\
     & $\phi_0$ & $-3.13$ & $4.95 \times 10^{-2}$ & $-6.34 \times 10$ & $-2.40$ & $1.68$ & $-1.43$ \\
     & $\psi$ & $-1.08$ & $9.41 \times 10^{-1}$ & $-1.15$ & $-8.09 \times 10^{-1}$ & $2.40 \times 10^{-2}$ & $-3.37 \times 10$ \\
     & $\lambda$ & $-2.56 \times 10^{-1}$ & $1.12 \times 10^{-1}$ & $-2.28$ & $-3.01 \times 10^{-1}$ & $4.90 \times 10^{-1}$ & $-6.10 \times 10^{-1}$ \\
     & $\beta$ & $-2.20 \times 10^{-1}$ & $9.97 \times 10^{-2}$ & $-2.21$ & $-2.47 \times 10^{-1}$ & $5.95 \times 10^{-2}$ & $-4.15$ \\
     & $\Delta t_M\,[\mathrm{s}]$ & $1.12 \times 10^{2}$ & $5.17 \times 10$ & $2.16$ & $6.71 \times 10$ & $1.81 \times 10$ & $3.70$ \\
    \hline
    \multirow{6}{*}{$(0.7,\, -0.5)$} & $\iota$ & $9.15 \times 10^{-3}$ & $2.55 \times 10^{-3}$ & $3.59$ & $-2.06 \times 10^{-2}$ & $1.47 \times 10^{-3}$ & $-1.40 \times 10$ \\
     & $\phi_0$ & $1.02$ & $4.59 \times 10^{-2}$ & $2.23 \times 10$ & $5.67 \times 10^{-1}$ & $1.48 \times 10^{-1}$ & $3.83$ \\
     & $\psi$ & $2.23 \times 10^{-1}$ & $1.46 \times 10^{-3}$ & $1.53 \times 10^{2}$ & $2.86 \times 10^{-1}$ & $1.16 \times 10^{-3}$ & $2.47 \times 10^{2}$ \\
     & $\lambda$ & $-2.73 \times 10^{-2}$ & $7.36 \times 10^{-4}$ & $-3.71 \times 10$ & $-5.25 \times 10^{-2}$ & $6.24 \times 10^{-4}$ & $-8.41 \times 10$ \\
     & $\beta$ & $-2.42 \times 10^{-2}$ & $4.44 \times 10^{-4}$ & $-5.45 \times 10$ & $-1.66 \times 10^{-2}$ & $3.16 \times 10^{-4}$ & $-5.24 \times 10$ \\
     & $\Delta t_M\,[\mathrm{s}]$ & $-2.57 \times 10$ & $5.74 \times 10^{-1}$ & $-4.48 \times 10$ & $-2.92 \times 10$ & $5.80 \times 10^{-1}$ & $-5.03 \times 10$ \\
    \hline
    \multirow{6}{*}{$(0.0,\, 0.0)$} & $\iota$ & $2.98 \times 10^{-2}$ & $2.75 \times 10^{-3}$ & $1.08 \times 10$ & $8.23 \times 10^{-2}$ & $3.67 \times 10^{-3}$ & $2.24 \times 10$ \\
     & $\phi_0$ & $1.16$ & $4.43 \times 10^{-2}$ & $2.61 \times 10$ & $-2.87$ & $2.45 \times 10^{-1}$ & $-1.17 \times 10$ \\
     & $\psi$ & $2.02 \times 10^{-1}$ & $1.44 \times 10^{-3}$ & $1.40 \times 10^{2}$ & $8.51 \times 10^{-2}$ & $3.48 \times 10^{-3}$ & $2.45 \times 10$ \\
     & $\lambda$ & $-3.06 \times 10^{-2}$ & $7.61 \times 10^{-4}$ & $-4.02 \times 10$ & $3.61 \times 10^{-2}$ & $2.13 \times 10^{-3}$ & $1.70 \times 10$ \\
     & $\beta$ & $-2.46 \times 10^{-2}$ & $4.90 \times 10^{-4}$ & $-5.02 \times 10$ & $-1.33 \times 10^{-2}$ & $8.40 \times 10^{-4}$ & $-1.58 \times 10$ \\
     & $\Delta t_M\,[\mathrm{s}]$ & $-4.91$ & $5.94 \times 10^{-1}$ & $-8.27$ & $-2.77 \times 10$ & $9.03 \times 10^{-1}$ & $-3.07 \times 10$ \\
    \hline
    \multirow{6}{*}{$(0.9,\, 0.9)$} & $\iota$ & $1.04$ & $1.45 \times 10^{-3}$ & $7.21 \times 10^{2}$ & $1.07$ & $1.01 \times 10^{-3}$ & $1.07 \times 10^{3}$ \\
     & $\phi_0$ & $-2.95$ & $2.62 \times 10^{-2}$ & $-1.13 \times 10^{2}$ & $2.98$ & $9.55 \times 10^{-2}$ & $3.12 \times 10$ \\
     & $\psi$ & $-9.79 \times 10^{-1}$ & $8.38 \times 10^{-4}$ & $-1.17 \times 10^{3}$ & $-1.08$ & $9.98 \times 10^{-4}$ & $-1.08 \times 10^{3}$ \\
     & $\lambda$ & $-2.53 \times 10^{-1}$ & $3.79 \times 10^{-4}$ & $-6.69 \times 10^{2}$ & $-2.54 \times 10^{-1}$ & $3.20 \times 10^{-4}$ & $-7.92 \times 10^{2}$ \\
     & $\beta$ & $-2.41 \times 10^{-1}$ & $2.27 \times 10^{-4}$ & $-1.06 \times 10^{3}$ & $-2.24 \times 10^{-1}$ & $2.26 \times 10^{-4}$ & $-9.89 \times 10^{2}$ \\
     & $\Delta t_M\,[\mathrm{s}]$ & $1.32 \times 10^{2}$ & $2.72 \times 10^{-1}$ & $4.85 \times 10^{2}$ & $-5.74$ & $3.81 \times 10^{-1}$ & $-1.51 \times 10$ \\
  \end{tabular}
  \end{ruledtabular}
\end{table*}

\section{Systematic biases in the linear approximation}
\label{sec:cv_bias}
The linear-signal formalism also provides an analytic estimate of the parameter bias induced by an inaccurate template.
Let $H_{\mathrm{T}}$ be the true waveform used for the injection and $H_{\mathrm{AP}}$ the approximate model used for the recovery, and  let $\delta H = H_{\mathrm{T}}(\boldsymbol{\theta}_{\mathrm{inj}}) - H_{\mathrm{AP}}(\boldsymbol{\theta}_{\mathrm{inj}})$ be their difference at the injected parameters.
The maximum-likelihood point satisfies $\langle \partial_i H_{\mathrm{AP}} | d - H_{\mathrm{AP}} \rangle = 0$.
Expanding $H_{\mathrm{AP}}$ to first order around $\boldsymbol{\theta}_{\mathrm{inj}}$ as in \cref{eq:lsa} yields the linear bias introduced in Ref.~\cite{Flanagan:1997kp}, whose implications were explored in Ref.~\cite{Cutler:2007mi},
\begin{equation}
 	\label{eq:cv_bias}
	\delta \theta^{i} = \Sigma^{ij}\, \left\langle \partial_j H_{\mathrm{AP}} \,\middle|\, \delta H \right\rangle ,
\end{equation}
with $\Sigma$ the covariance of \cref{eq:fisher_cov} built from the template model at the injected parameters.
We can interpret \cref{eq:cv_bias} as the projection of the waveform difference onto the tangent space spanned by the derivatives of the template.
We note that \cref{eq:cv_bias} holds only to linear order, i.e., only as long as the bias is small compared with the scale over which the derivatives vary.
In particular, it cannot describe a jump of the maximum-likelihood point to a different sky mode.

\begin{table*}
\caption{Residual SNR $\rho_\mathrm{res} = \sqrt{-2\log\mathcal{L}_\mathrm{max}}$ and recovered sky mode (the LISA-frame octant with the highest likelihood) for the eight systems, under the four settings. The injection lies in octant $(n_0, s+)$. Where a secondary mode is important, we indicate its octant and the difference in log-likelihood with respect to the best one in square brackets.}
\label{tab:sky_mode_recovery}
\footnotesize
\begin{ruledtabular}
\begin{tabular}{r|rr|rr|rr|rr}
 & \multicolumn{2}{c|}{Exclude (5,5)} & \multicolumn{2}{c|}{Equal mode content} & \multicolumn{2}{c|}{Signal from low $f_{\mathrm{min}}$} & \multicolumn{2}{c}{With (5,5)} \\
$(\chi_1, \chi_2)$ & $\rho_\mathrm{res}$ & Sky mode & $\rho_\mathrm{res}$ & Sky mode & $\rho_\mathrm{res}$ & Sky mode & $\rho_\mathrm{res}$ & Sky mode \\
\hline
\multicolumn{9}{l}{$q = 1$} \\
$(-0.7, -0.5)$ & $2.66\times10$ & $(n_0, s+)$ [$(n_0, s-)$, $0.18$] & $2.31\times10$ & $(n_0, s+)$ & $2.67\times10$ & $(n_0, s-)$ [$(n_0, s+)$, $0.10$] & $3.46\times10$ & $(n_0, s+)$ [$(n_0, s-)$, $1.50$] \\
$(0.7, -0.5)$ & $5.79\times10$ & $(n_0, s+)$ & $3.31\times10$ & $(n_0, s+)$ & $5.80\times10$ & $(n_0, s+)$ & $7.05\times10$ & $(n_0, s+)$ \\
$(0.0, 0.0)$ & $4.19\times10$ & $(n_0, s+)$ & $2.58\times10$ & $(n_0, s-)$ & $4.20\times10$ & $(n_0, s+)$ & $4.21\times10$ & $(n_0, s+)$ \\
$(0.9, 0.9)$ & $8.19\times10$ & $(n_0, s-)$ & $8.65\times10$ & $(n_0, s-)$ & $8.19\times10$ & $(n_0, s-)$ & $8.19\times10$ & $(n_0, s-)$ \\
\hline
\multicolumn{9}{l}{$q = 4$} \\
$(-0.7, -0.5)$ & $5.55\times10$ & $(n_0, s-)$ & $3.23\times10$ & $(n_0, s-)$ & $5.56\times10$ & $(n_0, s-)$ & $1.29\times10^{2}$ & $(n_3, s-)$ \\
$(0.7, -0.5)$ & $9.45\times10$ & $(n_0, s+)$ & $9.72\times10$ & $(n_0, s+)$ & $9.46\times10$ & $(n_0, s+)$ & $2.81\times10^{2}$ & $(n_0, s-)$ \\
$(0.0, 0.0)$ & $5.91\times10$ & $(n_0, s+)$ & $4.83\times10$ & $(n_0, s+)$ & $5.91\times10$ & $(n_0, s+)$ & $2.01\times10^{2}$ & $(n_0, s-)$ \\
$(0.9, 0.9)$ & $1.86\times10^{2}$ & $(n_0, s-)$ & $1.86\times10^{2}$ & $(n_0, s-)$ & $1.86\times10^{2}$ & $(n_0, s-)$ & $3.73\times10^{2}$ & $(n_0, s+)$ \\
\end{tabular}
\end{ruledtabular}
\end{table*}

We also remark that the component of $\delta H$ orthogonal to that tangent space, $\delta H_{\perp}$, cannot be absorbed by any shift of the parameters, and remains in the data,
\begin{equation}
	\label{eq:residual_piece}
	\log \mathcal{L}_{\mathrm{max}} \simeq -\frac{1}{2} \left\langle \delta H_{\perp} \middle| \delta H_{\perp} \right\rangle ,
	\qquad
	\rho_{\mathrm{res}} \simeq \sqrt{\left\langle \delta H_{\perp} \middle| \delta H_{\perp}\right\rangle} .
\end{equation}

Hence, the residual SNR is the portion of the modeling error that the parameters cannot absorb and is relevant to the global fit (see Sec.~\ref{sec:impact_on_LISA_science}), as it would affect the analysis of other sources in the same data segment.

\section{Derivatives and numerical stability}
\label{sec:fisher_numerics}

We compute the derivatives numerically using central finite differences for parameters in the interior of the parameter space and one-sided finite differences at its boundaries.
To determine suitable step sizes, we evaluate the derivatives over a range of step sizes spanning five orders of magnitude.
For each parameter, we identify a plateau in the corresponding diagonal element of the Fisher information matrix, defined as a sequence of at least three consecutive values that agree within $20\%$.
Such a plateau indicates a range of step sizes over which the effects of both round-off and truncation errors are sufficiently small.
We find that the diagonal Fisher elements associated with extrinsic parameters generally exhibit stability over a broader range of step sizes than those associated with intrinsic parameters.

\section{Additional results for the quasicircular runs}
\label{app:QC_runs}

In Sec.~\ref{sec:waveform_systematics_qc} we studied the effects of waveform-model differences in the quasicircular regime, injecting \texttt{SEOBNRv5PHM} signals, and recovering with \texttt{IMRPhenomTPHM}, excluding the $(5,5)$ mode.
In particular, we focused on showing the PE results for two cases: the ones with the best and worst overlap at the injected parameters.
Here we present the rest of the results for the spin configurations reported in Fig.~\ref{fig:violin_QC_full_intrinsic}, as well as the comparison with the maximum-likelihood optimization and Fisher-information-matrix results.
Mirroring what we did in the main text, here the PE posteriors are obtained with the ``sky-octants'' approach mentioned in Sec.~\ref{subsec:sky_degeneracies}, and then combined by weighting each octant by its evidence (Sec.~\ref{subsec:sky_degeneracies}), and transformed to the SSB frame.

In Fig.~\ref{fig:1e7_q1_-0.7_-0.5_intrinsic} we show the results for the $q=1$, $(\chi_1, \chi_2) = (-0.7, -0.5)$ case, considering both injection and recovery with EOB (left side), and EOB-Phenom (right side). First of all, it is interesting to note that
in the EOB-only case, the sampler, when employing $N_{\mathrm{live}} = 500$, ``swaps'' the values of $\chi_1$ and $\chi_2$ in the recovery; this is consistent with the fact that, for an equal-mass system, the waveform should be invariant under an $m_1 \leftrightarrow m_2$ 
swap; however, this leads to a slight bias in the recovery of the intrinsic parameters, which underestimates $\mathcal{M}$ and overestimates $d_L$. This behavior is not present in the Fisher posteriors, since by definition they are initialized near the injected values.
The results shown in the figure come instead from a ``sky-octants'' run with $N_{\mathrm{live}} = 1000$; in this case, the \texttt{SEOBNRv5PHM} recovery is indeed bimodal, but agrees with Fisher in the \textit{injected} sky mode, which also has a larger posterior weight in the PE results. 
For the EOB-Phenom case, we see that the posteriors from Fisher and PE slightly differ in width for $q$ and the two spin magnitudes, but they both recover a larger $\mathcal{M}$, a larger $\chi_1$ and a smaller $\chi_2$, and we again see the appearance of
the ``spin swap'' mentioned above; the luminosity distance, instead, is underestimated. Regarding the extrinsic parameters, the maximum-likelihood optimization recovers the $(n_0, s+)$ sky mode. Both the ``whole-sky'' and the 
``sky-octants'' PE with the smaller $N_{\mathrm{live}}$ recover the \textit{reflected} sky mode. When running ``sky-octants'' PE with $N_{\mathrm{live}} = 1000$, the two sky modes have comparable evidence, while the maximum likelihood is slightly higher in the \textit{injected} one ($\Delta \log\mathcal{L} = \log\mathcal{L}(n_0, s+) - \log\mathcal{L}(n_0, s-) = 0.34$). The PE reports a residual SNR of $\rho_{\mathrm{res}} = 26.7$.

Figure~\ref{fig:1e7_q1_0.0_0.0_intrinsic} shows the results from the equal-mass, nonspinning case. Employing the same waveform model leads to the correct recovery of all the parameters, even though, in the PE case, the sampler prefers the \textit{reflected} sky mode; however, the difference
between the log-evidence values of the two sky modes is well within the error on $\log p(d)$ itself; the modes are indeed almost equivalent. For the scenario in which we employ two different waveform models, we see that once again we have an overestimated $\mathcal{M}$, a larger mass ratio $q$, 
and the recovered spins deviate from zero, with $\Delta \chi_1 = -1.51 \times 10^{-1}$ and $\Delta \chi_2 = 1.96 \times 10^{-1}$ (Table~\ref{tab:bias_intrinsic}); $d_L$ is underestimated. For both Fisher and PE, the \textit{injected} sky mode is the preferred one. For the comparison between the two methods, we see that we obtain slightly different posterior widths for $q$ and the spin values, even though their medians are consistent. The residual SNR from PE is $42.0$.

For the $q=1$ case with opposite-sign spin components, we show the results in Fig.~\ref{fig:1e7_q1_0.7_-0.5_intrinsic}. In both cases, the results obtained with PE and Fisher agree well; the parameters of the source are correctly recovered employing the same waveform model,
while in the case of \texttt{IMRPhenomTPHM} recovery we once again overestimate $\mathcal{M}$, slightly overestimate $q$, and the recovery of the spins is slightly biased, although less severely than for the other spin configurations. In both cases, the sampler identifies the \textit{injected} sky mode as the one with the
best log-likelihood.
The residual SNR from PE in this case is $57.9$.

\begin{figure*}[tp]
	\centering
	\includegraphics[height=0.887\columnwidth]{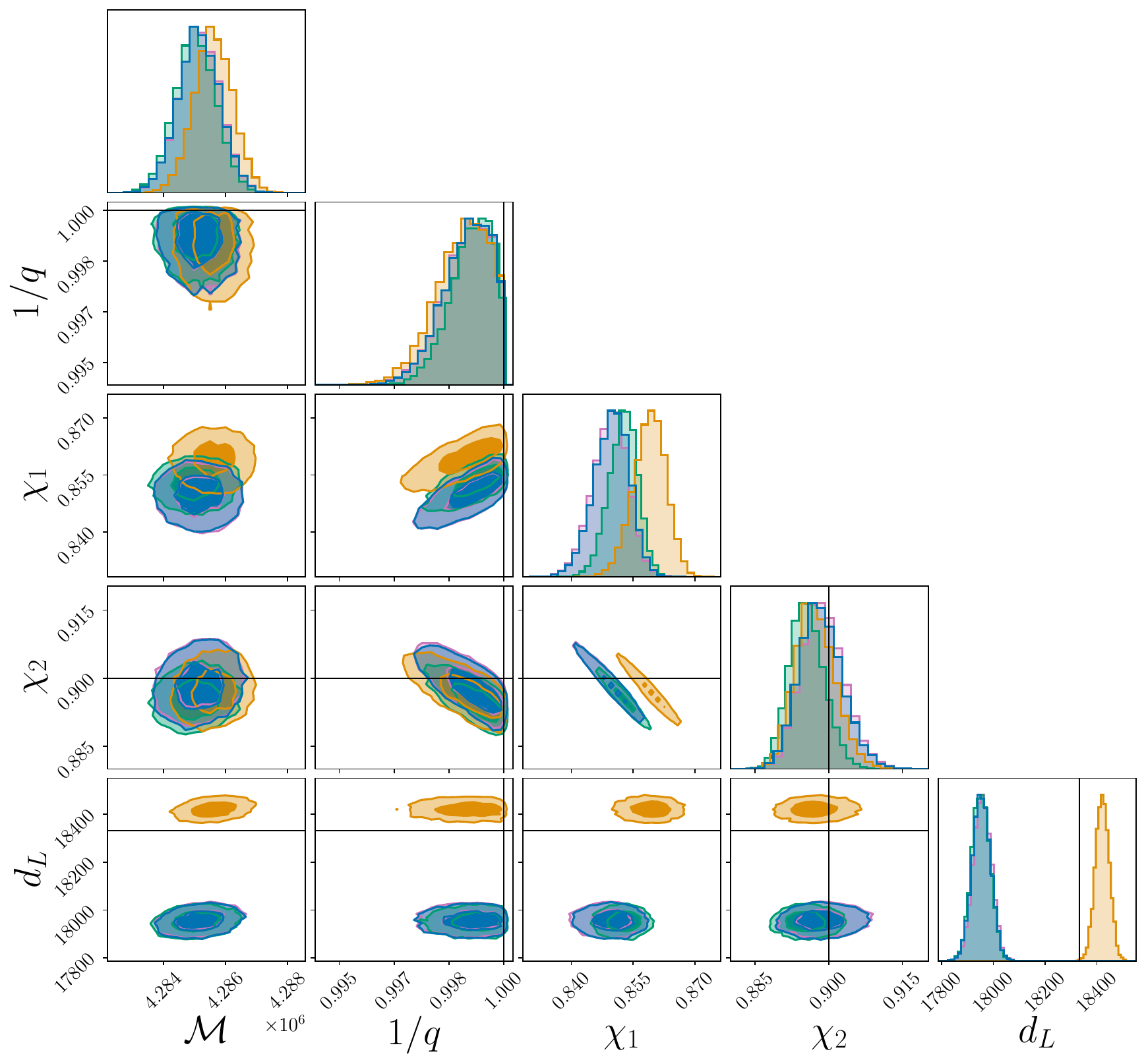}
	\includegraphics[height=0.887\columnwidth]{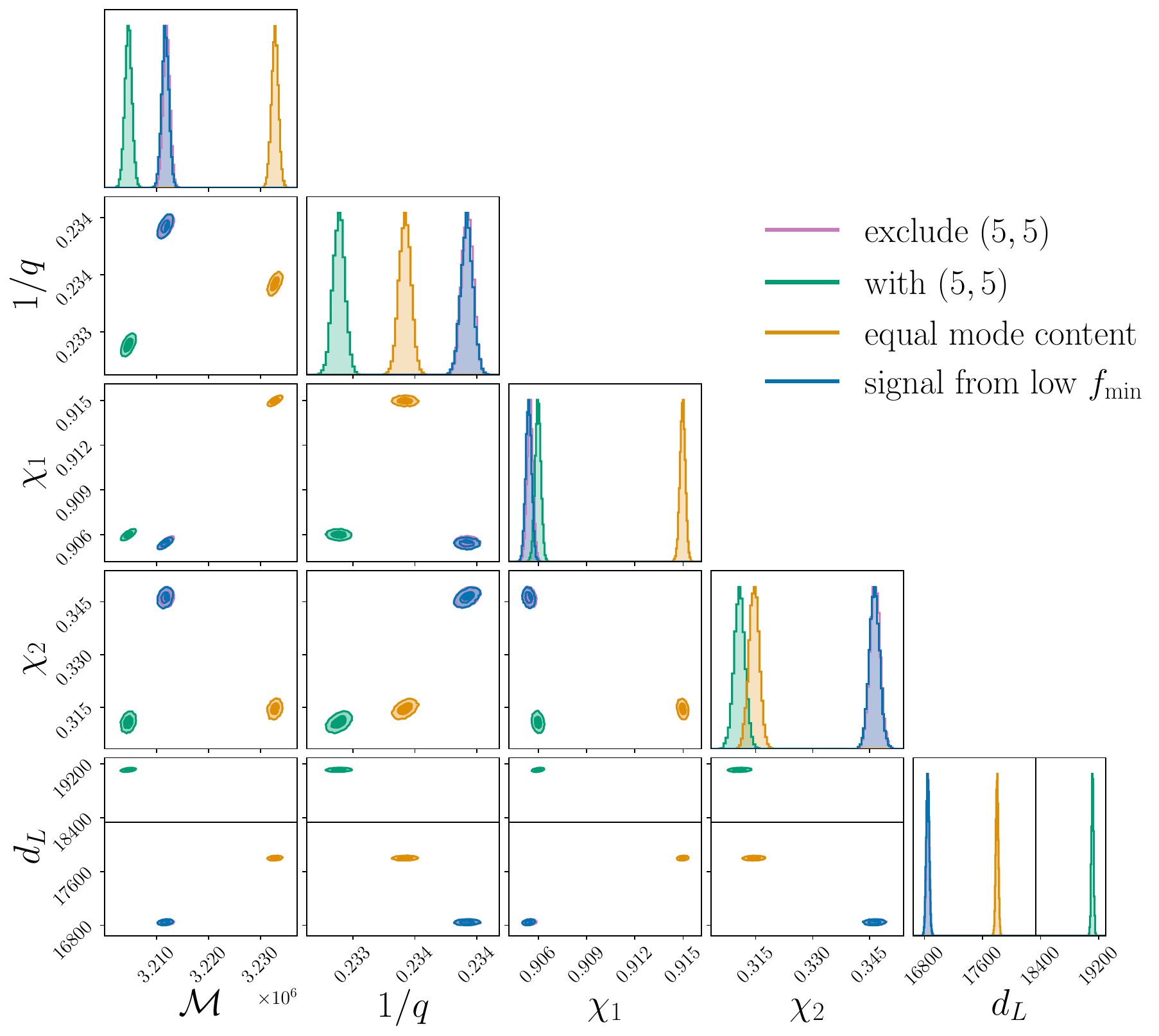}
	\caption{Intrinsic parameters: maximum-likelihood optimization and Fisher-information-matrix results for the $(\chi_1, \chi_2) = (0.9, 0.9)$ spin configuration, for $q=1$ (\textit{left}) and $q=4$ (\textit{right}). In pink, the results obtained without the $(5,5)$ mode in either model (the baseline used in Sec.~\ref{sec:waveform_systematics_qc}); 
  in green, the results when the $(5,5)$ mode is included in \texttt{IMRPhenomTPHM} only; in orange, the posteriors obtained with the same mode content in both models; and in blue, the results obtained when the injected signals start at $f_{\mathrm{min}} = 5 \times 10^{-5}\,\mathrm{Hz}$, with the mode content as in Sec.~\ref{sec:waveform_systematics_qc}. The contours in the 2D panels represent the $50\%$ and $90\%$ credible regions. The injected parameter values are indicated by solid black lines, where they fall within the plotted range. In both panels, the ``exclude $(5,5)$'' posterior
  lies underneath the one with the lower starting frequency.}
	\label{fig:settings_0.9_0.9}
\end{figure*}

If we now consider more unequal-mass cases ($q=4$) we observe, as already pointed out in Sec.~\ref{sec:waveform_systematics_qc}, that the biases induced by the difference between the two waveform models are more severe.
Figure~\ref{fig:1e7_q4_-0.7_-0.5_intrinsic} shows the negative-spin configuration ($\chi_1 = -0.7$, $\chi_2 = -0.5$). In the EOB-EOB case, it is interesting to note that the ``whole-sky'' PE fails to find the \textit{injected} sky mode with both $N_{\mathrm{live}} = 500$ and $1000$. In the EOB-Phenom run, even if Fisher and PE 
results do not match perfectly in width, they both identify a smaller $\mathcal{M}$ and a more negatively spinning $\chi_2$ component, while $d_L$ is slightly underestimated. As for the sky location, the $(n_0, s-)$ mode is preferred, with $\Delta \log\mathcal{L} = \log\mathcal{L}(n_0, s+) - \log\mathcal{L}(n_0, s-) = -8.97$ and a log-Bayes factor $\log_{10} B = 4.05$. From PE we obtain $\rho_{\mathrm{res}} = 55.6$.

For the nonspinning case shown in Fig.~\ref{fig:1e7_q4_0.0_0.0_intrinsic}, in the \texttt{SEOBNRv5PHM}-only case the Fisher and PE results agree very well and correctly identify the \textit{injected} mode; for the Phenom recovery, $\mathcal{M}$ is again overestimated, the secondary spin is slightly larger, and $d_L$ is smaller.
The ``sky-octants'' PE and the maximum-likelihood optimization agree on the sky mode with the best likelihood ($(n_0, s+)$), while for the ``whole-sky'' PE (with the default number of live points), the sampler selects the \textit{reflected} sky mode. PE reports a residual SNR of $59.1$.

Finally, for the $\chi_1 = 0.7$, $\chi_2 = -0.5$ system (Fig.~\ref{fig:1e7_q4_0.7_-0.5_intrinsic}), Fisher and PE both correctly identify the injected parameters in the EOB case, while the Phenom recovery leads to a strongly underestimated chirp mass, a more strongly antialigned secondary component, with $\Delta \chi_2 = -4.14 \times 10^{-1}$, and a smaller luminosity 
distance; the preferred sky mode is $(n_0, s+)$. From PE we get $\rho_{\mathrm{res}} = 94.5$.

In addition, in Table~\ref{tab:bias_extrinsic} we summarize the biases in the extrinsic parameters for all the spin configurations, as we did in Table~\ref{tab:bias_intrinsic} for the intrinsic ones.

\section{Equal mode content and effect of starting frequency in quasicircular models}
\label{app:equal_mode_content_and_starting_frequency}

In Sec.~\ref{sec:waveform_systematics_qc} and Appendix~\ref{app:QC_runs} we analyzed the differences between the \texttt{SEOBNRv5PHM} and \texttt{IMRPhenomTPHM} waveform models in the quasicircular, aligned-spin regime, comparing results obtained from PE with the ones given by the maximum-likelihood optimization and the Fisher-information-matrix analysis
described in Secs.~\ref{subsec:likelihood_optimization} and~\ref{subsec:fisher_matrix}. In particular, for these systems, we chose to compare the two models in their default settings, but excluding the $(5,5)$ harmonic from \texttt{IMRPhenomTPHM}, since \texttt{SEOBNRv5PHM} does not include it in its default version. Additionally, due to the nonnegligible computational cost of
conducting PE on these systems using the full time-domain LISA response, we decided to start \textit{both} signal and template at $f_{\mathrm{min}} = 10^{-4}\,\mathrm{Hz}$. Since this value identifies the starting frequency of the $(2,2)$ mode of the signal ($f_{22}$), and the frequencies of the higher harmonics are related to it by
\begin{equation}
f_{\ell m} = \dfrac{m}{2} f_{22} ,
\end{equation}
in the previous runs the waveform at $f_{\mathrm{min}}$ did not include all the higher harmonics.

To understand the impact of these choices, we decided to compare the maximum-likelihood optimization and Fisher results for four different settings: (i) excluding the $(5,5)$ mode from both models, but keeping the rest of the default harmonics, as in the main text; (ii) enforcing equal mode content, by excluding the $(3,2)$, $(4,3)$, and $(5,5)$ modes from
both \texttt{SEOBNRv5PHM} and \texttt{IMRPhenomTPHM}; (iii) starting the \textit{injected} signal at a lower frequency ($f_{\mathrm{min}} = 5 \times 10^{-5}\,\mathrm{Hz}$\footnote{So that the highest harmonic, $(4,4)$, is fully in band at $10^{-4}\,\mathrm{Hz}$, the lower bound of the likelihood integral.}), but keeping the same mode content as in the main text; and finally (iv) including the $(5,5)$ mode in \texttt{IMRPhenomTPHM} only.

Figure~\ref{fig:settings_0.9_0.9} shows the results for the $q=1$ and $q=4$ systems, with the highest-spin configuration ($\chi_1 = \chi_2 = 0.9$), the same one we showed in Sec.~\ref{sec:waveform_systematics_qc}. In the equal-mass case, we can see that the recovered intrinsic parameters are very similar for all the settings, except the one in which equal mode content is enforced, where the primary spin is slightly closer to the injected value, while the luminosity distance
$d_L$ is slightly overestimated, but more accurate than in any of the other settings. Regarding the sky location, the maximum likelihood is identified with $(n_0, s-)$ (the \textit{reflected} sky mode) in each of the four settings.

As for the $q=4$ case, the posteriors differ more significantly across the different settings, although the lower-$f_{\mathrm{min}}$ posterior is barely distinguishable from the one with the same harmonic content and the default $f_{\mathrm{min}}$ (the ``exclude $(5,5)$'' case). In all the settings, both $\chi_2$ and $\mathcal{M}$ are strongly underestimated, and $q$ is slightly overestimated. It is interesting to note that enforcing the same
harmonic content in the two models still leads to strong biases in all the parameters, even if $\mathcal{M}$ and $d_L$ are better recovered; not surprisingly, increasing the mode-content difference (i.e., including the $(5,5)$ mode in \texttt{IMRPhenomTPHM}) makes $\mathcal{M}$, $q$, and $\chi_2$ deviate even more from the injected values, while $d_L$ becomes overestimated. The \textit{reflected} sky mode is preferred in all the settings apart from the one including the $(5,5)$ mode, where the \textit{injected} one is recovered.

In general, for the recovery of the intrinsic parameters, we find that the choice of the starting frequency for the \textit{injected} signal does not significantly change the results, while a more similar mode content reduces some of the biases ($\chi_1$ and $d_L$ for $q=1$, $\mathcal{M}$ and $d_L$ for $q=4$), but not all of them: for $q=4$, the spins are recovered less accurately. However, the different harmonics in the two models are not the main cause of the biases, since even with the same mode content we still
find significant biases.

The comparison of the implications of these settings is summarized in Table~\ref{tab:sky_mode_recovery}, where we report the preferred sky mode and the value of the residual SNR $\rho_{\mathrm{res}}$ from the maximum-likelihood optimization. We observe that $\rho_{\mathrm{res}}$ is lowest in the equal-mode-content case for most systems, with the exception of $q=1$, $(0.9,0.9)$ and $q=4$, $(0.7,-0.5)$, where it is slightly larger, and $q=4$, $(0.9,0.9)$, where it is unchanged. Conversely, including the $(5,5)$ mode in \texttt{IMRPhenomTPHM} increases the residual SNR, substantially so for all $q=4$ systems, and leaves it essentially unchanged for the two equal-mass, equal-spin systems.

Regarding the preferred sky mode, including the $(5,5)$ mode has no effect in any of the $q=1$ cases. For $q=4$, instead, it changes the preferred mode in all four configurations: for the nonspinning and the $(0.7,-0.5)$ systems it flips from the \textit{injected} $(n_0, s+)$ to the \textit{reflected} $(n_0, s-)$ mode; for the highly spinning system it goes the opposite way, from $(n_0, s-)$ to $(n_0, s+)$; and for the negative-spin system, which already prefers the \textit{reflected} mode in the baseline, it moves from $(n_0, s-)$ to $(n_3, s-)$.
Enforcing the same mode content does not change the preferred sky mode with respect to the baseline setting, with the exception of the equal-mass, nonspinning case.
Starting the injection from a lower frequency has almost no impact: it flips the sky mode only in the case of $q=1$, $(-0.7,-0.5)$, where the $(n_0, s+)$ and $(n_0, s-)$ modes are very close in log-likelihood.

\section{Test with ``realistic'' LISA orbits}
\label{app:realistic_orbits}

\begin{figure*}[!t]
	\centering
	\includegraphics[height=0.938\columnwidth]{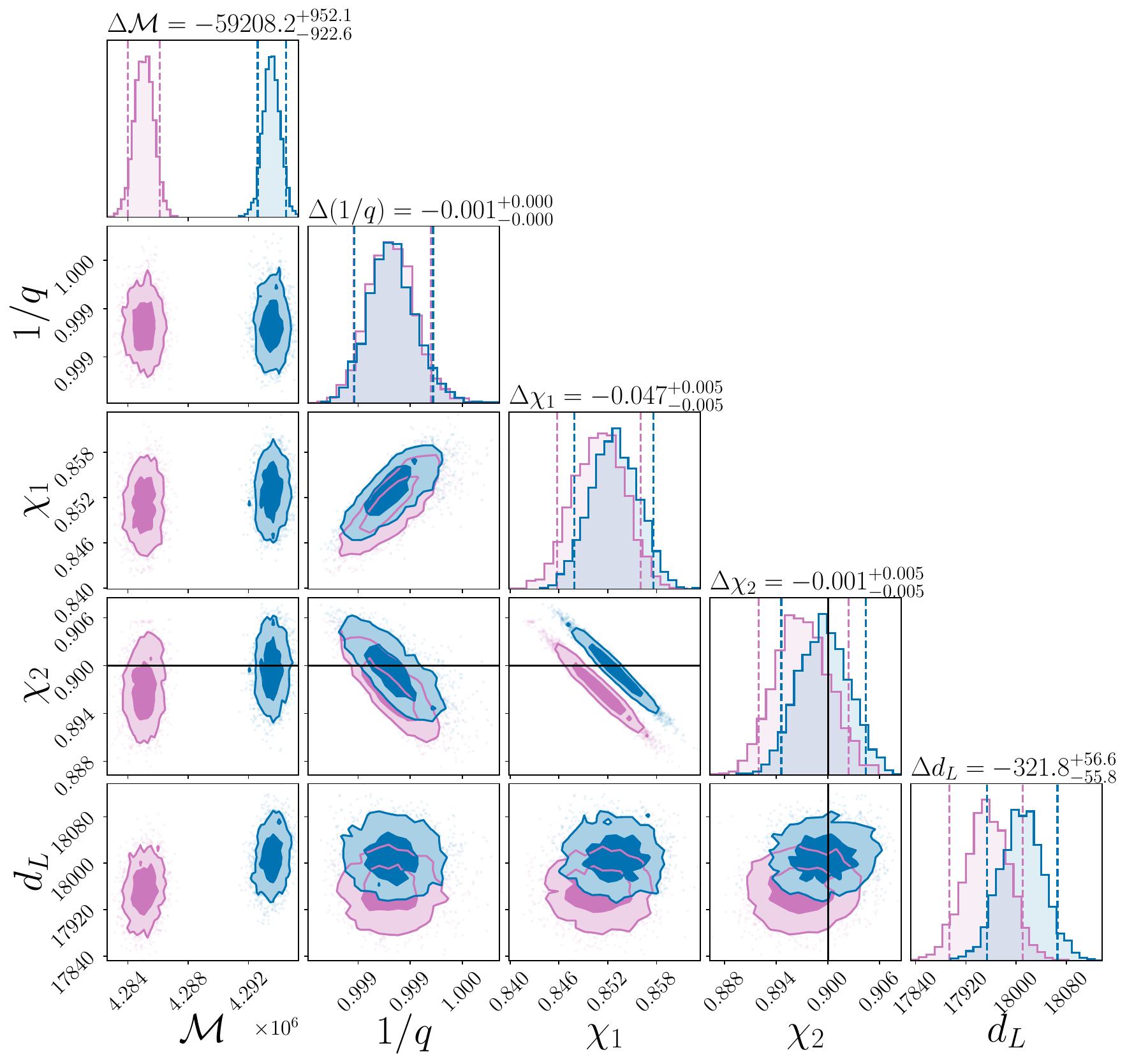}
	\includegraphics[height=0.938\columnwidth]{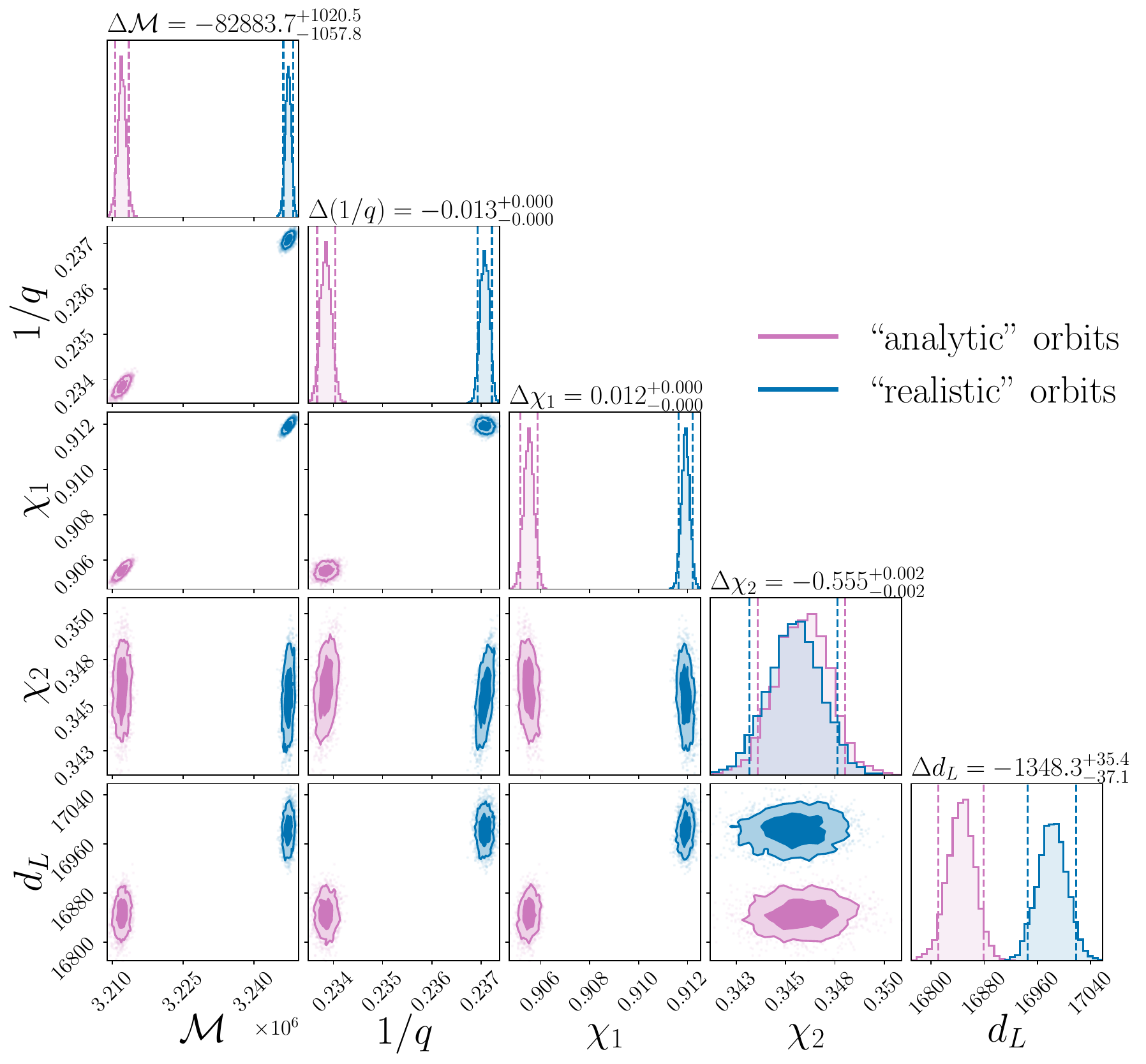}
	\caption{Intrinsic parameters: results for the $(\chi_1, \chi_2) = (0.9, 0.9)$ spin configuration, in the case of $q=1$ (\textit{left}) and $q=4$ (\textit{right}), for ``analytic'' orbits (pink) and ``realistic'' orbits (blue), injecting \texttt{SEOBNRv5PHM} and recovering with \texttt{IMRPhenomTPHM}, as in Sec.~\ref{sec:waveform_systematics_qc}.
  The dashed vertical lines denote the $90\%$ credible intervals of the posterior distributions.
The contours in the 2D panels represent the $50\%$ and $90\%$ credible regions. The titles report the difference between the median and the injected value, together with the $90\%$ credible interval of the recovered parameters, in the case of ``realistic'' orbits.}
	\label{fig:realistic_orbits}
\end{figure*}

In this appendix, we consider the impact of extending our quasicircular systematics analysis from the ``analytic'' orbits (used in every other section of this paper) to the ``realistic'' orbits, both described in Appendix~\ref{app:LISA_orbits}.
In considering the ``realistic'' orbits, we align the initial position of the LISA spacecraft with the one used for the ``analytic'' orbits, and we employ the same orbit type for injection and recovery. We perform the same PE study as in Sec.~\ref{sec:waveform_systematics_qc}, injecting a \texttt{SEOBNRv5PHM} waveform and recovering with \texttt{IMRPhenomTPHM}, excluding the $(5,5)$ mode, and starting both signal and template at $f_{\mathrm{min}} = 10^{-4}\,\mathrm{Hz}$.

Figure~\ref{fig:realistic_orbits} shows the comparison for the $(\chi_1, \chi_2) = (0.9, 0.9)$ spin configuration, for both $q=1$ (\textit{left}) and $q=4$ (\textit{right}). In both cases, we see that introducing the ``realistic'' orbits does not significantly change the recovery of the parameters, and the biases in the intrinsic parameters are still largely dominated by the differences between the two waveform models, even though the posteriors shift with respect to the ``analytic''-orbit case. For the equal-mass case, the intrinsic parameters are still biased in a similar way, with slightly smaller offsets in the chirp mass and luminosity distance. In this case, the preferred sky octant is $(n_0, s-)$, as in the ``analytic''-orbit case, but the difference in maximum log-likelihood
is larger, with $\Delta \log\mathcal{L} = \log\mathcal{L}(n_0, s+) - \log\mathcal{L}(n_0, s-) \approx -245$ in the ``realistic''-orbit case, and $\Delta \log\mathcal{L} \approx -40$ in the ``analytic''-orbit case. The residual SNR we get is $\rho_{\mathrm{res}} = 94.3$.
In the unequal-mass case, similar results hold: the preferred sky octant, $(n_0, s-)$, does not change, but it is once again favored more strongly in the ``realistic''-orbit case, with $\Delta \log\mathcal{L} \approx -173$, compared with $\Delta \log\mathcal{L} \approx -35$ for ``analytic'' orbits. The primary spin is still well recovered, while $\chi_2$, as in the ``analytic''-orbit case, is strongly underestimated. The residual SNR in this case is $198$.

We can conclude that introducing ``realistic'' orbits does not mitigate the biases due to the differences between the \texttt{SEOBNRv5PHM} and \texttt{IMRPhenomTPHM} waveform models. Apart from small shifts in $\mathcal{M}$ and $d_L$ for $q=1$, and in all the parameters except $\chi_2$ for $q=4$, the intrinsic parameters are biased in the same way, and the residual SNR is slightly larger than in the corresponding ``analytic''-orbit runs (cf.\ Table~\ref{tab:sky_mode_recovery}). The degeneracy between the sky modes is broken more strongly, but in favor of the \textit{reflected} mode, so the analysis becomes more confident in the wrong sky location. This is similar to what we saw for lower masses in Sec.~\ref{subsec:variation_mtot}, except that here the correct sky mode is never favored, unlike in the lower-mass $q=4$ case.

\section{\texorpdfstring{Comparison of \texttt{SEOBNRv5EHM} and \texttt{SEOBNRv5HM} at zero eccentricity}{Comparison of SEOBNRv5EHM and SEOBNRv5HM at zero eccentricity}}
\label{app:v5EHM_vs_v5HM_e0}

\begin{figure}[!tb]
	\centering
	\includegraphics[width=\columnwidth]{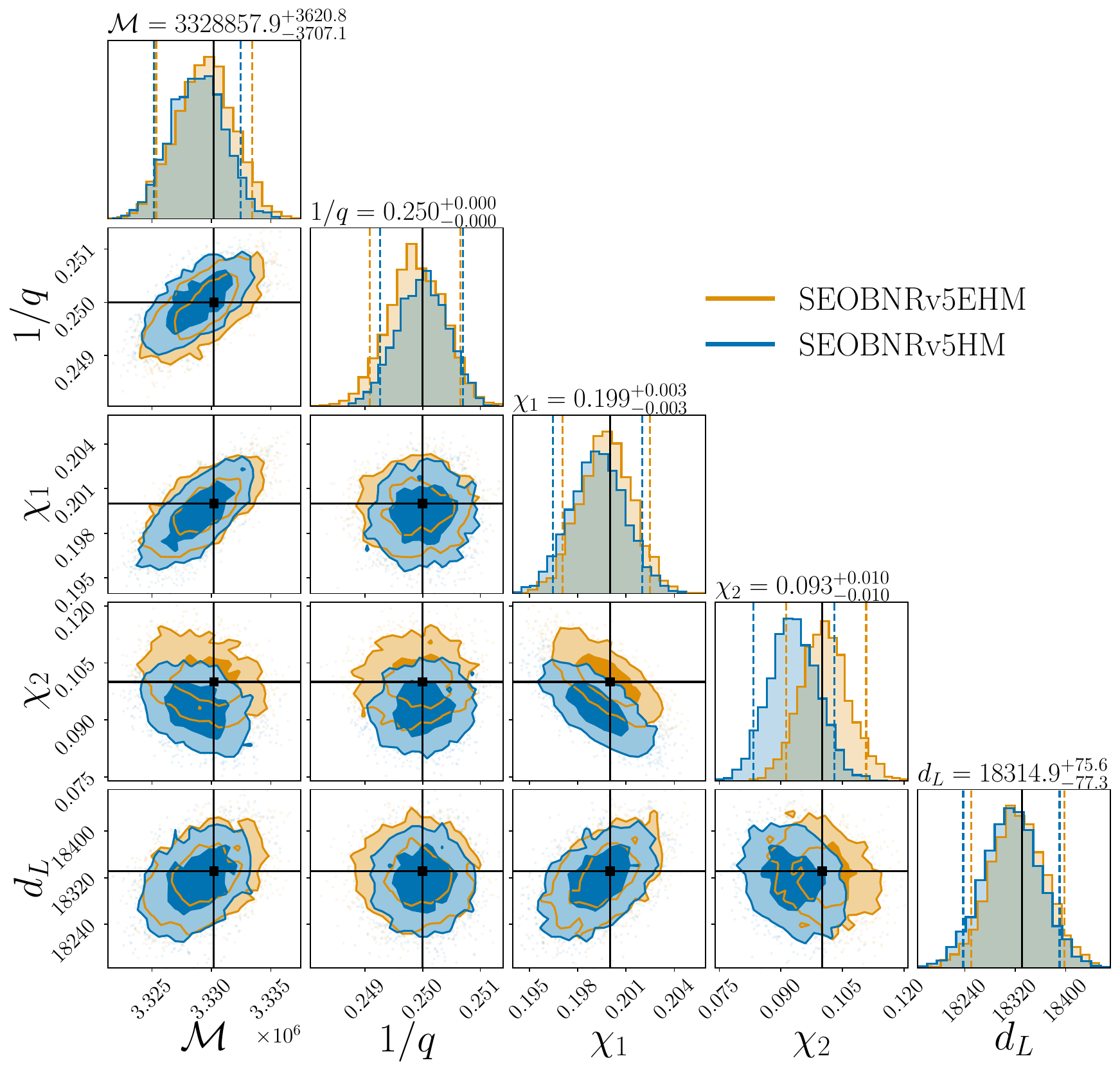}
	\caption{Posterior distributions of the intrinsic parameters from a Bayesian analysis of an injected \texttt{SEOBNRv5EHM} waveform with $M = 10^{7}\,M_\odot$, $q = 4$, $\chi_1 = 0.2$, $\chi_2 = 0.1$, and zero eccentricity, recovered using the \texttt{SEOBNRv5EHM} waveform model (orange),
    and the \texttt{SEOBNRv5HM} waveform model (blue), employing the \texttt{dynesty} sampler with $N_{\mathrm{live}} = 500$.
The injected parameter values are indicated by solid black lines, while the dashed vertical lines denote the $90\%$ credible intervals of the posterior distributions.
The contours in the 2D panels represent the $50\%$ and $90\%$ credible regions.
The titles report the median and $90\%$ credible interval of the parameters recovered with \texttt{SEOBNRv5HM}.}
\label{fig:v5EHM_v5HM_e0.0_intrinsic}
\end{figure}

As mentioned in Sec.~\ref{sec:missing_eccentricity}, we estimate the differences between the \texttt{SEOBNRv5EHM} and the \texttt{SEOBNRv5HM} models in the quasicircular case.
To this end, we inject a \texttt{SEOBNRv5EHM} signal with \textit{zero eccentricity} and the masses and spins of Sec.~\ref{subsec:eccentric_biases}, and we recover it with the \texttt{SEOBNRv5HM} waveform model.
The values of the remaining parameters are the ones presented in Table~\ref{tab:params}.

As shown in Fig.~\ref{fig:v5EHM_v5HM_e0.0_intrinsic}, the two models do not fully agree in the zero-eccentricity case. With the quasicircular template we still recover the injected parameters correctly,
but we see some differences in the secondary spin $\chi_2$, although the true value lies within the
$90\%$ credible interval.
While this does not appreciably compromise the Bayesian reconstruction, it is the reason we chose to employ only the eccentric \texttt{SEOBNRv5EHM} model, injecting with a given orbital eccentricity and recovering while imposing $e_{\mathrm{template}} = 0$.

\section{Dependence of the sampler behavior on the number of live points}
\label{app:nlive_behavior}

\begin{figure*}[!tp]
	\centering
		\includegraphics[width=0.8\linewidth]{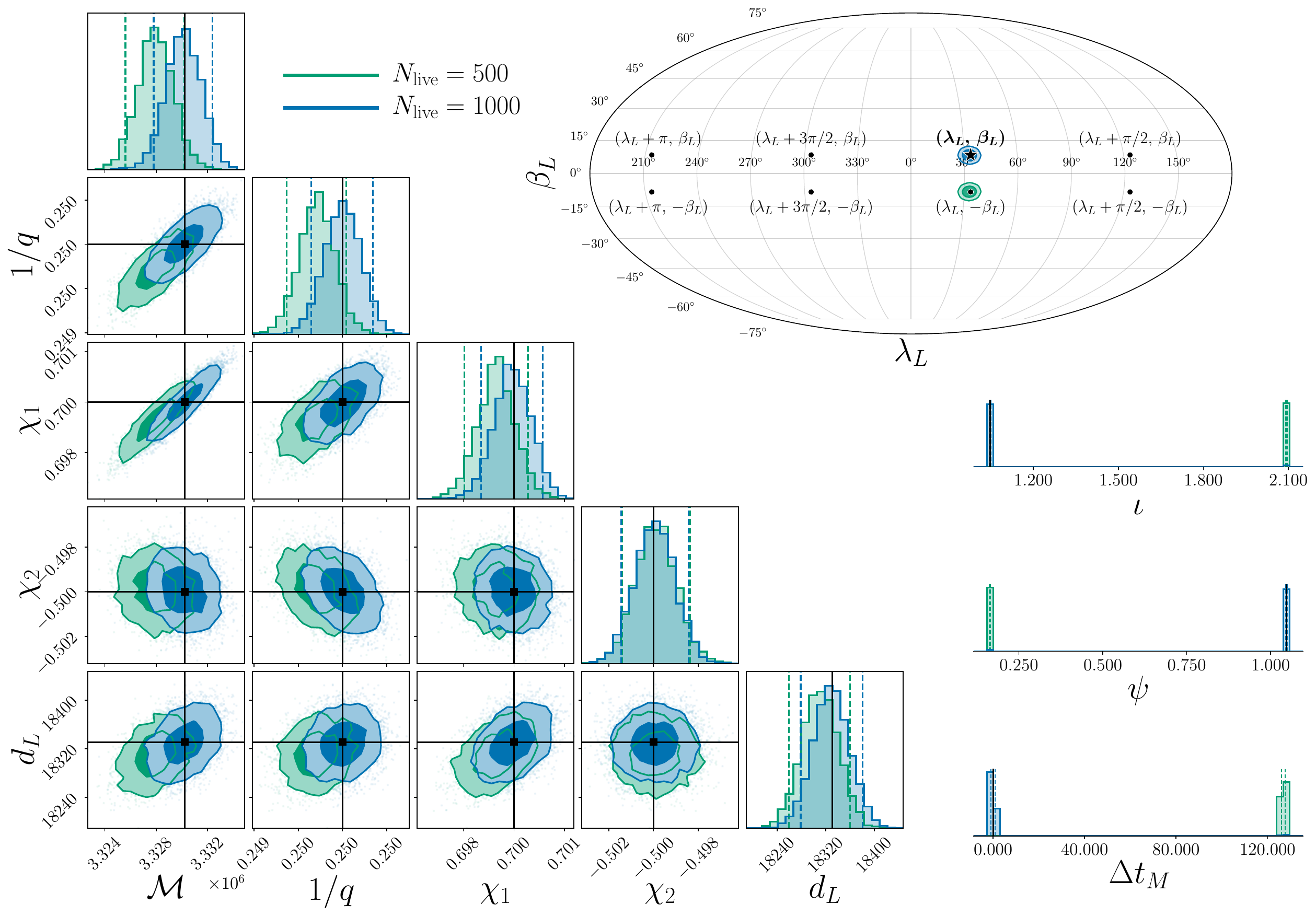}
	\caption{Posterior distributions from a Bayesian analysis of an injected \texttt{SEOBNRv5PHM} waveform with $q = 4$, $\chi_1 = 0.7$, $\chi_2 = -0.5$, and $\rho_{\mathrm{inj}} = 1.77\times10^{3}$, recovered using the \texttt{SEOBNRv5PHM} waveform model, employing the \texttt{dynesty} sampler with $N_{\mathrm{live}} = 500$ (green) and $N_{\mathrm{live}} = 1000$ (blue).
The corner plot (bottom left) shows the intrinsic parameters $\mathcal{M}$, $1/q$, $\chi_1$, $\chi_2$, and $d_L$; the contours in the 2D panels represent the $50\%$ and $90\%$ credible regions.
The sky map (top right) shows the recovered sky mode in the LISA frame, as in Sec.~\ref{subsec:lisa_response}, together with the positions of the sky degeneracies (black dots), labeled with respect to the injected $(\lambda_L, \beta_L)$; the injected sky position is marked by a black star.
The right column shows the 1D posterior distributions for $\iota$, $\psi$, and $\Delta t_M$ (SSB frame).
In all panels, the injected parameter values are indicated by solid black lines (black squares in the 2D panels), while the dashed vertical lines mark the bounds of the $90\%$ credible interval of the posterior distributions.}
	\label{fig:1e7_q4_0.7_-0.5_EOB_different_live_points}
\end{figure*}

\begin{figure*}[!tp]
	\centering
		\includegraphics[width=0.8\linewidth]{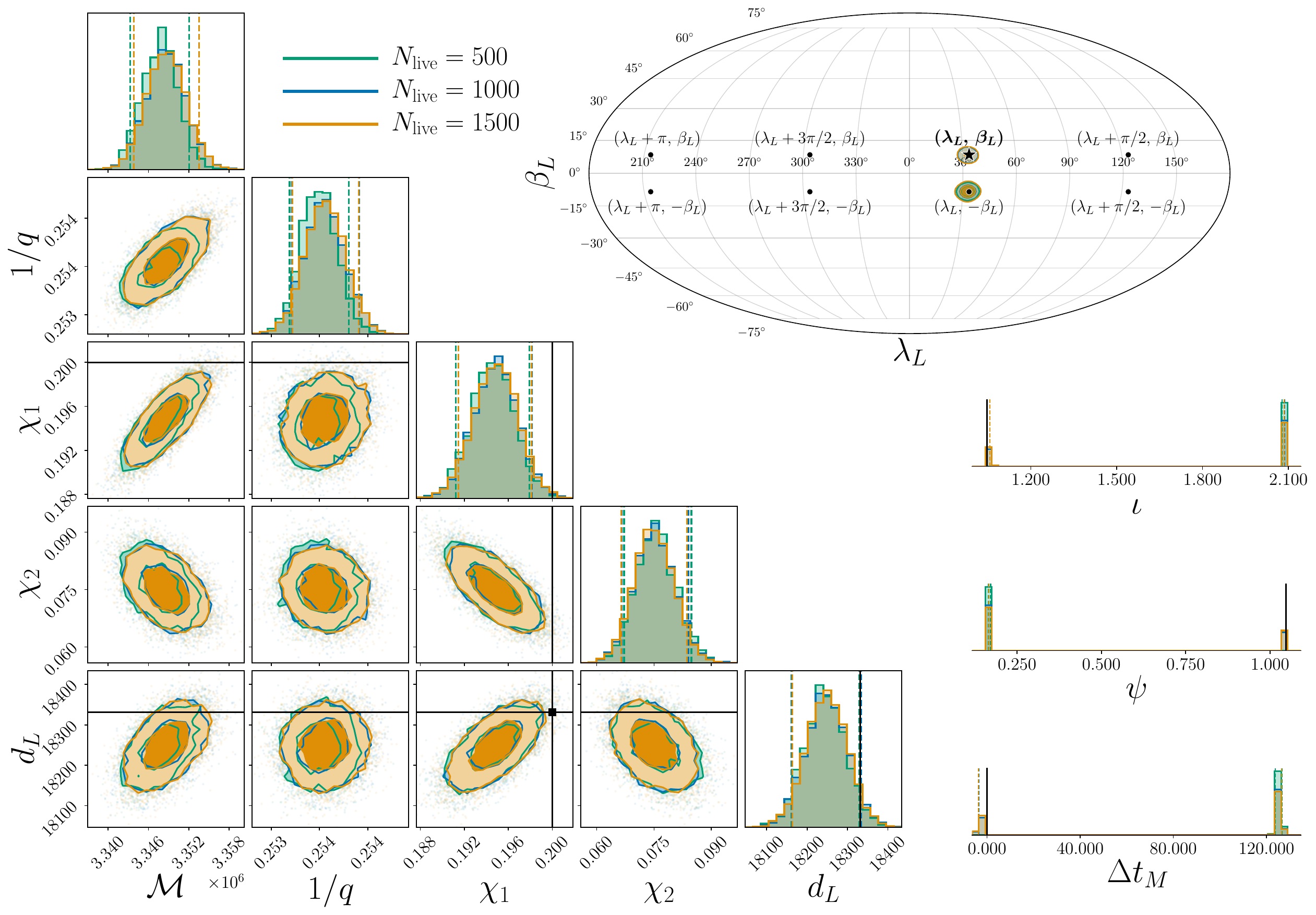}
		\caption{Posterior distributions from a Bayesian analysis of an injected \texttt{SEOBNRv5EHM} waveform with $e=0.1$ and $\rho_{\mathrm{inj}} = 1.12\times10^{3}$, recovered using the \texttt{SEOBNRv5EHM} waveform model with fixed $e_{\mathrm{template}} = 0$, employing the \texttt{dynesty} sampler with $N_{\mathrm{live}} = 500$ (green), $N_{\mathrm{live}} = 1000$ (blue), and $N_{\mathrm{live}} = 1500$ (orange).
The corner plot (bottom left) shows the intrinsic parameters $\mathcal{M}$, $1/q$, $\chi_1$, $\chi_2$, and $d_L$; the contours in the 2D panels represent the $50\%$ and $90\%$ credible regions.
The sky map (top right) shows the recovered sky mode in the LISA frame, as in Sec.~\ref{subsec:lisa_response}, together with the positions of the sky degeneracies (black dots), labeled with respect to the injected $(\lambda_L, \beta_L)$; the injected sky position is marked by a black star.
The right column shows the 1D posterior distributions for $\iota$, $\psi$, and $\Delta t_M$ (SSB frame).
In all panels, the injected parameter values are indicated by solid black lines (black squares in the 2D panels), while the dashed vertical lines mark the bounds of the $90\%$ credible interval of the posterior distributions.}
	\label{fig:v5EHM_v5EHM_e0.1_different_live_points}
\end{figure*}

We showed in the previous sections that a ``sky-mode jump'' can occur when we introduce inconsistencies between the injection and recovery waveform models.
As already mentioned, though, there are some cases where we see the same behavior even without any waveform mismatch, i.e., when the same waveform model is used for both injection and recovery.
This is because the high-mass systems we are analyzing give rise to very short, merger-dominated GW signals.
Therefore, as described in more detail in Sec.~\ref{subsec:sky_degeneracies}, the near-exact degeneracy between the different sky modes means that the sampler can sometimes collapse onto the incorrect sky mode.
We have already described how employing the ``sky-octants'' approach and comparing the Bayes factors between the octants are efficient ways to tell whether selecting a secondary mode is the result of a genuine preference or of the sampler behavior.

Another strategy to tackle this issue is to increase the number of live points in the \texttt{dynesty} settings, $N_{\mathrm{live}}$, as anticipated in Sec.~\ref{subsec:sky_degeneracies}.
Since the baseline for our PE runs is $N_{\mathrm{live}} = 500$, we check some cases with 1000 and 1500 live points.
We present here one of the cases where this makes a difference: the \texttt{SEOBNRv5PHM}--\texttt{SEOBNRv5PHM} run with $q=4$, $\chi_1 = 0.7$, and $\chi_2 = -0.5$. We run ``whole-sky'' PE with $N_{\mathrm{live}} = 500$ and $N_{\mathrm{live}} = 1000$ (as shown in Fig.~\ref{fig:1e7_q4_0.7_-0.5_EOB_different_live_points}).
While with the smaller number of live points we are not able to recover the \textit{injected} sky mode, and the sampler lands on the $(n_0,s-)$ one, the larger one is already sufficient to recover the correct sky mode. We stress that in this case the results obtained from combining the
eight different sky octants (Fig.~\ref{fig:1e7_q4_0.7_-0.5_intrinsic}) correctly identify the \textit{injected} sky mode.
Here, we can confidently claim that the choice of the \textit{reflected} sky mode is due to the sampler behavior.
It is interesting to note that the choice of a different sky mode also induces some bias in the recovery of the intrinsic parameters, but this is always less significant than the biases due to recovering the signal with a different
waveform model.

We also conduct the same check on the \texttt{SEOBNRv5EHM}--\texttt{SEOBNRv5EHM}, $e = 0.1$ run of Sec.~\ref{subsec:eccentric_biases}, with $N_{\mathrm{live}} = 1000$ and $1500$.
As shown in Fig.~\ref{fig:v5EHM_v5EHM_e0.1_different_live_points}, this makes little difference in the recovery of the parameters, consistent with the result obtained with the ``sky-octants'' approach.
For both of the larger values of $N_{\mathrm{live}}$, some posterior weight lies on the injected values of the luminosity distance, $\lambda$, and $\beta$.

We can conclude that for runs in which the evidence of the secondary mode is comparable to or larger than that of the \textit{injected} one, increasing the number of live points does not substantially change the ``whole-sky'' results.
We cannot exclude that a much larger value would eventually reproduce the relative weights of the two modes found with the ``sky-octants'' approach. However, this would be computationally prohibitive.
We therefore regard the ``sky-octants'' approach (combined with the Fisher analysis) as a robust way to address this near-degeneracy for such MBHB systems.

\clearpage
\bibliography{references}

\end{document}